AE Blue Capital

December 2026

# Where Fusion Still Breaks

Dr. Matthew Chase Levy & Dr. Erik Storm

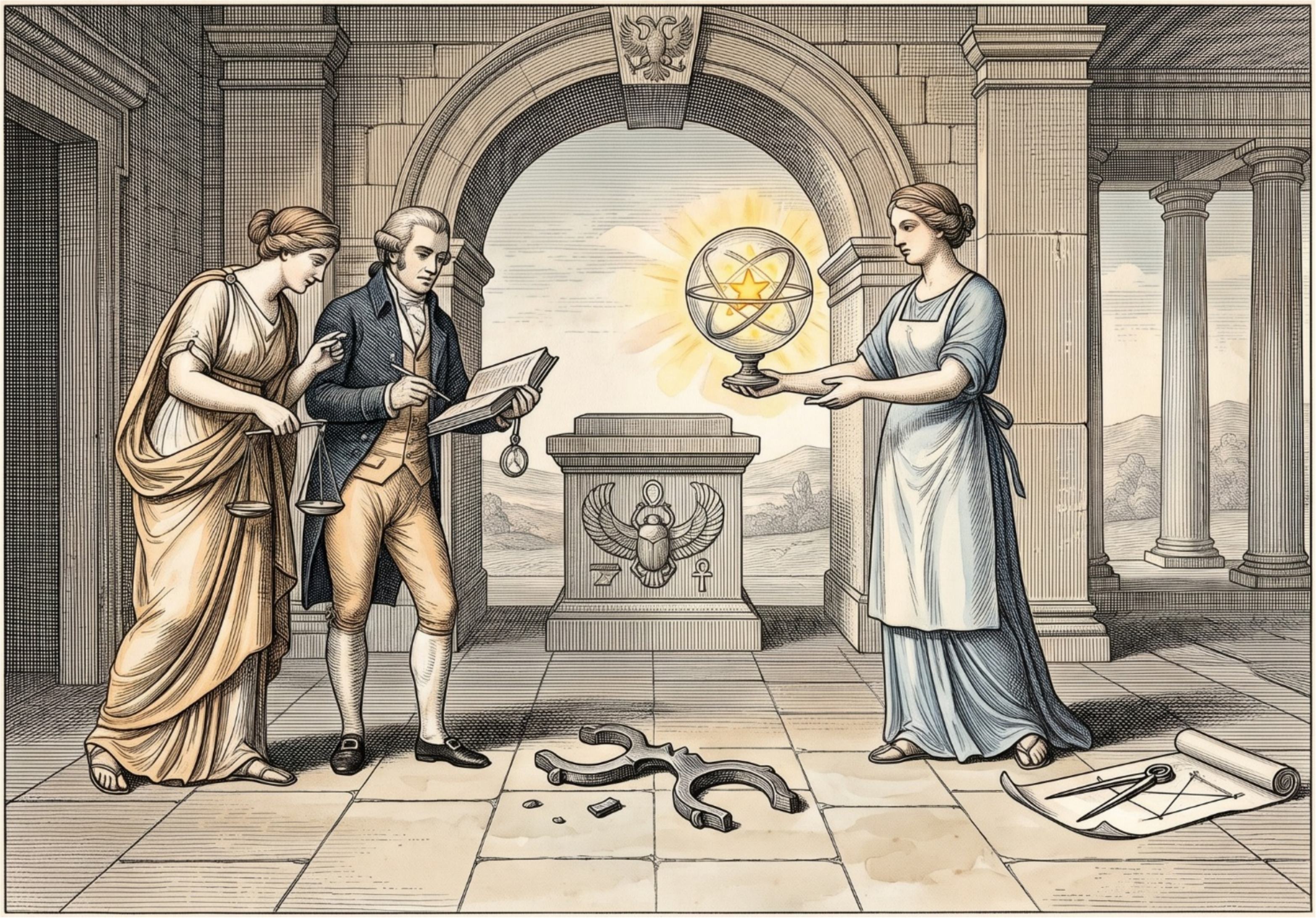

# Where Fusion Still Breaks

## Executive Summary

> *“Fusion holds 0.0% of the $10 trillion annual global energy market today. Yet it is the only energy source in nature with no physical ceiling below 100% capture. In 2026, what is holding fusion back? This report provides fourteen physical and institutional acceleration keys that compress the schedule from laboratory ignition to commercial power plants by up to 6.5 years – pulling commercial revenue into as early as 2027 and accelerating 1% ($84B–$100B/yr) and 10% ($840B–$1.0T/yr) market capture by up to a decade.”*

Fusion energy begins from a simple, self-evident premise. Commercial fusion holds 0.0% of the world's $10 trillion annual energy market today, yet every incumbent energy source hits a hard physical or economic ceiling well below 100% of global demand.

> *“In terms of first-principles physics, there is nothing holding fusion back from capturing the entire energy market – the world's most important market – and it is the only such energy source known to mankind.”*

So where does fusion still break? This report maps the fourteen credibility, engineering, materials, supply-chain, regulatory, and financing keys that accelerate commercial deployment by up to 6.5 years, pulling non-grid commercial revenue into as early as 2027. If individuals and institutions facilitate this uptake, civilization stands to benefit: accelerating clean baseload electricity and high-temperature industrial heat compresses global decarbonization timelines while creating substantial value for both private and public-market investors. This report outlines specifically where fusion still breaks, which we call the *Four Ts – Trust, Technical, Terms and Treaties, and Tranches and Treasury.* We show how resolving these will accelerate commercial fusion by up to 6.5 years.

# The Prize — and the Competitors for It

Global primary energy is the largest market on Earth. World consumption spans 573 to 604 quadrillion BTUs (604 exajoules, or ~168,000 TWh) every year, generating $8.4 trillion in wholesale value at $0.05/kWh and ~$10.0 trillion in retail expenditure (LLNL, 2024; Energy Institute, 2025; IEA, 2025). The United States alone accounts for $1.4 trillion across 97.3 Quads. Meanwhile, the global electric power sector is projected to double from $1.8 trillion today to $3.9 trillion by 2032 alongside a 175% to fivefold surge in AI data-center electricity demand (200 TWh to 1,000–1,500 TWh by 2030). Across public equity markets, incumbent energy companies command $15.0 trillion in combined Enterprise Value (EV) on NYU Stern EV/Sales multiples ranging from 0.58x for coal and 1.15x for oil and gas to 4.28x for green and renewable power (Damodaran, 2026). The prize is immense.

Today, commercial fusion holds 0.0% grid market share across both private and public-market vehicles. Roughly $14.24 billion has been invested across 56 private fusion companies representing ~$25.0 billion ($22B–$28B) in aggregate private equity value, or $0.45B ($446M) for the average firm and $4.0B–$6.0B+ for the top private leaders (FIA, 2026a). In parallel, public-market fusion SPAC vehicles are led by General Fusion (NASDAQ: GFUZ, listed July 2026 at ~$0.35B–$0.39B market capitalization against >$430M+ raised) and TAE Technologies' announced >$6.0 billion all-stock merger with Trump Media & Technology Group (NASDAQ: DJT, December 2025, following >$1.6B in prior private funding). All stand at ~0.0x realized cash distributions (DPI) and 0 MWh of grid electricity to date. Yet every incumbent energy source faces an intrinsic physical ceiling below 100% of world demand. Fossil fuels (~81% of primary energy; coal ~35% and gas ~23% of electricity) face binding carbon limits, volatile fuel geopolitics, and resource depletion. Wind (~8% of electricity) and solar (~6%) are intermittent, cannot supply >500 K to >1,000 K industrial process heat (~50% of world energy), and encounter steep grid-integration cost cliffs. Across European grids, every 1% increase in intermittent renewable share has empirically coincided with a ~4% rise in retail electricity prices without reversing the post-1973 total-factor productivity slowdown. Hydroelectric (~14% of electricity) and conventonal geothermal (~0.4%) are geographically bounded, while nuclear fission (~4.0% primary; ~9% of electricity) carries long-lived actinide waste, melt-risk exclusion zones, and enrichment controls. In first-principles physics, fusion alone can serve 24/7 baseload power, brownfield coal and gas steam-turbine repowering (saving 30%–40% of balance-of-plant capex), >500 K industrial process heat and desalination, behind-the-meter AI compute islands, and space propulsion without high-level radioactive waste. Physics sets no ceiling on fusion.

Figures 1 through 5 and Figure 9 tie fusion's trajectory directly to schedule acceleration and exact dollar outcomes. As fusion scales from 0.0% today across 1% (Commercial Beachhead), 10% (Mainstream Baseload & Heat Pillar), and 100% (Speculative Asymptotic Ceiling), closing these fourteen gaps accelerates first commercial power plants by up to +6.5 years and fleet scale by up to a decade. That acceleration governs annual revenue base, total sector equity value, top-three company value, average surviving firm value, and the exact dollar payout on a 20% investor ownership stake:

- **At 1% Global Energy Capture (~6 Quads — Commercial Beachhead):** Retiring the fourteen bottlenecks via horizontal supply-chain platforms and Science-Based AI accelerates commercial power plants by up to +6.5 years (into 2028–2033). It also accelerates 1% global fleet share by up to a decade (+10 to +11 years, from 2048–2055 unaccelerated to 2038–2043) and lifts achievement probability from 35%–45% to 70%–80%. Annual Revenue Base: $84B–$100B/yr ($92B midpoint); Sector Equity Value: $450B–$600B ($525B midpoint; $1.0T+ with forward order books); Top-3 Winners (~50% share): $75B–$120B each; Average Survivor (N ≈ 30): $15B–$20B; 20% Investor Cut: $15.0B–$24.0B in one Top-3 winner ($3.0B–$4.0B in an average survivor).

- **At 10% Global Energy Capture (~60 Quads — Mainstream Pillar):** Modular factory learning (15%–20% vs. 2%–8%, Tang et al., 2026) and drop-in coal/gas steam repowering accelerate 10% capture by more than a decade (from 2065–2075 to 2048–2055) and lift probability from 15%–25% to 45%–55%. Annual Revenue Base: $840B–$1.0T/yr ($920B midpoint); Sector Equity Value: $3.5T–$4.5T ($4.0T midpoint, matching today's global oil supermajors); Top-3 Winners: $500B–$800B each; Average Survivor (N ≈ 35): $100B–$130B; 20% Investor Cut: $100B–$160B in one Top-3 winner ($20B–$26B in an average survivor).
- **At 100% Global Energy Capture (600+ Quads — Speculative Asymptotic Ceiling):** Because low-cost regional solar/hydro and depreciated legacy plants persist for decades, 100% capture is calibrated explicitly as a late-century physical asymptote (10%–15% accelerated tail probability in 2075–2095+ vs. ≤2%–5% unaccelerated). If reached: Annual Revenue Base: $8.4T–$10.0T+/yr; Sector Equity Value: $25.0T–$40.0T; Top-3 Winners: $3.5T–$6.5T each (20% Investor Cut: $700B–$1.30T). Across the full probability distribution, closing these fourteen gaps lifts the expected value of a 20% stake in a Top-3 winner from ~$46B to ~$190B.

Investors and industrial partners do not wait until 2038 grid deployment to earn commerical revenue. Since December 2022, inertial fusion at Lawrence Livermore National Laboratory's National Ignition Facility (NIF) has progressed from 3.15 MJ ($Q_{sci} = 1.54$) to 5.2 MJ and 8.6 MJ ($Q_{sci} = 4.13$) in April 2025 (Abu-Shawareb et al., 2024; LLNL, 2025). Under the Enhanced Milestone Model (EMM, Equations 14–15) and structured project-credit facilities, fusion core and enabling-platform enterprises unlock $5M–$100M/yr in commercial non-grid revenue starting in 2027 across hospital radioisotopes, defense and space subsystems, specialty optics, and Science-Based AI. They compound enterprise value across discrete risk-retirement milestones years ahead of utility power, accelerating both private fusion cohorts and publicly listed SPAC fusion companies to the benefit of private allocators, public-market shareholders, and global climate goals alike:

1. **For Capital Allocators, Public-Market Investors & Sovereign Principals:** Apply the Four-Category Conservation Filter (Categories I–IV, Chapter 1 & Appendix B) to eliminate Category I conservation-law write-offs. Back the horizontal enabling suppliers (tritium loops, 14.1 MeV walls, $0.01/W laser diodes, cryogenic targets, and Science-Based AI) that earn 2027+ cash flow across every fusion pathway, pair equity with lower-cost structured credit to capture 10x–142x pre-grid milestone step-ups across both private portfolios and public fusion equities, and hedge legacy energy portfolios in other sectors given fusion's unique first-principles ability to address up to 100% of global energy demand.
2. **For Hyperscalers, Electric Utilities & Industrial Off-Takers:** Lock scarce supplier capacity across Chapters 4–11 and reserve 50–250 MWe behind-the-meter AI compute power islands and brownfield coal/gas steam-repowering sites before competitors monopolize early order books and grid interconnections.
3. **For Policymakers, Regulators & Defense Principals:** Replace unappropriated R&D wish lists with conservation-gated public test-bed ledgers (Chapter 14) while enacting the Three-Class (Class Alpha, Class Beta, Class Gamma) export, remote-talent, and science-diplomacy architecture (Chapter 12). Fence weapons-adjacent secrets in Class Gamma, open a 90-day pre-cleared allied test-bed lane and Cleared Global

Workbench in Class Beta so vetted specialists keep working from where they live, and sustain Class Alpha basic plasma and particle-physics science diplomacy.

4. **For Scientists, Engineers & Founders:** Build the horizontal platform companies mapped in Chapters 2–11 and 13, cut physical hardware iteration cycles by 50%–66% through physics-constrained Science-Based AI (Chapter 9), and train the accredited Part 30 plant operators and technicians (Chapter 13) who will commission the commerical fleet.

# Contents

## FRONT MATTER & INTRODUCTION

## WHERE FUSION STILL BREAKS — THE FOUR Ts

### TRUST — CREDIBILITY & FIRST MARKETS (CH. 1–3)

### TECHNICAL — WALLS, FUEL, AI & DRIVERS (CH. 4–11)

### TERMS & TREATIES — REGULATORY GAPS (CH. 12–13)

### TRANCHES & TREASURY — FUNDING GAPS (CH. 14)

### CONCLUSION, APPENDICES & DISCLOSURES

# Introduction

## I.1 Convening Lineage, the Four Ts, and Scope of This Report

This report builds on a two-year trans-Atlantic and allied convening effort led by AE Blue Capital. Operating as both a think tank and an active frontier investor, AE Blue Capital co-organized the *Extreme Energy Workshop: From Breakthroughs to Commercialization* at Stanford University and SLAC National Accelerator Laboratory in California (16–17 May 2024). Opening interviews and plenary discussions featured journalists from *The New York Times* and the national press, two sitting U.S. national laboratory directors, and more than one hundred senior representatives from over forty leading fusion companies, investment institutions, research universities, and government agencies. That California workshop produced the September 2025 whitepaper *Extreme Energy in Time to Make a Difference: Advanced Energy Pathways, Ecosystems, and Policies* (Levy et al., 2025; OSF 10.31219/osf.io/sft3g), which framed >500 K extreme energy as a unified industrial domain, articulated “The Fusion Platform,” and recommended among its regional findings a dedicated San Francisco Bay Area extreme-energy hub. In 2025, AE Blue Capital then co-organized the *Three Lions* conference at The Royal Society in London, convening British, American, European, and Indo-Pacific scientific, financial, and policy leaders around the industrial buildout of commercial fusion. *Where Fusion Still Breaks* (Report AEC-TR-2026-081) follows directly from that arc, translating the 2024–2025 ecosystem thesis into a concrete, chapter-by-chapter engineering, regulatory, and capital ledger across the United States, the United Kingdom, France, Germany, Japan, and partner nations.

Across the fourteen chapters that follow, this report examines where fusion still breaks. We organize these bottlenecks under the Four Ts (Trust, Technical, Terms and Treaties [regulatory], and Tranches and Treasury [funding]), ordered deliberately so instituional credibility and early customer markets come first:

1. **Trust (Chapters 1–3):** Before a single ton of steel is ordered, commercial fusion breaks when investors, utilities, and policymakers cannot separate genuine engineering risk from thermodynamic impossibility, or when startups ask capital markets to wait a decade with zero revenue. Chapter 1 establishes a four-category conservation-law triage filter (Categories I–IV) that eliminates impossible pitches in an afternoon (+5.5 years acceleration). Chapter 2 shows how sub-breakeven 14.1 MeV fusion neutron sources earn audited commercial cash flow starting in 2027 by supplying hospital radioisotopes such as $^{99}Mo$, $^{177}Lu$, $^{67}Cu$, and $^{225}Ac$ (+6.0 years). Chapter 3 maps how dual-use defense, semiconductor, and space propulsion contracts validate fusion hardware and guarantee two-way careers for engineers ahead of utility grid interconnection (+4.5 years).
2. **Technical (Chapters 4–11):** Stepping inside the reaction chamber and its factory supply chain, eight engineering chapters trace the path of fuel, neutrons, targets, simulation, and driver light. Chapter 4 addresses unburned hydrogenic fuel trapping and permeation in chamber walls to hold mobilizable site tritium below the 500-gram regualtory threshold (+5.5 years). Chapter 5 details lithium breeding blankets achieving net Tritium Breeding Ratios ≥ 1.05 faster than 5.5%/yr radioactive decay (+6.0 years). Chapter 6 confronts 14.1 MeV neutron wall damage (~16 dpa/yr and ~180 appm helium embrittlement) via innovative neutron-thermal systems, flowing liquid walls, ultra-high-temperature ceramics, and 5-year modular cassettes (+6.5 years). Chapter 7 audits critical materials and shuttered optical and mineral supply lines, including continuous-pour Nd:glass, enriched $^{6}Li$, beryllium, tungsten, and detector crystals (+5.0 years). Chapter 8 examines 10 Hz mass production and in-flight optical tracking of <$0.35 cryogenic targets (+5.5

years). Chapter 9 shows how physics-constrained Science-Based AI and modular assembly shift fusion off a 2%–8% civil megaproject learning curve onto a 15%–20% factory curve (+6.5 years). Chapter 10 evaluates net wall-plug driver efficiency and fuel gain ($\eta_d G \geq 10$, +5.5 years), and Chapter 11 details how automated 200 mm GaAs wafer foundries and long-storage optics drive laser pump diodes from $0.40/W down to $0.01/W (+6.0 years).

3. **Terms and Treaties – Regulatory Gaps (Chapters 12–13):** Machines only generate revenue inside workable statutes, allied supply chains, and licensed control rooms. Chapter 12 pairs domestic U.S. NRC 10 CFR Part 30 and UK Energy Act 2023 s.156 certainty with a Three-Class (Class Alpha, Class Beta, Class Gamma) export, remote-talent, and science-diplomacy rulebook uniting North American, British, French, German, Japanese, and allied test-beds (+4.5 years). Chapter 13 quantifies the 62,500 to 190,000 accredited plant operators and tritium technicians needed to license and run a 250-plant modular fleet (+5.0 years).
4. **Tranches and Treasury – Funding Gaps (Chapter 14):** Chapter 14 reconciles expert R&D wish lists against obligated public test-bed ledgers while pairing equity with lower-cost structured project and research-backed credit (+5.0 years).

Chapter 15 then synthesizes how resolving the Four Ts informs strategic portfolio construction. It details cross-sector energy hedging across the $10 trillion energy market, sets out the immediate action ledger across all four reader cohorts, and looks ahead to future work beyond commercialization in forthcoming 2027 reports and books. Appendices A–D compile the sixteen governing equations, a one-page diligence tear-out, primary references, and the seven reference data tables (Tables 3–9), followed by *Acknowledgments*, *Conflicts of Interest and Legal Disclaimers*, and *About AE Blue Capital*. Figure 1 maps this architecture on a single canvas. It contrasts commercial fusion's FIA baseline trajectory without closing gaps in the Four Ts (~2032–2033 survey mode, with unclosed bottlenecks slipping into 2036–2050) against the accelerated trajectory after closing all fourteen gaps (commercial power plants accelerated by up to +6.5 years into 2028–2033, and commercial supplier revenue beginning in 2027). Many of the ideas introduced across these chapters (including three-class science diplomacy, Science-Based AI learning curves, brownfield coal repowering, and post-commercialization governance) are substantial subjects in their own right. We touch on them concisely here to establish their role in the integrated commercialization ledger and expand them in dedicated forthcoming reports and books in 2027 and beyond.

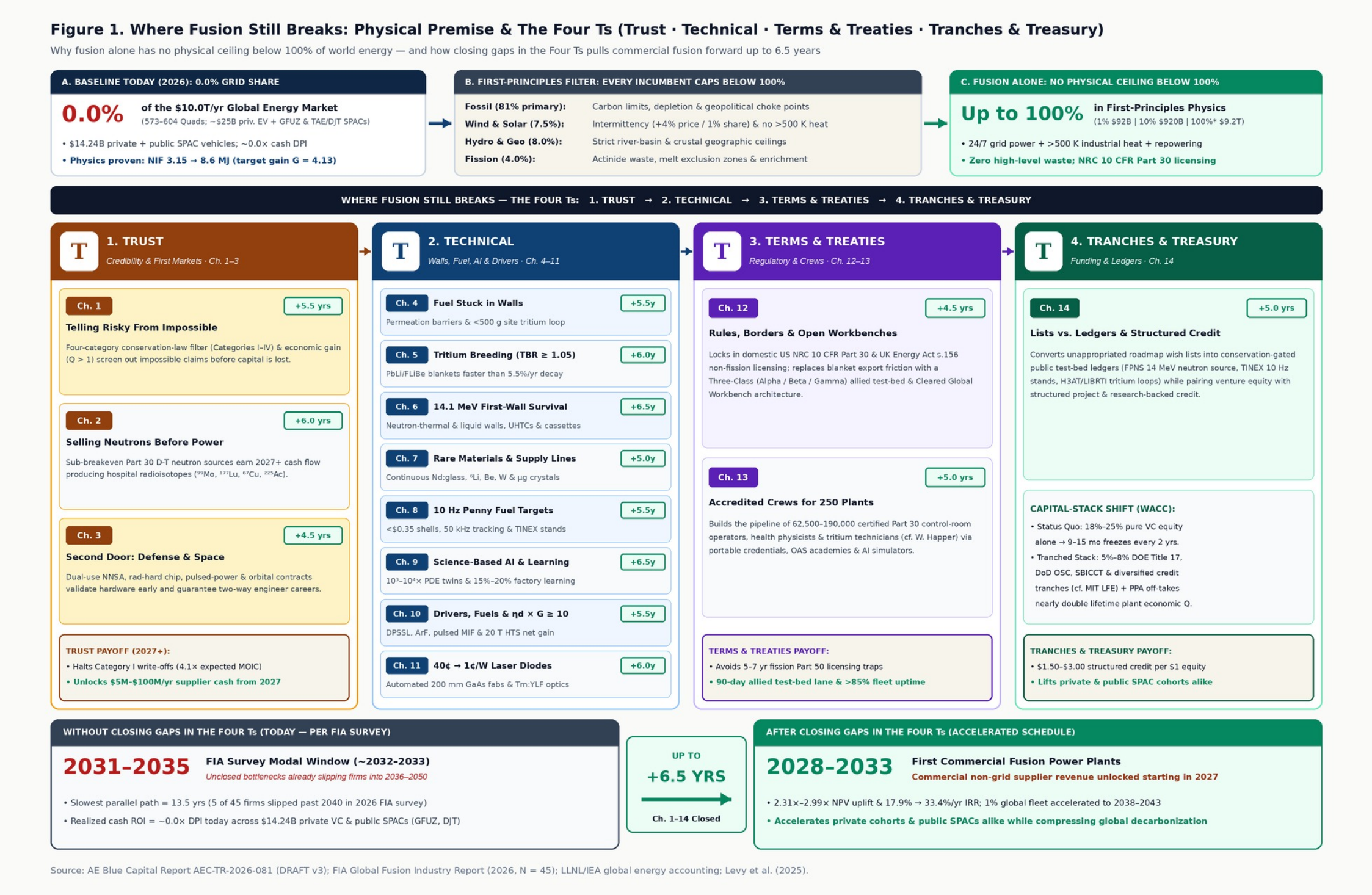

*Figure 1 — Physical premise and the Four Ts (Trust, Technical, Terms & Treaties, and Tranches & Treasury): without closing gaps in the Four Ts (today), industry expectations center around 2031–2035 (~2032–2033 FIA mode, with unclosed gaps slipping into 2036–2050); closing Chapters 1–14 accelerates commercial power plants by up to +6.5 years into 2028–2033 and unlocks supplier revenue starting in 2027.*

## I.2 The Commercial Timeline

When will commerical fusion arrive? Every year, the Fusion Industry Association polls the world's fusion developers ($N = 45$ responding companies in the July 2026 sixth annual report) on a direct question: *“When will the first fusion plant deliver commercial electricity?”* (FIA, 2026a, p. 21). Figure 2 plots that empirical FIA survey distribution alongside the schedule acceleration calculated from the parallel critical-path mathematical model in Section I.3 below.

Industry expectations center squarely in the 2031–2035 modal window (centered around 2032–2033). That five-year window captured 21 of 45 companies (46.7%) in the 2025 survey and 16 of 45 companies (35.6%) in the 2026 survey, followed by 13 companies (28.9%) in 2036–2040, 9 (20.0%) in 2041–2045, 3 (6.7%) in 2046–2050, 1 (2.2%) after 2050, and 3 (6.7%) in 2026–2030 (FIA, 2026a). Notice the warning hidden inside two consecutive annual surveys. Between 2025 and 2026, even as NIF pushed target gain to a record $G = 4.13$ (8.6 MJ), five fusion developers slipped out of the 2031–2035 modal window into 2041–2050. Plasma physics did not slip. Unclosed engineering, supply-chain, and funding layers slipped. Sixty-four percent of companies cited neutron-resilient wall materials and power efficiency as acute obstacles, while 69% of suppliers reported lacking sufficient order visibility to invest in manufacturing capacity (FIA, 2026a, 2026b). As the schematic arrows in Figure 2 show, retiring Chapters 1–14 across horizontal platform suppliers and Science-Based AI reverses that rightward drift, accelerating commercial power-plant delivery leftward by up to +6.5 years toward 2028–2033 and pulling first commercial non-grid revenue (Chapters 2, 3, 7, 9, 11) leftward into 2027–2029.

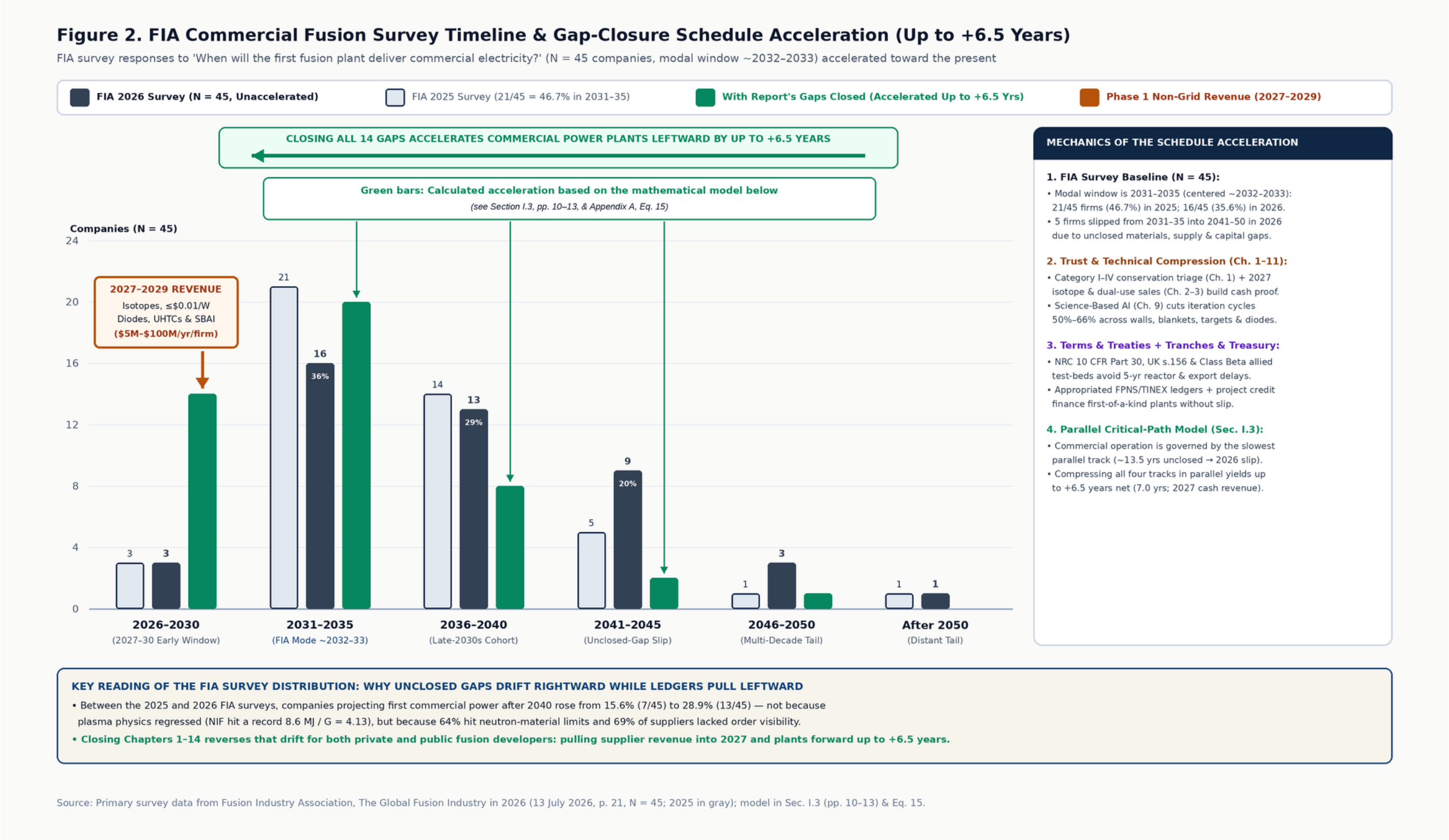

*Figure 2 — Empirical FIA Global Fusion Industry Survey distribution (“When will the first fusion plant deliver commercial electricity?”, N = 45 responses, centered ~2032–2033) and the schedule acceleration (up to +6.5 years) calculated from the parallel critical-path mathematical model in Section I.3 and Equation 15.*

## I.3 Publics and Privates

Two fair questions arise immediately from Figure 2. First, where does each chapter's +4.5- to +6.5-year schedule acceleration come from physically and operationally? Second, if fourteen chapters deliver +77.0 cumulative subsystem-years of acceleration across the industry, why does commercial power-plant delivery move forward by up to +6.5 years rather than seventy-seven? Both answers follow directly from paralllel critical-path network algebra and discounted cash-flow compounding (Equation 15 in Appendix A and Table 6 in Appendix D).

1. **Parallel Critical-Path Network Math (PERT/CPM) and the Weakest-Link Trap:** Building a commercial fusion power plant from $t_0 = 2026$ is not a single serial chain. It is a directed acyclic project network spanning four parallel gap tracks that must all converge before commercial operation date ($T_{COD}$): Track A covers Trust, Conservation Diligence, and Early Commercial Markets (Chapters 1–3, peaking at $\tau_{1,0} = 10.5$ years on unscreened capital allocation and $\tau_{2,0} = 8.5$ years when waiting for grid power); Track B covers Chamber Armor, Closed Fuel Cycle, and Critical Materials (Chapters 4–7, where status-quo 14.1 MeV first-wall qualification sets the primary binding path at $\tau_{6,0} = 13.5$ years, 2037–2041); Track C covers Targets, Science-Based AI Simulation, Drivers, and Diode Foundries (Chapters 8–11, co-binding at $\tau_{9,0} = 13.0$ years for stick-built iteration and $\tau_{11,0} = 12.0$ years for GaAs diode foundries); and Track D covers Terms & Treaties and Tranches & Treasury (Chapters 12–14, peaking at $\tau_{13,0} = 10.0$ years and $\tau_{14,0} = 10.0$ years). Because a power plant cannot export commercial megawatts until *every* parallel subsystem on its critical path $p \in P$ is trusted, qualified, supplied, licensed, staffed, and financed, commercial grid arrival obeys the parallel maximum identity:

**Parallel Critical-Path Envelope:** $T_{COD} = t_0 + \max_p \sum_{i \in p} \tau_i$

That single $\max_p$ operator governs two operationl realities across the entire sector. First, it explains why individual chapter accelerations do not sum linearly on the calendar. Fourteen parallel supplier, test-bed, regulatory, and credit workstreams deliver +77.0 cumulative subsystem-years of acceleration (+30.0 years of hardware loop acceleration, +26.5 years of external queue elimination, and +20.5 years of capital de-serialization; see Table 6 in Appendix D). Acting simultaneously, they shift the longest binding path $\max_p$ from $\tau_{6,0} = 13.5$ years (Ch. 6) and $\tau_{9,0} = 13.0$ years (Ch. 9) down to $\tau_{6,accel} = 7.0$ years and $\tau_{9,accel} = 6.5$ years. That shift yields a net commercial plant schedule acceleration of $\Delta T_{COD} = 13.5 - 7.0 = +6.5$ years (pulling fleet-ready pilot plants from 2034–2040 into 2028–2033). Meanwhile, non-grid medical-isotope and dual-use suppliers on Track A unlock commercial revenue +6.0 years earlier in 2027 ($\tau_2$: 8.5 → 2.5 years). Second, $\max_p$ exposes the *weakest-link slippage trap*. Retiring plasma physics alone while leaving even *one* parallel track unclosed (an unverified 14.1 MeV wall in Ch. 6, an unbuilt diode fab in Ch. 11, an unaccredited Part 30 crew in Ch. 13, or an unfunded equity valley in Ch. 14) pins $\max_p$ near ~13.5+ years ($\Delta T_{COD} \approx 0$). One unclosed track stalls the entire plant.

1. **Three-Term Subsystem Acceleration Identity (Equation 15) and Worked Audit:** Inside each chapter $i \in \{1, \ldots, 14\}$, status-quo duration $\tau_{i,0}$ decomposes into three additive physical and institutional clocks: hardware design-build-test loops, external queue waits, and fundraising halts:

**Three-Term Subsystem Identity:** $\tau_{i,0} = N_{i,0}\ \delta t_{i,0} + \Delta t_{i,queue} + \Delta t_{i,cap}$, $\Delta t_i = \tau_{i,0} - \tau_{i,accel} = +(\Delta t_{loop,i} + \Delta t_{queue,i} + \Delta t_{cap,i})$

Each positive acceleration term represents an auditable mechanism. Under *Hardware Loop Acceleration* ($\Delta t_{loop,i} = N_{i,0}\ \delta t_{i,0} - N_{i,AI}\ \delta t_{i,plat}$, summing to +30.0 subsystem-years across Chapters 1–14), physics-constrained Science-Based AI PDE/PIC surrogates running $10^3$–$10^4\times$ faster than brute-force codes (Ch. 9) cut required physical build cycles $N_i$ by 50%–66%. Meanwhile, modular factory skids shift unit duration $\delta t_i$ from 2%–8% stick-built rework onto a 15%–20% factory learning curve. Under *External Queue Acceleration* ($\Delta t_{queue,i}$, summing to +26.5 subsystem-years), domestic 10 CFR Part 30 / UK s.156 licensing, 90-day Class Beta allied access to operating UKAEA H3AT/LIBRTI, Spain's IFMIF-DONES, French CEA/WEST, German KIT/W7-X, Japanese QST/UNITY-2, and DOE TINEX stands (Ch. 12), and reconstituted Nd:glass, $^6Li$, and 200 mm GaAs foundries (Ch. 7, 11) replace multi-year permitting, test-facility, and cold-restart queues. Under *Capital and First-Market Acceleration* ($\Delta t_{cap,i}$, summing to +20.5 subsystem-years), 2027+ isotope and dual-use customer contracts (Ch. 2–3) paired with structured project credit, sovereign equipment loans, and diversified research-backed debt tranches (Ch. 14) eliminate the 9-to-15-month procurment freezes that hit standalone startups every two years between equity rounds. *Worked Audit: Chapter 6 (14.1 MeV First Wall, Primary Critical-Path Anchor):* Under the status quo, qualifying solid first-wall armor takes $\tau_{6,0} = 13.5$ years (2037–2041) = 7.5 years of serial hardware loops ($N_{6,0} = 3$ build-irradiate-autopsy campaigns × $\delta t_{6,0} = 2.5$ years) + 4.0 years waiting on unbuilt domestic volumetric 14 MeV neutron sources (FPNS) and code cases + 2.0 years across two mid-program equity stalls. Closing the gaps cuts that path to $\tau_{6,accel} = 7.0$ years (2030–2034): innovative neutron-thermal systems, flowing liquid walls, and 5-year modular ODS/UHTC cassettes guided by SLAC LCLS-II femtosecond X-ray data and atomistic SBAI defect twins cut physical campaigns to $N_{6,AI} = 2$ cycles × 2.25 years = 4.5 years ($\Delta t_{loop,6} = +3.0$ yrs). Testing immediately on private Part 30 D-T stands (Ch. 2) and allied Class Beta coupons at IFMIF-DONES and LIBRTI cuts queue wait to 1.5 years ($\Delta t_{queue,6} = +2.5$ yrs). In parallel, hypersonic

UHTC cash flow plus structured equipment credit trim financing friction to 1.0 year ($\Delta t_{cap,6} = +1.0$ yr), totaling $\Delta t_6 = +(3.0 + 2.5 + 1.0) = +6.5$ years of schedule acceleration.

1. **Private and Public-Market (SPAC) ROI Baseline (~0.0x Cash DPI Today) and Present-Value Uplift:** Through December 2026, commercial grid fusion output is 0 MWh ($0.00), and realized cash return on investment (Distributions to Paid-In Capital, DPI) across both private venture vehicles and public-market SPAC fusion listings is confirmed at ~0.0x (Figure 3). On the private ledger, $14.24 billion invested across 56 private fusion companies sits at ~$25.0 billion in unrealized paper value (~1.75x TVPI; FIA, 2026a), while the average developer still requires $2.7 billion ($694M median) for its first commercial plant. On the public-market SPAC ledger, General Fusion (NASDAQ: GFUZ) completed its merger with Spring Valley Acquisition Corp. III and listed on Nasdaq in July 2026, trading around ~$0.35B–$0.39B market capitalization against >$430M+ in cumulative invested capital (~0.85x paid-in capital and 0.0x cash distributions). In parallel, TAE Technologies announced an all-stock merger valued above $6.0 billion with Trump Media & Technology Group (NASDAQ: DJT) in December 2025 following >$1.6 billion in prior private funding, giving public-market investors direct liquid exposure to fusion milestones while remaining pre-revenue on grid power. Accelerating commercial revenues and plant COD by $\Delta T = +6.0$ to $+6.5$ years transforms economics across both private and public cohorts through four compounding effects:
   - **Net Present Value Multiplier:** At institutional deep-tech discount rates of $r = 15\%$ to $20\%$/yr, accelerating a commercial cash-flow stream by $\Delta T = +6.0$ years multiplies present value today by $PV_{accel} / PV_{base} = (1 + r)^{\Delta T} = (1.15)^6 = 2.31\times$ to $(1.20)^6 = 2.99\times$ (reaching $2.48\times$ to $3.27\times$ at $\Delta T = +6.5$ years) without adding a single megawatt of nameplate capacity.
   - **Annualized IRR Expansion (Equation 14):** Because $IRR = MOIC^{1/t} - 1$, compressing holding duration $t$ in the exponent dominates raw exit multiples. A $10\times$ pre-grid milestone multiple earned over an unaccelerated 14-year valley yields $10^{1/14} - 1 = 17.9\%$/yr, whereas earning that same $10\times$ multiple in 8 years (+6.0 years acceleration) yields $10^{1/8} - 1 = 33.4\%$/yr (+1,550 basis points); across a $40\times$ Stage 2 step-up, annualized IRR rises from 30.1%/yr (14 years) to 58.6%/yr (8 years).
   - **Lower Cost of Capital Inside Economic Q (Equation 16):** Pairing 2027+ Phase 1–2 commercial supplier revenues ($5M–$100M/yr per firm across Ch. 2, 3, 6, 7, 9, 11, surpassing $10B/yr ecosystem-wide by 2030) with diversified debt-tranched fusion funds and sovereign credit facilities (Alhamdan et al., 2023; Whyte, Lo et al., 2026) lowers WACC from 18%–25% venture equity into 5%–8% structured credit (DOE Title 17, DoD OSC, SBICCT). That shift nearly doubles lifetime plant $Q_{econ}$, accelerates 1.0x cash payback from ~2037 into 2030–2031 (+6.5 years), and compounds realized ROI past 11x by 2042.
   - **Direct Acceleration Benefit for Public-Market Shareholders (GFUZ, TAE/DJT & Future Listings):** Separate from establishing today's ~0.0x cash baseline, closing the fourteen gaps in this report equally accelerates the publicly traded fusion companies. Publicly listed developers such as General Fusion (liquid-metal magnetized target fusion needing tritium breeding, liquid-wall loops, Part 30 crew credentials, and project credit) and TAE Technologies (beam-driven field-reversed configuration needing harsh-environment diagnostics, power-handling walls, Science-Based AI control, and non-grid isotope/beam revenue bridges) confront the exact same horizontal bottlenecks as private peers. Retiring Chapters 1–14 across shared industry suppliers and public test-beds accelerates commercial milestones and cash generation by +5.0 to +6.5 years for public-market equity investors alongside private venture and credit allocators.

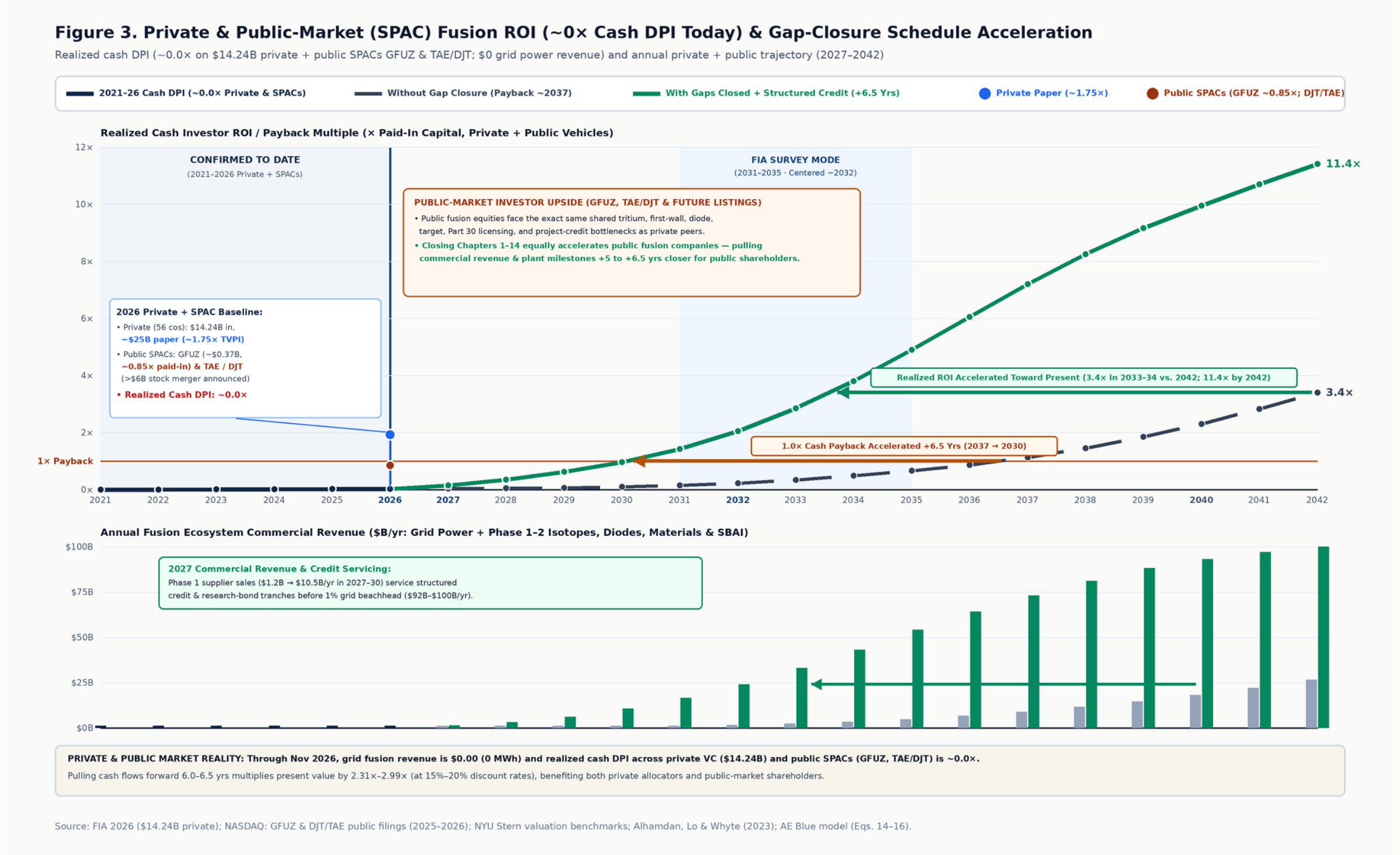

*Figure 3 – Confirmed realized cash investor ROI to date (~0.0x DPI across $14.24B private VC and public SPACs NASDAQ: GFUZ [~0.85x paid-in] and TAE/DJT) and annual private + public trajectory (2027–2042) showing the $(1 + r)^6 = 2.31\times–2.99\times$ NPV uplift, 17.9% → 33.4%/yr IRR expansion, and equal schedule acceleration (+6.0 to +6.5 years) for public-market shareholders.*

## I.4 Private Sector Investment

Global energy valuation arithmetic reinforces why instituional capital is moving into fusion's enabling layers. Applying Professor Aswath Damodaran's NYU Stern EV/Sales multiples across the global energy revenue base bounds public enterprise value between $6.0 trillion and $33.6 trillion, centered at $15.0 trillion EV today (Damodaran, 2026; Bloomberg Intelligence, 2024; Table 1):

**Table 1. Global Energy Market Sizing, NYU Stern EV/Sales Multiples, and Fusion's Valuation Arbitrage.** Sources: LLNL (2024); Energy Institute (2025); Damodaran (2026); Bloomberg Intelligence (2024); AE Blue Capital market ledgers (2023–2026).

| Energy Sector / Valuation Cohort | Global Revenue / Scale Benchmark | EV / Sales Multiple (NYU Stern / BI) | Implied Sector Enterprise Value (EV) | Per-GW Valuation Multiple & Structural Market Ceiling |
| --- | --- | --- | --- | --- |
| **Coal & Related Extraction** | ~$1.2T/yr (~26.5% primary; ~35% elec.) | 0.58x EV/Sales | ~$0.7T – $4.9T | Single-digit EV/GW; secular terminal decline via carbon & particulate mandates |
| **Oil & Gas (Integrated & E&P)** | ~$4.5T/yr (~54.5% primary; ~23% elec.) | 1.15x EV/Sales | ~$5.2T – $9.7T (Exxon/Chevron/Aramco) | Single-digit EV/GW; resource depletion, Scope 1–3 emissions & geopolitical choke points |
| **Regulated Electric Utilities & Power** | ~$1.8T/yr growing to $3.9T by 2032 | 1.80x – 2.30x EV/Sales | ~$3.5T – $5.0T | Grid-constrained; $2.2T/yr clean transition capex burden (IEA, 2025) |
| **Green & Renewable Energy (Wind/Solar)** | ~$0.8T/yr (~7.5% primary; ~14% elec.) | 4.28x EV/Sales | ~$3.4T ($33.6T if applied to $8.4T) | **17x EV per GW** vs. fossil incumbents; capped by intermittency & storage cliffs |
| **Commercial Fusion Energy (0% → 1%–100%)** | **0.0% share today** ($14.24B priv. + GFUZ/DJT SPACs) | **2.50x – 5.50x+ Tech / Infra** | *$450B–$600B (1%) → $3.5T–$4.5T (10%) → $25T–$40T (100%) | *Only source physically capable of 100% capture in principle (100% = speculative ceiling) |

Figure 4 illustrates how those valuation multiples translate across global primary-energy market shares. Commercial fusion advances from 0.0% grid output today into a 1% commercial beachhead (~6 Quads/yr, $84B–$100B/yr revenue), a 10% mainstream baseload and industrial-heat pillar (~60 Quads/yr, $840B–$1.0T/yr revenue), and the long-term 100% physical asymptote.

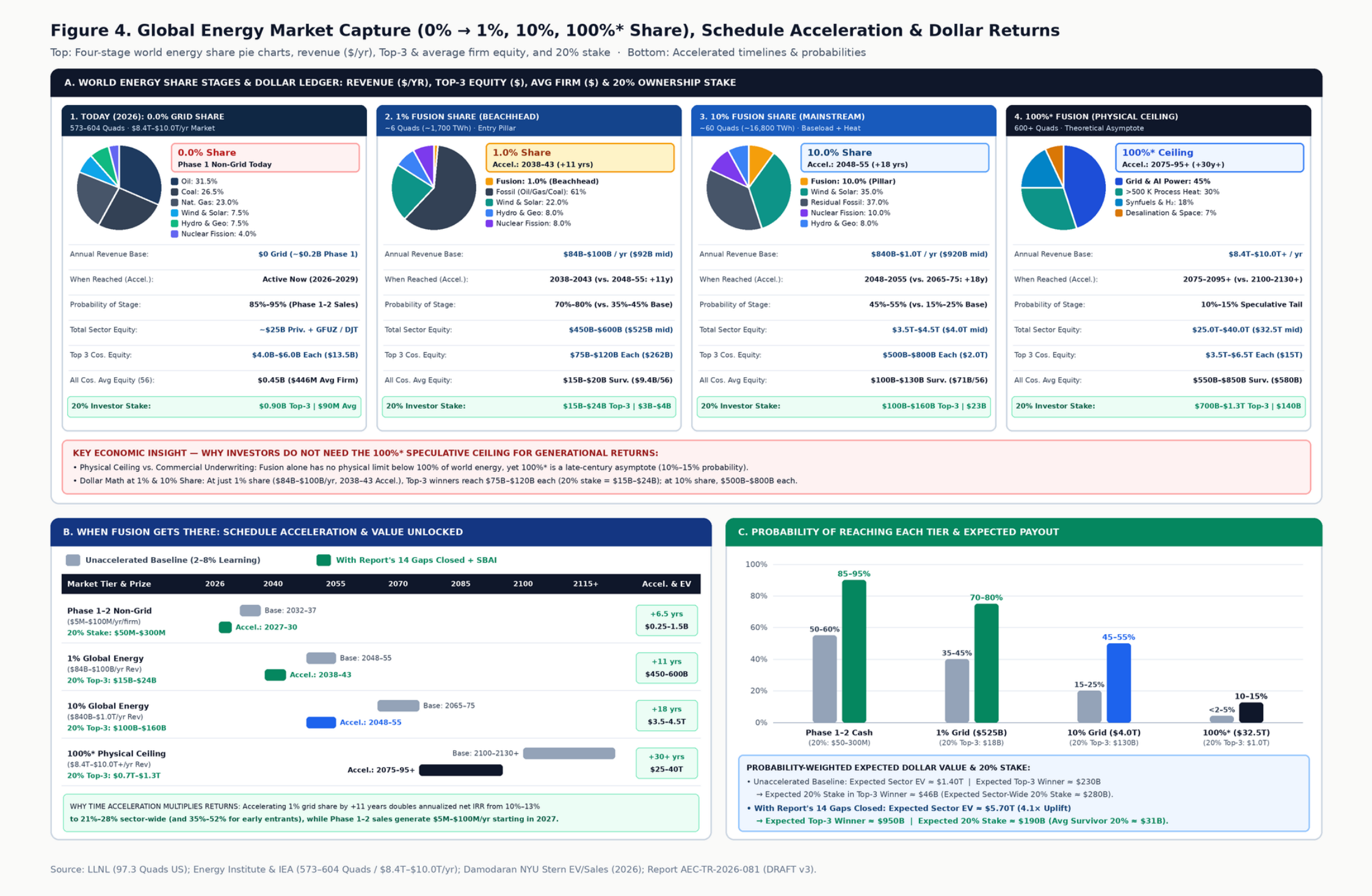

*Figure 4 — Global energy market pie charts (0% share today → 1% beachhead, 10% pillar, and 100% speculative ceiling), accelerated timelines (+6.5 yrs plant COD; +11 yrs to 1%; +18 yrs to 10%), and exact dollar returns.*

Figure 5 and Table 3 in Appendix D connect those four capture tiers directly to pre-grid equity compounding. Under the Enhanced Milestone Model (EMM, Equation 14), $V(t_J) = V_0 \prod_{k=1}^{J} M_k$, private leaders such as Commonwealth Fusion Systems (~$300M early capital to ~$6.0B–$8.0B valuation; 20% stake = ~$1.2B–$1.6B), Helion Energy ($21M to $3.7B–$5.4B; 20% stake = $0.74B–$1.08B), and Zap Energy ($25M to $0.7B) price discrete hardware risk-retirement milestones years ahead of grid power. European and Japanese peers (Proxima Fusion, Focused Energy, Marvel Fusion, Renaissance Fusion, Kyoto Fusioneering, Helical Fusion) and public SPAC cohorts General Fusion (NASDAQ: GFUZ) and TAE Technologies (NASDAQ: DJT announced merger >$6.0B) follow the same valuation staircase. Full scenario ledgers across 0%, 1%, 10%, and 100% capture appear in Table 3 in Appendix D.

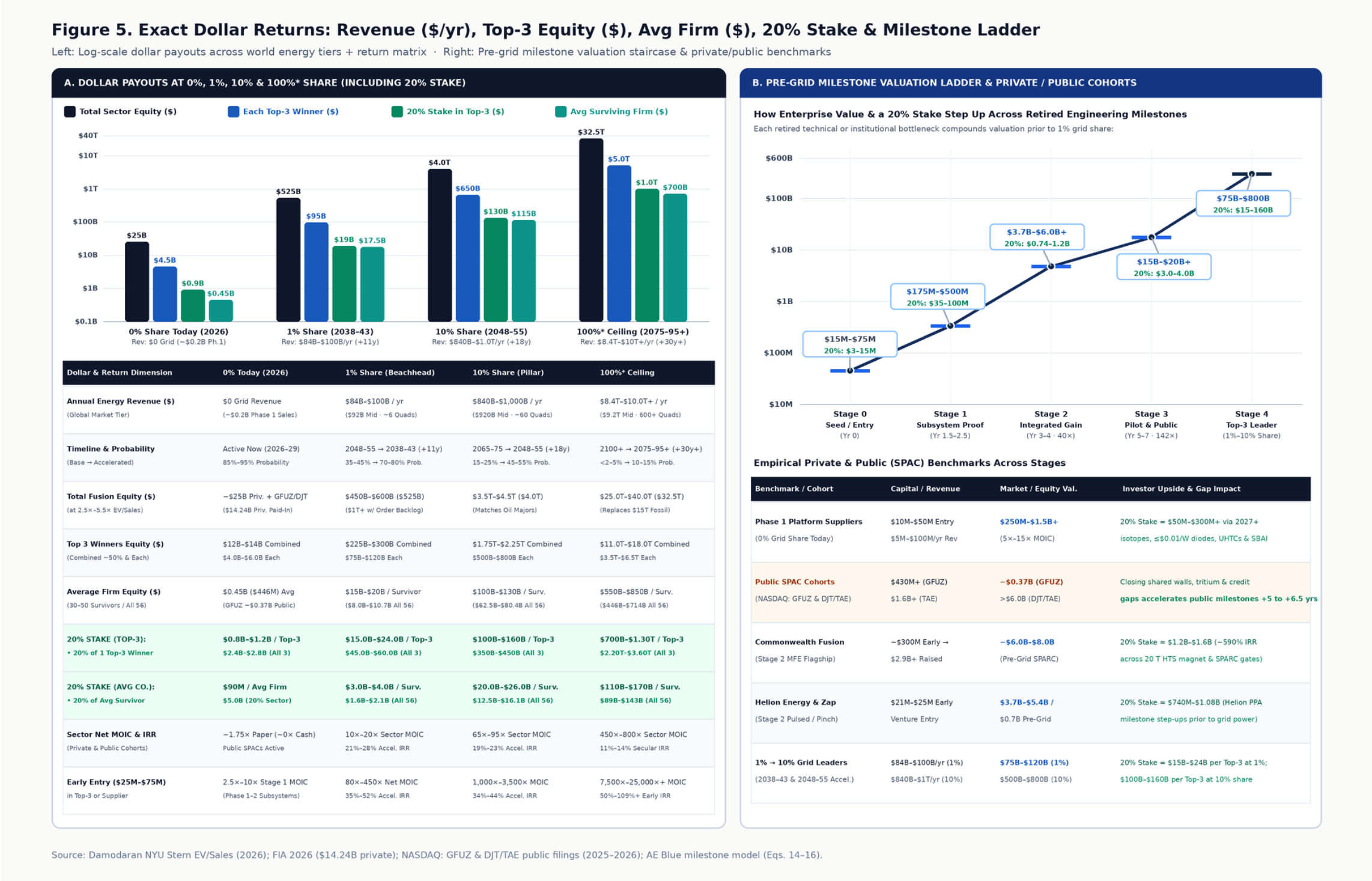

| Dollar & Return Dimension | 0% Today (2026) | 1% Share (Beachhead) | 10% Share (Pillar) | 100%* Ceiling |
| --- | --- | --- | --- | --- |
| **Annual Energy Revenue ($)**<br>(Global Market Tier) | $0 Grid Revenue<br>(~$0.2B Phase 1 Sales) | $84B–$100B / yr<br>($92B Mid · ~6 Quads) | $840B–$1,000B / yr<br>($920B Mid · ~60 Quads) | $8.4T–$10.0T+ / yr<br>($9.2T Mid · 600+ Quads) |
| **Timeline & Probability**<br>(Base → Accelerated) | Active Now (2026–29)<br>85%–95% Probability | 2048–55 → 2038–43 (+11y)<br>35–45% → 70–80% Prob. | 2065–75 → 2048–55 (+18y)<br>15–25% → 45–55% Prob. | 2100+ → 2075–95+ (+30y+)<br><2–5% → 10–15% Prob. |
| **Total Fusion Equity ($)**<br>(at 2.5×–5.5× EV/Sales) | ~$25B Priv. + GFUZ/DJT<br>($14.24B Priv. Paid-In) | $450B–$600B ($525B)<br>($1T+ w/ Order Backlog) | $3.5T–$4.5T ($4.0T)<br>(Matches Oil Majors) | $25.0T–$40.0T ($32.5T)<br>(Replaces $15T Fossil) |
| **Top 3 Winners Equity ($)**<br>(Combined ~50% & Each) | $12B–$14B Combined<br>$4.0B–$6.0B Each | $225B–$300B Combined<br>$75B–$120B Each | $1.75T–$2.25T Combined<br>$500B–$800B Each | $11.0T–$18.0T Combined<br>$3.5T–$6.5T Each |
| **Average Firm Equity ($)**<br>(30–50 Survivors / All 56) | $0.45B ($446M) Avg<br>(GFUZ ~$0.37B Public) | $15B–$20B / Survivor<br>($8.0B–$10.7B All 56) | $100B–$130B / Surv.<br>($62.5B–$80.4B All 56) | $550B–$850B / Surv.<br>($446B–$714B All 56) |
| **20% STAKE (TOP-3):**<br>**• 20% of 1 Top-3 Winner** | **$0.8B–$1.2B / Top-3**<br>**$2.4B–$2.8B (All 3)** | **$15.0B–$24.0B / Top-3**<br>**$45.0B–$60.0B (All 3)** | **$100B–$160B / Top-3**<br>**$350B–$450B (All 3)** | **$700B–$1.30T / Top-3**<br>**$2.20T–$3.60T (All 3)** |
| **20% STAKE (AVG CO.):**<br>**• 20% of Avg Survivor** | **$90M / Avg Firm**<br>**$5.0B (20% Sector)** | **$3.0B–$4.0B / Surv.**<br>**$1.6B–$2.1B (All 56)** | **$20.0B–$26.0B / Surv.**<br>**$12.5B–$16.1B (All 56)** | **$110B–$170B / Surv.**<br>**$89B–$143B (All 56)** |
| **Sector Net MOIC & IRR**<br>(Private & Public Cohorts) | ~1.75× Paper (~0× Cash)<br>Public SPACs Active | 10×–20× Sector MOIC<br>21%–28% Accel. IRR | 65×–95× Sector MOIC<br>19%–23% Accel. IRR | 450×–800× Sector MOIC<br>11%–14% Secular IRR |
| **Early Entry ($25M–$75M)**<br>in Top-3 or Supplier | 2.5×–10× Stage 1 MOIC<br>(Phase 1–2 Subsystems) | 80×–450× Net MOIC<br>35%–52% Accel. IRR | 1,000×–3,500× MOIC<br>34%–44% Accel. IRR | 7,500×–25,000×+ MOIC<br>50%–109%+ Early IRR |

**Empirical Private & Public (SPAC) Benchmarks Across Stages**

| Benchmark / Cohort | Capital / Revenue | Market / Equity Val. | Investor Upside & Gap Impact |
| --- | --- | --- | --- |
| **Phase 1 Platform Suppliers**<br>(0% Grid Share Today) | $10M–$50M Entry<br>$5M–$100M/yr Rev | **$250M–$1.5B+**<br>(5×–15× MOIC) | 20% Stake = $50M–$300M+ via 2027+<br>isotopes, ≤$0.01/W diodes, UHTCs & SBAI |
| **Public SPAC Cohorts**<br>(NASDAQ: GFUZ & DJT/TAE) | $430M+ (GFUZ)<br>$1.6B+ (TAE) | **~$0.37B (GFUZ)**<br>>$6.0B (DJT/TAE) | Closing shared walls, tritium & credit<br>**gaps accelerates public milestones +5 to +6.5 yrs** |
| **Commonwealth Fusion**<br>(Stage 2 MFE Flagship) | ~$300M Early →<br>$2.9B+ Raised | **~$6.0B–$8.0B**<br>(Pre-Grid SPARC) | 20% Stake ≈ $1.2B–$1.6B (~590% IRR<br>across 20 T HTS magnet & SPARC gates) |
| **Helion Energy & Zap**<br>(Stage 2 Pulsed / Pinch) | $21M–$25M Early<br>Venture Entry | **$3.7B–$5.4B /**<br>$0.7B Pre-Grid | 20% Stake ≈ $740M–$1.08B (Helion PPA<br>milestone step-ups prior to grid power) |
| **1% → 10% Grid Leaders**<br>(2038–43 & 2048–55 Accel.) | $84B–$100B/yr (1%)<br>$840B–$1T/yr (10%) | **$75B–$120B (1%)**<br>$500B–$800B (10%) | 20% Stake = $15B–$24B per Top-3 at 1%;<br>$100B–$160B per Top-3 at 10% share |

Source: Damodaran NYU Stern EV/Sales (2026); FIA 2026 ($14.24B private); NASDAQ: GFUZ & DJT/TAE public filings (2025–2026); AE Blue milestone model (Eqs. 14–16).

*Figure 5 — Exact dollar returns across 0% → 1% → 10% → 100% scenarios and Enhanced Milestone Model (EMM) pre-grid valuation staircase across private leaders and public SPAC cohorts (+6.0 yrs schedule acceleration; see Table 3 in Appendix D).*

## I.5 Public Policy and Governance: The Fusion Platform

Commercial fusion's industrial stack organizes into four horizontal platform layers intersecting Chapters 1–14 (Figure 6). Introduced in the 2025 Stanford–SLAC whitepaper (Levy et al., 2025) and refined at The Royal Society's 2025 *Three Lions* conference, those four layers organize the full industrial stack. Layer 01, Matter in Extremes, spans burning-plasma physics, >1 Mbar HEDP, 14.1 MeV radiation damage, innovative neutron-thermal and liquid walls, and critical minerals. Layer 02, Enabling Intelligence and Science-Based AI, covers multi-physics PDE/PIC digital twins, closed-loop plasma/laser control, radiation-hardened diagnostics, and adaptive operator simulation. Layer 03, Machine Systems, comprises drivers, semiconductor diodes, HTS magnets, 10 Hz target factories, tritium blankets and exhaust loops, and medical-isotope ports. Layer 04, Scale Institutions, encompasses risk-informed Part 30/s.156 regulation, public test-bed ledgers, structured project credit, Class Alpha/Beta/Gamma allied collaboration, and accredited plant workforce pipelines.

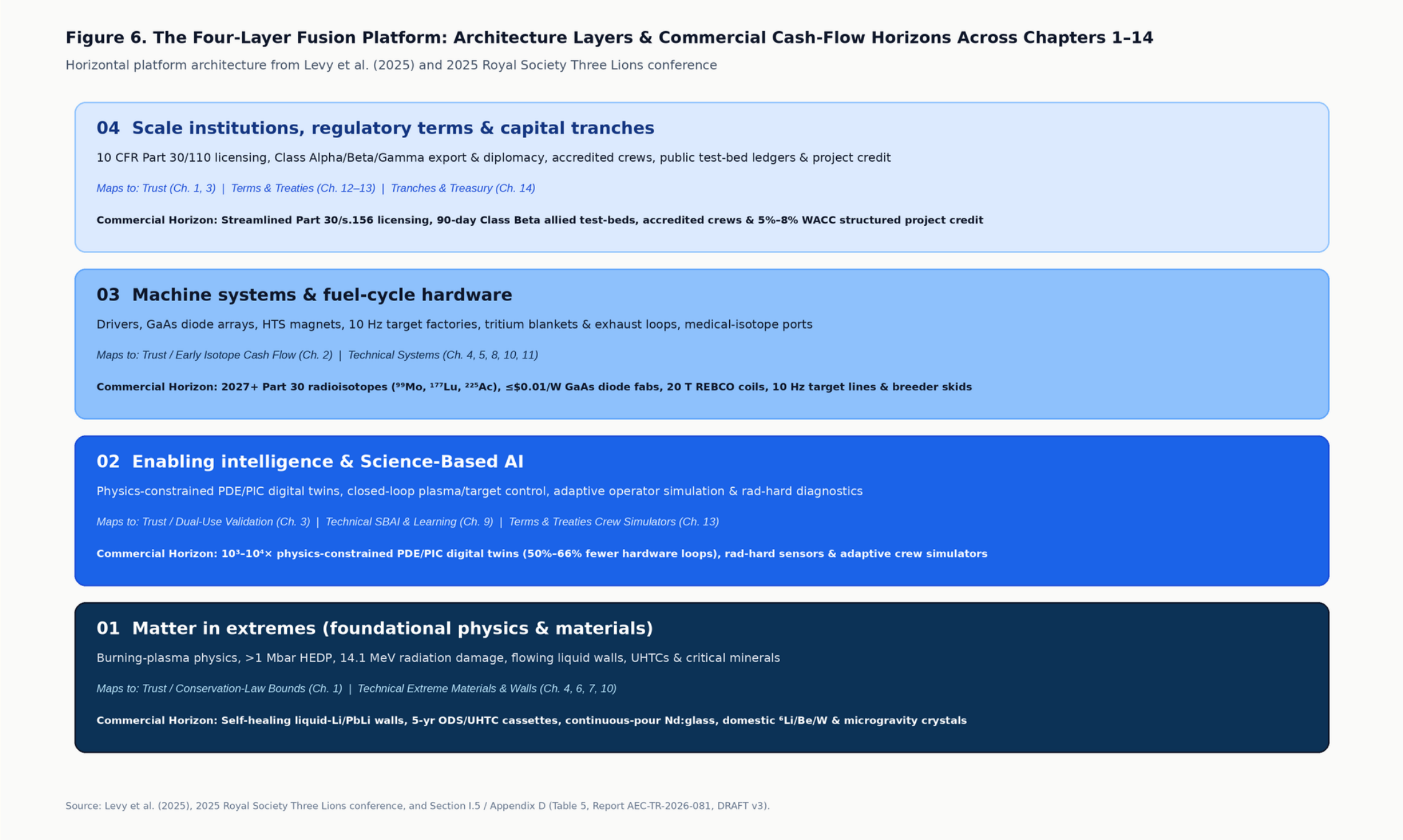

*Figure 6 – The Four-Layer Fusion Platform mapping Trust (Ch. 1–3), Technical (Ch. 4–11), Terms & Treaties (Ch. 12–13), and Tranches & Treasury (Ch. 14) across Matter in Extremes, Enabling Intelligence, Machine Systems, and Scale Institutions, with commercial cash-flow horizons from 2027 to grid fleet scale.*

Two primary empirical baselines anchor our audit across the public and private fusion ecosystem (detailed in Tables 4 and 5 in Appendix D). They are complemented by structured technical discussions across private and publicly listed core and enabling-platform developers, research universities (Stanford, Princeton, UC Berkeley, MIT, Oxford, Cambridge, Technical University of Munich, École Polytechnique, Osaka University, University of Tokyo), and sovereign regulators. Our audit also draws on national laboratories across the United States and the United Kingdom (SLAC, LLNL, NRL, INL, PPPL, LLE, Sandia, and UKAEA Culham). European and Asian laboratory inputs span France's CEA Cadarache/WEST and Laser Mégajoule, Germany's Max Planck IPP Greifswald, KIT Karlsruhe, and Fraunhofer ILT, Japan's QST Naka, NIFS Toki, and Osaka University ILE, Spain's IFMIF-DONES, Italy's ENEA Frascati, and Korea's KFE KSTAR:

1. **The DOE Inertial Fusion Energy Basic Research Needs (BRN), FESAC & Allied National Roadmaps (DOE, 2023; FESAC, 2020; NASEM, 2021):** Following NIF's December 2022 ignition shot, DOE's 2023 IFE BRN report codified the technology-neutral net-electricity rule $\eta_d G \geq 10$ (Equation 2) and cataloged twelve Priority Research Opportunity groups across target coupling (Ch. 10), 10 Hz target injection (Ch. 8, funded via DOE's February 2025 $105M FIRE/TINEX awards), diode-pumped drivers (Ch. 11), tritium fuel cycles and 14 MeV walls (Ch. 4–6), Science-Based AI (Ch. 9), IFE-STAR hubs ($42M across CSU, Rochester, and LLNL/SLAC/Stanford), and workforce (Ch. 3, 13). Simultaneously, allied governments launched major parallel programs: Britain committed >£616M to STEP at West Burton alongside UKAEA Culham's H3AT and £200M LIBRTI tritium test-beds; Germany enacted its €1 billion BMBF *Fusion 2040* federal initiative anchoring stellarator and laser-IFE consortia around Max Planck IPP's Wendelstein 7-X, KIT, and Fraunhofer; France paired ITER host infrastructure at Cadarache with CEA's WEST long-pulse tungsten tokamak, Laser Mégajoule, and *France 2030* industrial photonics (Thales, Renaissance Fusion); and Japan coupled its Cabinet Office *Fusion Energy Innovation Strategy* and the 2024 U.S.–Japan MORE Partnership with QST's JT-60SA superconducting tokamak, Osaka University's fast-ignition laser program, and private blanket/fuel-cycle loops (Kyoto Fusioneering, Helical Fusion, EX-Fusion). Yet across the Western ledger, critical test-beds remain uneven: private capital has crowded into headline plasma drivers while underfunding the volumetric neutron sources, fuel loops, and target factories that turn shots into power plants (Ch. 14).

2. **The Fusion Industry Association's 2026 Global & Supply-Chain Reports and Public SPAC Filings (FIA, 2026a, 2026b):** Across $14.24B cumulative private funding (Figure 7), public SPAC market entries by General Fusion (NASDAQ: GFUZ) and TAE Technologies (NASDAQ: DJT merger), 56 active companies across the United States, United Kingdom, Germany, France, Japan, Canada, Australia, and allied hubs (48% magnetic, 21% inertial, 14% magneto-inertial), and >16,000 industry and supply-chain jobs (23% scientists, 40% engineers, 37% technician/business roles), fusion companies spent $538M on their supply chain in 2025 ($681M projected in 2026). Yet 67% cite capital formation, 64% power efficiency, 64% neutron-resilient wall materials, 48% fuel-cycle hardware, and 35% skilled workforce as binding constraints, while 69% of suppliers lack the multi-year order visibility required to build factory lines (FIA, 2026b).

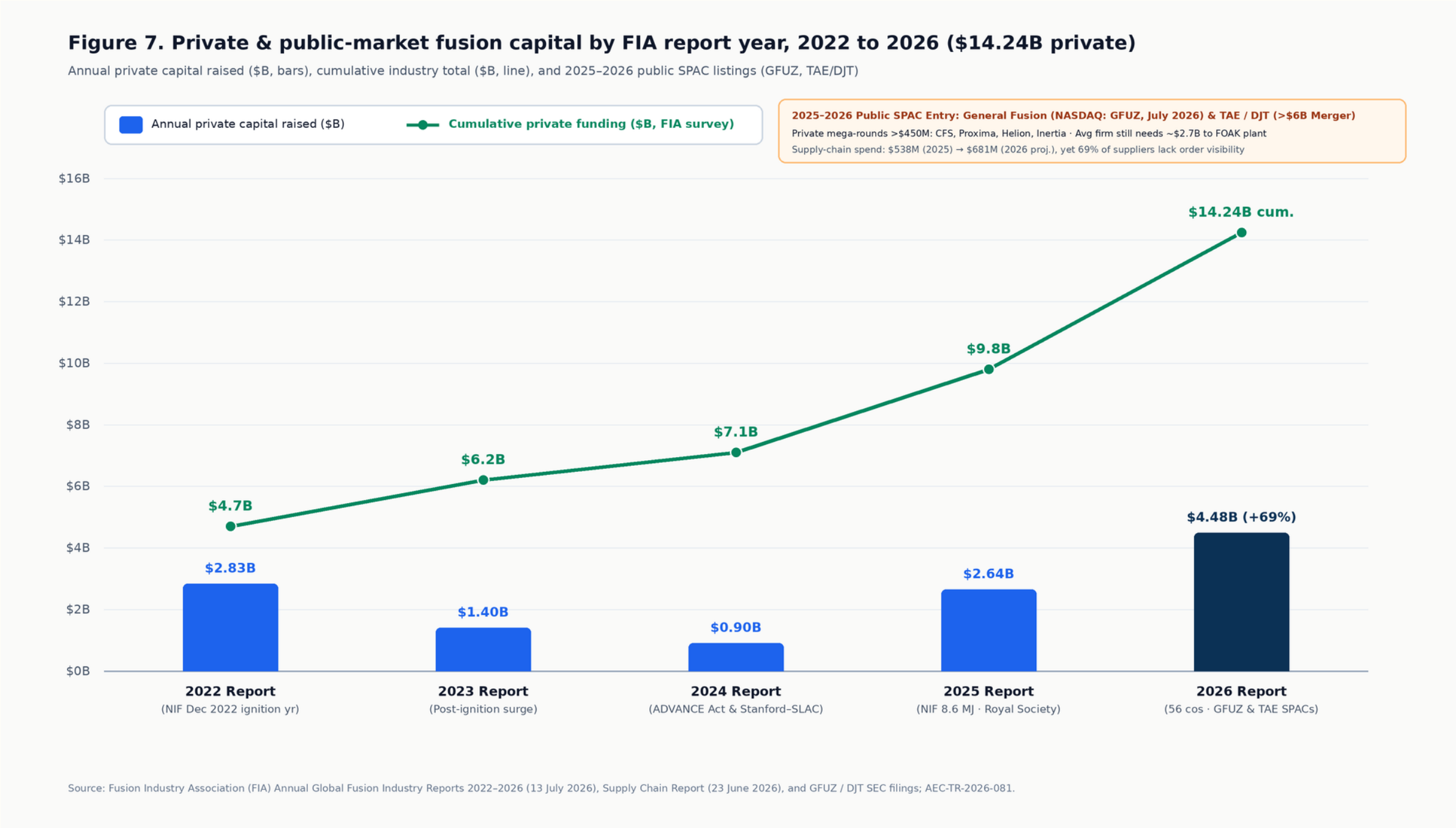

*Figure 7 — Private fusion capital raised annually and cumulatively across FIA report years 2022–2026 ($14.24B cumulative across 56 companies; FIA, 2026a) alongside 2025–2026 public SPAC entries (GFUZ, TAE/DJT).*

Figure 8 and Tables 4–5 in Appendix D connect those capital and supply-chain realities directly to Chapters 1–14. Table 4 in Appendix D cross-walks the 2024 Stanford–SLAC workshop report sections (Levy et al., 2025) and 2025 Royal Society *Three Lions* themes to the chapters ahead. Meanwhile, Table 5 summarizes the five primary evidence classes integrated across our audit. Figure 8 maps the pathway-neutral severity of all fourteen bottlenecks across the six principal fusion architectures, demonstrating why enabling suppliers and regulatory/credit reforms lift magnetic, inertial, magneto-inertial, aneutronic, and muon-catalyzed programs simultaneously.

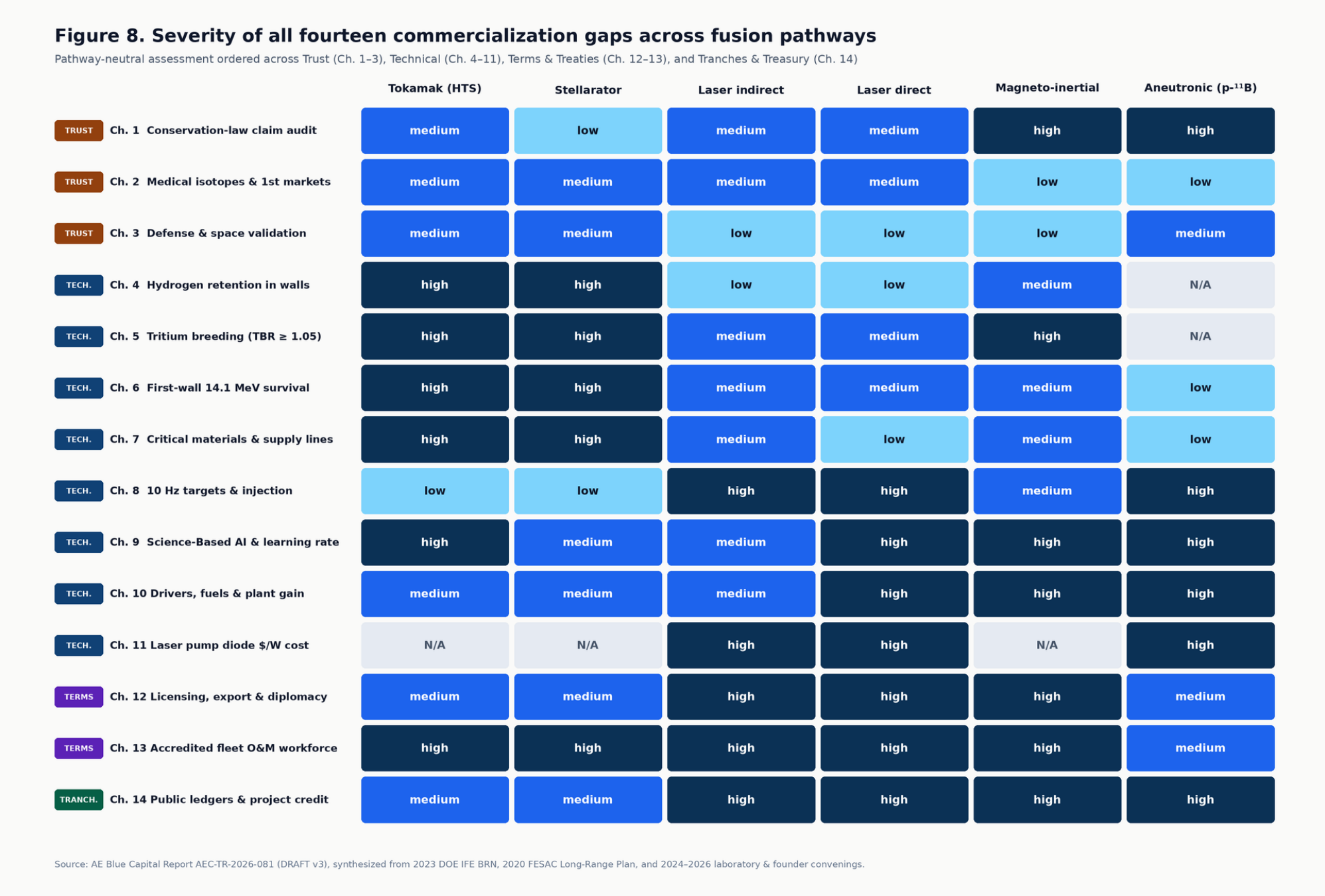

**Figure 8. Severity of all fourteen commercialization gaps across fusion pathways**

Pathway-neutral assessment ordered across Trust (Ch. 1–3), Technical (Ch. 4–11), Terms & Treaties (Ch. 12–13), and Tranches & Treasury (Ch. 14)

| | | Tokamak (HTS) | Stellarator | Laser indirect | Laser direct | Magneto-inertial | Aneutronic (p-$^{11}B$) |
|---|---|---|---|---|---|---|---|
| TRUST | Ch. 1 Conservation-law claim audit | medium | low | medium | medium | high | high |
| TRUST | Ch. 2 Medical isotopes & 1st markets | medium | medium | medium | medium | low | low |
| TRUST | Ch. 3 Defense & space validation | medium | medium | low | low | low | medium |
| TECH. | Ch. 4 Hydrogen retention in walls | high | high | low | low | medium | N/A |
| TECH. | Ch. 5 Tritium breeding (TBR ≥ 1.05) | high | high | medium | medium | high | N/A |
| TECH. | Ch. 6 First-wall 14.1 MeV survival | high | high | medium | medium | medium | low |
| TECH. | Ch. 7 Critical materials & supply lines | high | high | medium | low | medium | low |
| TECH. | Ch. 8 10 Hz targets & injection | low | low | high | high | medium | high |
| TECH. | Ch. 9 Science-Based AI & learning rate | high | medium | medium | high | high | high |
| TECH. | Ch. 10 Drivers, fuels & plant gain | medium | medium | medium | high | high | high |
| TECH. | Ch. 11 Laser pump diode $/W cost | N/A | N/A | high | high | N/A | high |
| TERMS | Ch. 12 Licensing, export & diplomacy | medium | medium | high | high | high | medium |
| TERMS | Ch. 13 Accredited fleet O&M workforce | high | high | high | high | high | medium |
| TRANCH. | Ch. 14 Public ledgers & project credit | medium | medium | high | high | high | high |

Source: AE Blue Capital Report AEC-TR-2026-081 (DRAFT v3), synthesized from 2023 DOE IFE BRN, 2020 FESAC Long-Range Plan, and 2024–2026 laboratory & founder convenings.

*Figure 8 – Pathway-neutral severity of all fourteen commercialization gaps ordered across Trust (Ch. 1–3), Technical (Ch. 4–11), Terms & Treaties (Ch. 12–13), and Tranches & Treasury (Ch. 14).*

Figure 9 and Table 6 in Appendix D set out the complete chapter-by-chapter three-term schedule acceleration ledger. Individual chapters deliver +4.5 to +6.5 years per gap (+77.0 cumulative subsystem-years compressed in paralllel into up to +6.5 years net acceleration on commercial power plants, with Phase 1 supplier revenue beginning in 2027).

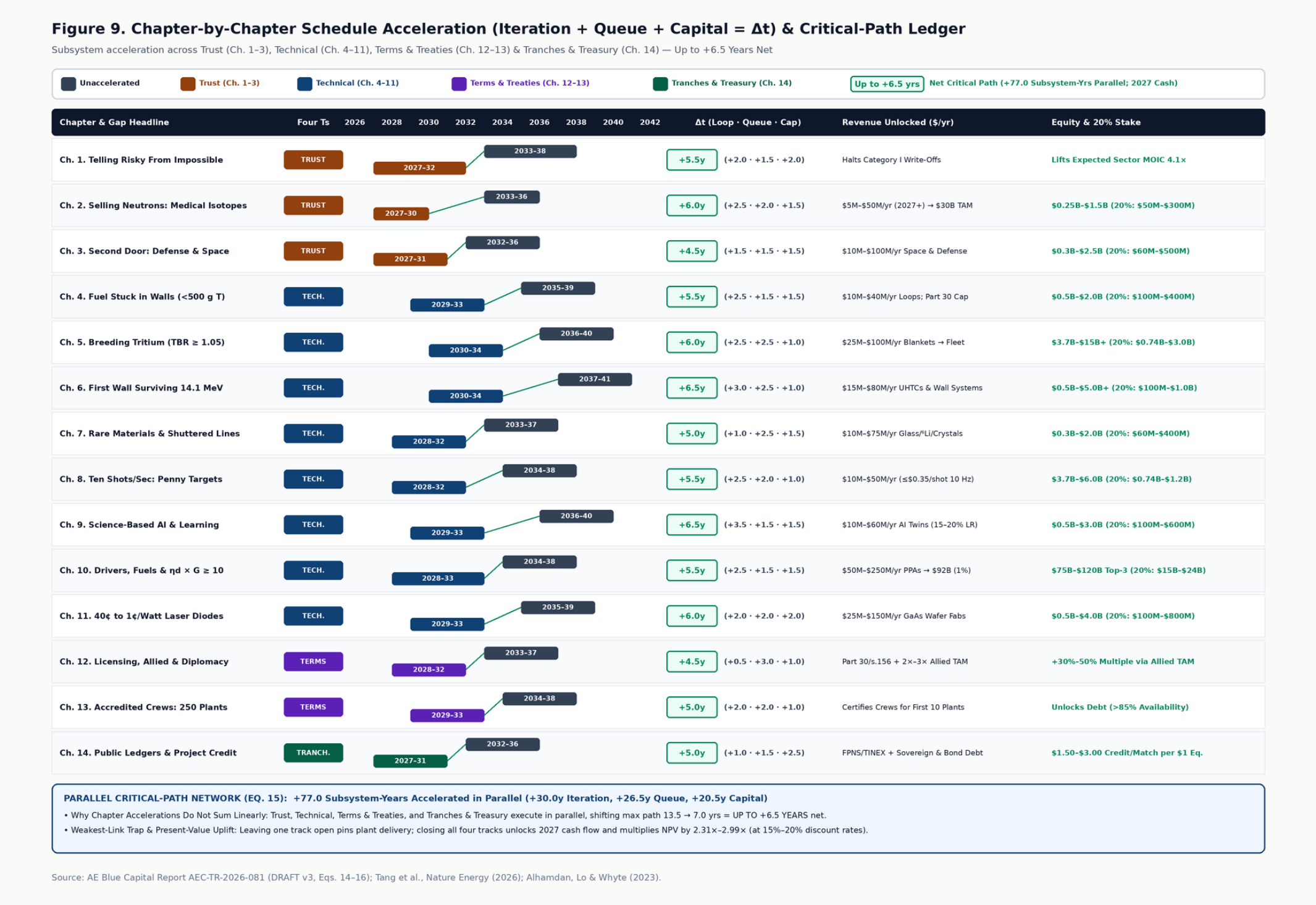

**Figure 9. Chapter-by-Chapter Schedule Acceleration (Iteration + Queue + Capital = Δt) & Critical-Path Ledger**

Subsystem acceleration across Trust (Ch. 1–3), Technical (Ch. 4–11), Terms & Treaties (Ch. 12–13) & Tranches & Treasury (Ch. 14) — Up to +6.5 Years Net

| Chapter & Gap Headline | Four Ts | 2026 2028 2030 2032 2034 2036 2038 2040 2042 | Δt (Loop · Queue · Cap) | Revenue Unlocked ($/yr) | Equity & 20% Stake |
|---|---|---|---|---|---|
| Ch. 1. Telling Risky From Impossible | TRUST | 2027–32<br>2033–38 | +5.5y (+2.0 · +1.5 · +2.0) | Halts Category I Write-Offs | Lifts Expected Sector MOIC 4.1× |
| Ch. 2. Selling Neutrons: Medical Isotopes | TRUST | 2027–30<br>2033–36 | +6.0y (+2.5 · +2.0 · +1.5) | $5M–$50M/yr (2027+) → $30B TAM | $0.25B–$1.5B (20%: $50M–$300M) |
| Ch. 3. Second Door: Defense & Space | TRUST | 2027–31<br>2032–36 | +4.5y (+1.5 · +1.5 · +1.5) | $10M–$100M/yr Space & Defense | $0.3B–$2.5B (20%: $60M–$500M) |
| Ch. 4. Fuel Stuck in Walls (<500 g T) | TECH. | 2029–33<br>2035–39 | +5.5y (+2.5 · +1.5 · +1.5) | $10M–$40M/yr Loops; Part 30 Cap | $0.5B–$2.0B (20%: $100M–$400M) |
| Ch. 5. Breeding Tritium (TBR ≥ 1.05) | TECH. | 2030–34<br>2036–40 | +6.0y (+2.5 · +2.5 · +1.0) | $25M–$100M/yr Blankets → Fleet | $3.7B–$15B+ (20%: $0.74B–$3.0B) |
| Ch. 6. First Wall Surviving 14.1 MeV | TECH. | 2030–34<br>2037–41 | +6.5y (+3.0 · +2.5 · +1.0) | $15M–$80M/yr UHTCs & Wall Systems | $0.5B–$5.0B+ (20%: $100M–$1.0B) |
| Ch. 7. Rare Materials & Shuttered Lines | TECH. | 2028–32<br>2033–37 | +5.0y (+1.0 · +2.5 · +1.5) | $10M–$75M/yr Glass/$^{6}Li$/Crystals | $0.3B–$2.0B (20%: $60M–$400M) |
| Ch. 8. Ten Shots/Sec: Penny Targets | TECH. | 2028–32<br>2034–38 | +5.5y (+2.5 · +2.0 · +1.0) | $10M–$50M/yr (≤$0.35/shot 10 Hz) | $3.7B–$6.0B (20%: $0.74B–$1.2B) |
| Ch. 9. Science-Based AI & Learning | TECH. | 2029–33<br>2036–40 | +6.5y (+3.5 · +1.5 · +1.5) | $10M–$60M/yr AI Twins (15–20% LR) | $0.5B–$3.0B (20%: $100M–$600M) |
| Ch. 10. Drivers, Fuels & ηd × G ≥ 10 | TECH. | 2028–33<br>2034–38 | +5.5y (+2.5 · +1.5 · +1.5) | $50M–$250M/yr PPAs → $92B (1%) | $75B–$120B Top-3 (20%: $15B–$24B) |
| Ch. 11. 40¢ to 1¢/Watt Laser Diodes | TECH. | 2029–33<br>2035–39 | +6.0y (+2.0 · +2.0 · +2.0) | $25M–$150M/yr GaAs Wafer Fabs | $0.5B–$4.0B (20%: $100M–$800M) |
| Ch. 12. Licensing, Allied & Diplomacy | TERMS | 2028–32<br>2033–37 | +4.5y (+0.5 · +3.0 · +1.0) | Part 30/s.156 + 2×–3× Allied TAM | +30%–50% Multiple via Allied TAM |
| Ch. 13. Accredited Crews: 250 Plants | TERMS | 2029–33<br>2034–38 | +5.0y (+2.0 · +2.0 · +1.0) | Certifies Crews for First 10 Plants | Unlocks Debt (>85% Availability) |
| Ch. 14. Public Ledgers & Project Credit | TRANCH. | 2027–31<br>2032–36 | +5.0y (+1.0 · +1.5 · +2.5) | FPNS/TINEX + Sovereign & Bond Debt | $1.50–$3.00 Credit/Match per $1 Eq. |

**PARALLEL CRITICAL-PATH NETWORK (EQ. 15): +77.0 Subsystem-Years Accelerated in Parallel (+30.0y Iteration, +26.5y Queue, +20.5y Capital)**

• Why Chapter Accelerations Do Not Sum Linearly: Trust, Technical, Terms & Treaties, and Tranches & Treasury execute in parallel, shifting max path 13.5 → 7.0 yrs = UP TO +6.5 YEARS net.

• Weakest-Link Trap & Present-Value Uplift: Leaving one track open pins plant delivery; closing all four tracks unlocks 2027 cash flow and multiplies NPV by 2.31×–2.99× (at 15%–20% discount rates).

Source: AE Blue Capital Report AEC-TR-2026-081 (DRAFT v3, Eqs. 14–16); Tang et al., Nature Energy (2026); Alhamdan, Lo & Whyte (2023).

*Figure 9 — Chapter-by-chapter three-term schedule acceleration ($\Delta t_i = +(\Delta t_{loop} + \Delta t_{queue} + \Delta t_{cap})$, summing to +77.0 subsystem-years across Chapters 1–14) and parallel critical-path envelope ($T_{COD} = t_0 + max_p \sum \tau_i$, up to +6.5 years net acceleration on commercial power plants; supplier revenue from 2027; see Table 6 in Appendix D).*

Chapters 1 through 3 open our gap-by-gap examination with Trust. That examination begins on the desk of every investor, public-market analyst, utility buyer, and policymaker who must separate bounded engineering risk from physical impossibility before deploying a single dollar.

# Chapter 1. Telling Risky From Impossible: A Conservation-Law Filter for Fusion Claims

> *Everything in fusion is risky. The decisive diligence question is whether a claim is physically possible – and four conservation equations settle ninety-five percent of pitches in an afternoon.*

## 1.1 Why the Institutional Trust Gap Slows the Entire Industry

Commercial fusion's first obstacle is not inside the vacuum vessel. It is an institutional crisis of trust. Generalist allocators, public-market analysts, utility procurment officers, legislative committees, and journalists face an epistemic whipsaw. In the same week, NIF reports 8.6 MJ scientific ignition, a startup promises grid power in three years, and retired plasma physicists label commercial fusion claims “voodoo” (Jassby, 2019). That confusion explains why an industry pursuing a $10 trillion annual energy market sits discounted at ~$25 billion in private enterprise value alongside public SPAC vehicles (NASDAQ: GFUZ and TAE/DJT) at ~0.0x realized cash DPI to date. Without an objective conservation-law filter, two opposite capital-allocation errors compound one another. Hundreds of millions of equity dollars chase fluent pitch decks whose energy or tritium arithmetic violates physics (Category I). Meanwhile, bankable enabling layers (medical-isotope neutron sources in Ch. 2, tritium extraction skids in Ch. 4–5, 14.1 MeV wall systems in Ch. 6, <$0.35 target factories in Ch. 8, and $0.01/W laser diode foundries in Ch. 11) go starved of institutional credit. Bad pitches crowd out good engineering.

## 1.2 The Four-Category Conservation & Economic-Gain Filter (Figure 10 & Table 7 in Appendix D)

Four conservation-law categories separate bankable engineering from physical impossibility. Distilled onto a single tear-out sheet in Appendix B and tabulated across ten representative propositions in Table 7 in Appendix D (illustrated in Figure 10), this filter operationalizes strict empirical falsifiability. Every funded stage must specify in advance the concrete laboratory measurement or conservation ledger that would refute its scaling hypothesis alongside lifetime economic-gain underwriting ($Q_{econ} > 1$, Equation 16):

1. **Category I – Impossible (Violates Conservation Laws or Global Fuel Ledgers; Deploy $0):** Equilibrium thermal Maxwellian $p\text{-}^{11}B$ net electricty where bremsstrahlung radiation exceeds fusion reactivity ($P_{brem} > P_{fus}$, Equation 9; Rider, 1997; Putvinski, Ryutov, & Yushmanov, 2019); unmodified liquid D-T muon catalysis ($\omega_s \approx 0.5\%$, $X_c < 200$) driven by 5–8 GeV/$\mu^-$ beams (Equation 10); or multi-plant D-T fleets assuming open-market CANDU tritium purchases (<20 kg usable global stock decaying at 5.5%/yr vs. 55.6 kg/$GW_{th}$-yr burn, Equations 3–4).
2. **Category II – Unproven Physics (Stage Strictly via Refutable R&D Milestones):** Physically permitted concepts awaiting independent experimental scaling, including sub-MJ direct-drive or fast-ignition $G > 100$ (laser-plasma instability control above $10^{15}$ $W/cm^2$), >50 MA high-convergence pulsed liners (magneto-Rayleigh-Taylor stability), or non-thermal petawatt $p\text{-}^{11}B$ alpha avalanche.
3. **Category III – Hard Engineering (Scale via Structured Project Credit & Supply Off-Take):** Physics is proven in the laboratory, and commerical execution turns on Science-Based AI simulation (Ch. 9), volumetric test-beds, and factory volume: 14.1 MeV neutron-thermal and replaceable wall systems (>100 dpa, Equation 6), $0.01/W GaAs diode fabs (Equation 13), <$0.35 10 Hz cryo-target lines (Equation 7), and TBR ≥ 1.08 blankets (Equation 5).

4. **Category IV – Fundable Now (2027+ Commercial Cash-Flow Bridges):** NRC 10 CFR Part 30 14.1 MeV medical-isotope and irradiation machines (Equation 12; SHINE Technologies, Phoenix), 20 T REBCO magnet coils (Commonwealth Fusion Systems, Tokamak Energy, Kyoto Fusioneering), radiation-hardened detector crystals, high-specific-impulse space thrusters, and physics-constrained SBAI digital twins and operator simulators.

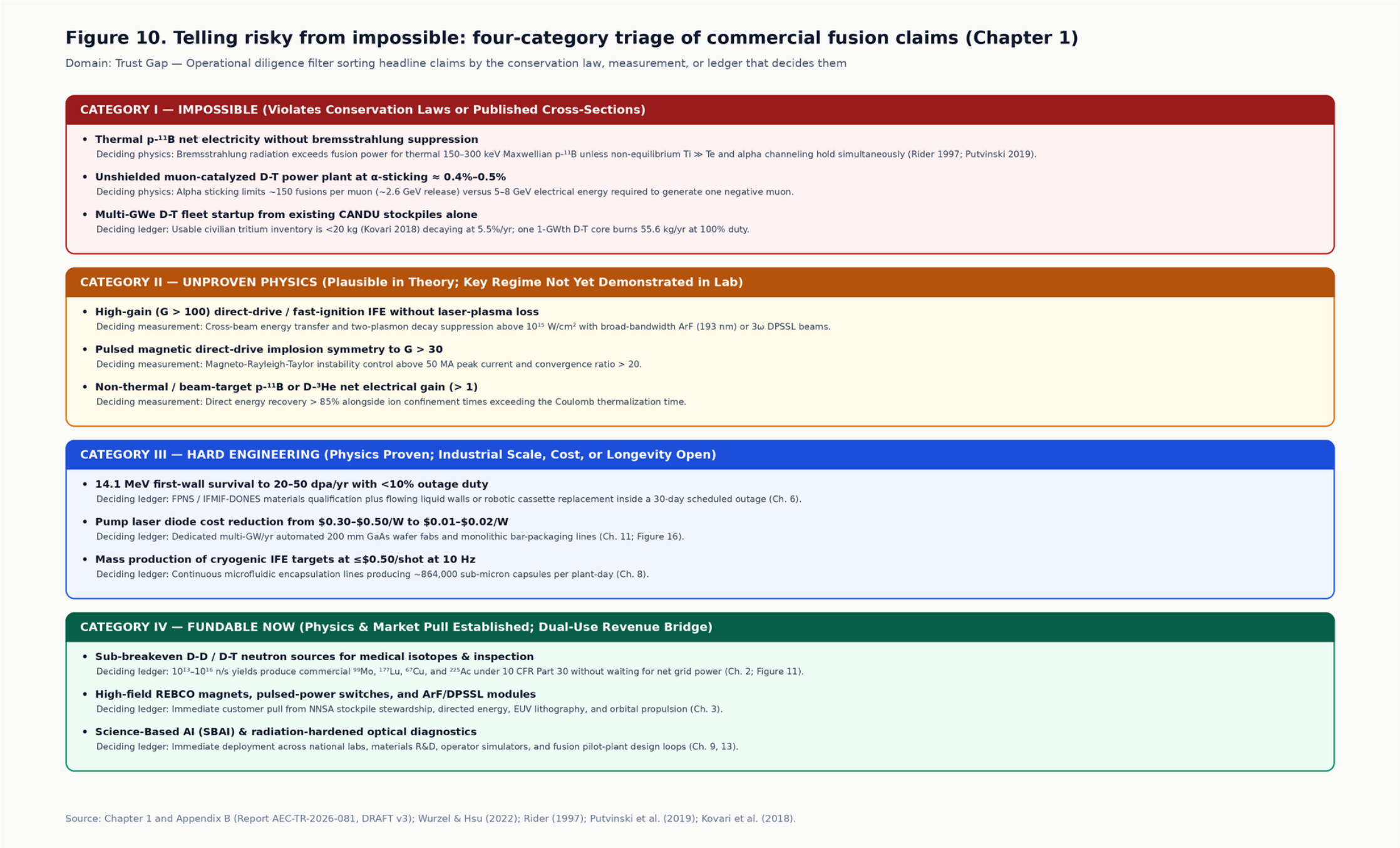

*Figure 10 – Telling risky from impossible: the Four-Category conservation-law triage of commercial fusion propositions (Chapter 1; see Table 7 in Appendix D).*

Without conservation-law triage, capital scatters across unverified claims on a 10.5-year Track A drift. Gating public Milestone awards and private instituional credit on wall-plug $\eta_d$ G, 3D TBR, target and diode unit ledgers, and $Q_{econ}$ inputs eliminates wasted 24-month Category I hardware dead ends, compresses technical diligence from 18-month bespoke committee reviews down to three months, and reallocates rescued equity directly into starved Category III and Category IV bottlenecks without multi-year syndication freezes. Across the Track A critical path (Equation 15 and Table 6 in Appendix D), enforcing this filter accelerates portfolio risk retirement by +5.5 years (from 2033–2038 into 2027–2032) and lifts expected sector MOIC 4.1×. Filtering out impossible pitches points allocators directly to Category IV, where sub-breakeven fusion prototypes close the trust gap in the most convincing currency known to private and public markets: audited commercial revenue from hospital radioisotopes starting in 2027.

# Chapter 2. Selling Neutrons Before Electricity: Medical Isotopes and First Markets

> *The first product of a fusion company will not be electricity. The companies that know what it will be are the ones that will still exist when the electricity comes.*

## 2.1 Why Waiting for Grid Kilowatt-Hours Breaks Investor Trust

Ordinary observers judge a fusion company by a single binary question. Is it putting electricity onto the grid yet? Measured by that yardstick, fifty-six private fusion companies ($14.24B invested) alongside public SPAC listings (NASDAQ: GFUZ and TAE/DJT) have delivered zero commercial grid output (0 MWh) and ~0.0x realized cash ROI to date (Figure 3). Meanwhile, the average developer still requires $2.7 billion ($694M median) to build its first commercial power plant (FIA, 2026a). Asking equity investors to fund multi-billion-dollar hardware burn for ten to fifteen years with zero operating revenue erodes market trust and forces punitive dilution at every bridge round (Chapter 14).

Yet a fusion prototype does not sit idle until it boils steam. Every deuterium-fueled machine (whether a compact tokamak, a magnetic mirror, a magnetized target compression system, a beam-target generator, or a high-repetition laser shooting deuterium capsules) is an intense source of energetic neutrons years before it reaches net electrical power ($Q_{eng} > 1$). Neutrons are a scarce industrial commodity with high-margin buyers waiting today across four non-electric markets:

1. **Diagnostic and therapeutic hospital radioisotopes:** $^{99}Mo$/$^{99m}Tc$, $^{177}Lu$, $^{67}Cu$, and $^{225}Ac$;
2. **14.1 MeV materials and first-wall irradiation services (Chapter 6):** renting neutron fluence to fusion peers and national laboratories while government volumetric sources (FPNS, IFMIF-DONES) remain unbuilt or years from completion;
3. **Radiation-effects and single-event-upset (SEU) testing (Chapter 3):** qualifying aerospace avionics, satellite electronics, hypersonics, and <2 nm semiconductor lithography; and
4. **Non-destructive neutron radiography and fission-product transmutation (Chapter 4).**

## 2.2 Fast 14.1 MeV Neutrons, Aging Fission Reactors, and Hospital Supply Cliffs

Nuclear medicine is the most urgent buyer on Earth. Molybdenum-99 ($^{99}Mo$) decays into technetium-99m ($^{99m}Tc$, $t_{1/2}$ = 6.0 hours), which powers roughly 40 million diagnostic scans every year: ~80% of all nuclear-medicine imaging procedures worldwide for cardiac perfusion, oncology staging, and neurology (OECD-NEA, 2023). For half a century, global $^{99}Mo$ supply has depended on a fragile handful of aging governemnt fission research reactors irradiating uranium targets. Canada's Chalk River NRU reactor halted routine $^{99}Mo$ production in October 2016 and shut down permanently in March 2018. Europe's HFR Petten (1961), Belgium's BR2 (1961), Poland's Maria (1974), Czechia's LVR-15, and Australia's OPAL carry the remaining global load, exposing hospitals to unplanned maintenance outages every winter.

Targeted radiotherapeutics face an even steeper supply wall. Lutetium-177 ($^{177}Lu$), approved by the FDA for metastatic castration-resistant prostate cancer (*Pluvicto*) and neuroendocrine tumors (*Lutathera*), alongside copper-67 ($^{67}Cu$) and actinium-225 ($^{225}Ac$, targeted alpha therapy), is expanding above 25% per year as pharmaceutical majors acquire radiopharma pipelines faster than fission irradiation ports can supply isotopes (Figure 11).

First-principles nuclear physics gives fusion a decisive advantage over thermal fission reactors. Because a deuterium-tritium (D-T) reaction emits a monoenergetic 14.1 MeV fast neutron (versus ~1–2 MeV fission neutrons thermalized to 0.025 eV), fusion machines unlock high-threshold (n,2n) and (n,p) reaction channels without a single gram of weapons-usable highly enriched uranium (HEU) or fission waste:

- **Molybdenum-99:** $^{100}Mo(n,2n)^{99}Mo$ ($\sigma \approx 1.4$ barn at 14.1 MeV);
- **Theranostic Copper-67:** $^{67}Zn(n,p)^{67}Cu$ and $^{68}Zn(n,np/d)^{67}Cu$ (high specific activity, carrier-free);
- **Targeted Alpha Actinium-225:** $^{226}Ra(n,2n)^{225}Ra \rightarrow {}^{225}Ac$; and
- **Carrier-Free Lutetium-177:** thermalized capture inside a water/beryllium moderator sleeve via $^{176}Yb(n,\gamma)^{177}Yb \rightarrow {}^{177}Lu$ ($\sigma_{th} \approx 2.85$ barn).

By Equation 12 ($A_{sat} = N_t \, \sigma \, \varphi$), daughter activity saturates within three to four half-lives. That saturation rate scales directly with target atom count $N_t$, cross section $\sigma$, and neutron flux $\varphi$. A sub-breakeven D-T source operating at $Q_{sci}$ = 0.01 to 0.10 ($10^{14}$ to $10^{16}$ neutrons/second, fluxes of $10^{13}$–$10^{14}$ n $cm^{-2}$ $s^{-1}$ inside a radial pneumatic “rabbit tube”) produces commercial curie-scale clinical batches every week. Sub-breakeven neutrons pay the bills.

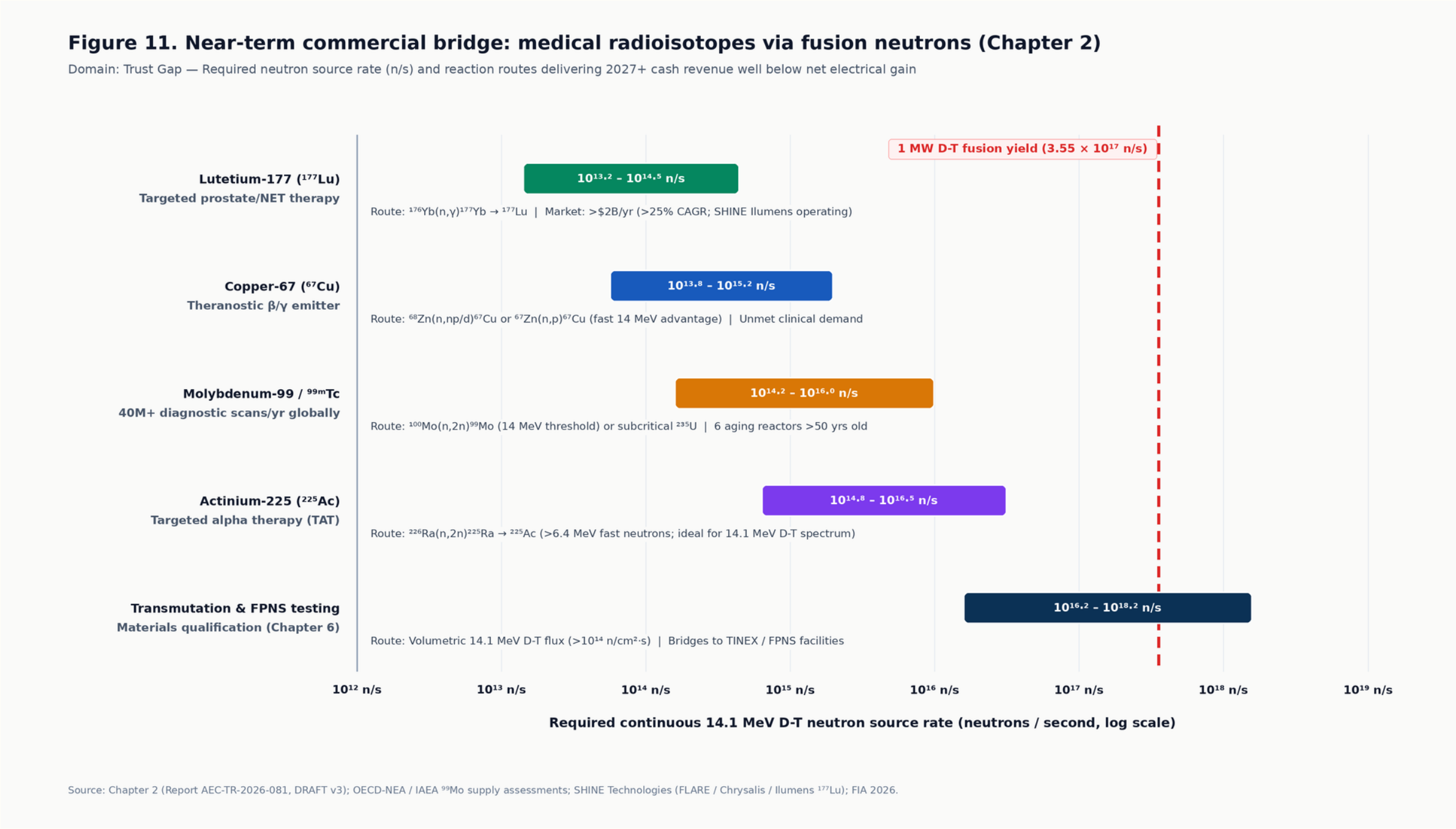

*Figure 11 – Near-term commercial revenue bridge: medical radioisotope harvesting ($^{99}Mo$, $^{177}Lu$, $^{67}Cu$, $^{225}Ac$) and materials qualification via 14.1 MeV D-T fusion neutrons under 10 CFR Part 30 (Chapter 2).*

## 2.3 Regulatory Fit (10 CFR Part 30), Operating Exemplars, and Pathway Neutrality

Statutory licensing reinforces this commercial entry point. Under the U.S. Nuclear Regulatory Commission's unanimous April 2023 decision, codified in Section 205 of the bipartisan ADVANCE Act of 2024 (Pub. L. 118-67) and detailed in the NRC's February 2026 proposed rule (91 FR 9473; Chapter 12), non-fission fusion neutron sources and medical-isotope ports license under 10 CFR Part 30 (byproduct material). That is the same regualtory regime governing hospital cyclotrons across Agreement States, whereas hybrid subcritical uranium-target plants such as SHINE's *Chrysalis* facility license under 10 CFR Part 50. Operating a Part 30 commercial neutron facility in 2027–2029 simultaneously trains the radiation-safety officers, tritium technicians, and control-room crews (Chapter 13) that power plants require five years later.

Operating businesses have already validated this playbook. SHINE Technologies (Janesville, Wisconsin, founded 2010) built recurring commercial revenues on beam-target D-T/D-D fusion neutrons across aerospace and defense neutron radiography (*FLARE*) and Part 30 $^{177}Lu$ production (*Cassiopeia/Ilumens*, North America's largest $^{177}Lu$ facility in 2023–2024) ahead of its *Chrysalis* $^{99}Mo$ plant. Across the 2026 FIA directory, at least six developers target isotopes or healthcare applications explicitly: TAE Technologies commercialized accelerator-beam boron neutron capture oncology spin-outs (TAE Life Sciences) ahead of grid power. Longview Fusion Energy Systems lists medical isotopes alongside electricity and industrial heat. Kyoto Fusioneering and General Atomics supply radiation and blanket systems. In parallel, Kronos Fusion Energy sequences medical isotopes and materials testing first, nuclear waste transmutation second, and process heat/power third (FIA, 2026a). Non-neutron pathways apply the same first-product discipline. High-repetition laser developers sell custom petawatt targets and ultrafast diagnostics to national laboratories in the U.S., Germany, France, and Japan today, muon-catalyzed programs commercialize high-efficiency muon sources for industrial materials tomography, and pulsed magneto-inertial developers build high-specific-impulse space thrusters (Chapter 3).

Waiting for net grid electricity ($Q_{eng} > 1$) delays first commerical revenue 8.5+ years into the mid-2030s. Harvesting 14.1 MeV neutrons from a sub-breakeven $Q_{sci} \approx 0.01–0.10$ source via radial pneumatic rabbit tubes requires one compact prototype build instead of three power-core generations, licenses under an 18-month Agreement-State 10 CFR Part 30 byproduct permit rather than a multi-year utility power docket, and unlocks immediate hospital radiopharmacy prepayments and equipment credit. Together, those three steps accelerate commercial cash flow ($5M–$50M/yr per machine) by +6.0 years into 2027–2030 (Equation 15), multiplying present value by $(1 + r)^6 = 2.31\times–2.99\times$ and servicing senior project debt (Chapter 14). Hospital radioisotopes prove commercial trust for neutron-producing cores, while recruiting elite engineers and cautious industrial suppliers across all eight fusion specialties requires an equally concrete trust guarantee if utility grid queues slip.

# Chapter 3. A Second Door for Talent and Hardware: Dual-Use Defense, Chip, and Space Validation

> *Everyone building fusion works for an early arrival. Every engineer, technician, and supplier we recruit deserves a second door – and aerospace, defense, and semiconductor primes are already paying for the exact same eight skill sets today.*

## 3.1 The Eight-Specialty Skills and Revenue Sink (Figure 12)

Even after laboratory physics succeeds, commercial power plants face non-physics delays. Five-year regional grid interconnection queues, transmission siting disputes, interest-rate cycles, and local permitting routinely stall energy projects. An industry whose engineers and component factories depend 100% on utility commercial-operation dates pays a steep risk premium to hire talent today and suffers acute brain drain whenever equity markets tighten.

Mapping fusion's eight core technical specialties against adjacent defense, space, medical, and semicondutor buyers (Figure 12) reveals an immediate two-way career hedge. Those buyers provide a Day-1 commercial customer base that closes the supplier and talent trust gap:

- **High-average-power DPSSL & ArF lasers (Ch. 10–11):** counter-UAS directed energy and ASML EUV chip lithography;
- **Pulsed power (50 MA LTDs, solid-state switches):** Sandia Z stockpile stewardship, electromagnetic launch (EMALS), and flash radiography;
- **20 T REBCO magnets & cryogenics:** high-field MRI, particle accelerators, quantum cooling, and naval/space propulsion;
- **Tritium systems, neutronics & UHTCs (Ch. 4–6):** NNSA tritium enterprise, CANDU/SMR fleets, naval reactors, and hypersonic thermal protection;
- **Ultrafast diagnostics, detector crystals & SBAI simulation (Ch. 7, 9, 13):** electronic warfare, space-domain sensors, radiation-hardened semiconductor detector crystals, pulsed and magneto-inertial deep-space thrusters (NASA NIAC, DARPA, Princeton Satellite Systems, General Atomics), and adaptive operator simulation.

Major industrial primes across the United States, Europe, and Japan already operate across both doors. General Atomics runs DOE's DIII-D fusion facility and built ITER's central solenoid alongside MQ-9 and EMALS defense systems. Lockheed Martin operated its Skunk Works Compact Fusion Reactor program and co-invests in frontier hardware. Thales in France co-founded high-repetition laser-fusion venture GenF Systems alongside CEA Laser Mégajoule photonics programs (FIA, 2026a). Germany's TRUMPF and Fraunhofer ILT supply industrial extreme-UV and fusion laser systems. Japan's Mitsubishi Heavy Industries, Toshiba, and Kyoto Fusioneering supply gyrotrons, superconducting coils, and thermal-cycle skids. In parallel, Britain's 2024 *National Nuclear Strategic Plan for Skills* was co-signed by UKAEA, Rolls-Royce Submarines, BAE Systems, EDF, and AWE.

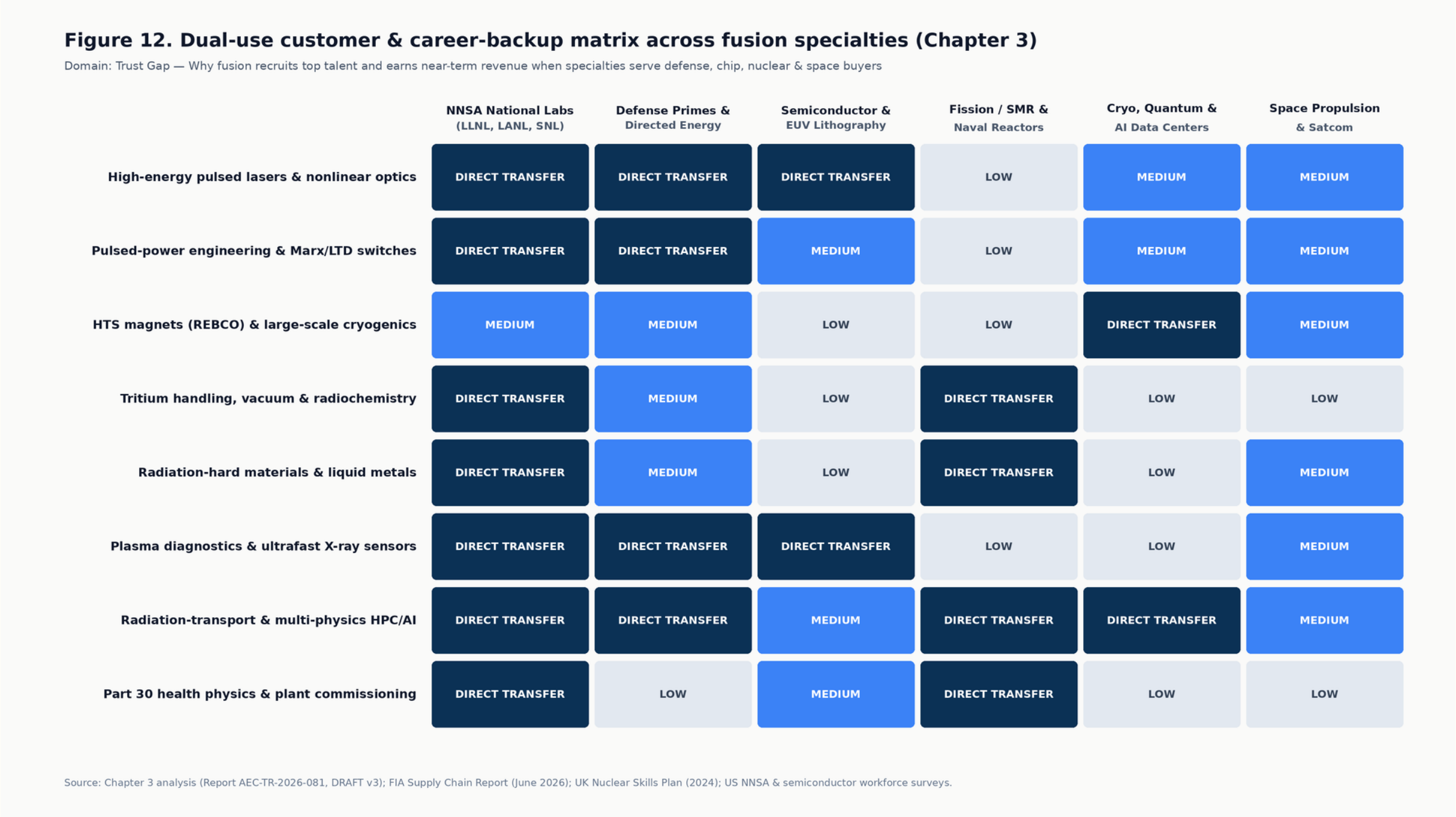

**Figure 12. Dual-use customer & career-backup matrix across fusion specialties (Chapter 3)**

Domain: Trust Gap — Why fusion recruits top talent and earns near-term revenue when specialties serve defense, chip, nuclear & space buyers

| | NNSA National Labs (LLNL, LANL, SNL) | Defense Primes & Directed Energy | Semiconductor & EUV Lithography | Fission / SMR & Naval Reactors | Cryo, Quantum & AI Data Centers | Space Propulsion & Satcom |
| --- | --- | --- | --- | --- | --- | --- |
| High-energy pulsed lasers & nonlinear optics | DIRECT TRANSFER | DIRECT TRANSFER | DIRECT TRANSFER | LOW | MEDIUM | MEDIUM |
| Pulsed-power engineering & Marx/LTD switches | DIRECT TRANSFER | DIRECT TRANSFER | MEDIUM | LOW | MEDIUM | MEDIUM |
| HTS magnets (REBCO) & large-scale cryogenics | MEDIUM | MEDIUM | LOW | LOW | DIRECT TRANSFER | MEDIUM |
| Tritium handling, vacuum & radiochemistry | DIRECT TRANSFER | MEDIUM | LOW | DIRECT TRANSFER | LOW | LOW |
| Radiation-hard materials & liquid metals | DIRECT TRANSFER | MEDIUM | LOW | DIRECT TRANSFER | LOW | MEDIUM |
| Plasma diagnostics & ultrafast X-ray sensors | DIRECT TRANSFER | DIRECT TRANSFER | DIRECT TRANSFER | LOW | LOW | MEDIUM |
| Radiation-transport & multi-physics HPC/AI | DIRECT TRANSFER | DIRECT TRANSFER | MEDIUM | DIRECT TRANSFER | DIRECT TRANSFER | MEDIUM |
| Part 30 health physics & plant commissioning | DIRECT TRANSFER | LOW | MEDIUM | DIRECT TRANSFER | LOW | LOW |

Source: Chapter 3 analysis (Report AEC-TR-2026-081, DRAFT v3); FIA Supply Chain Report (June 2026); UK Nuclear Skills Plan (2024); US NNSA & semiconductor workforce surveys.

*Figure 12 – Dual-use customer validation and career-backup matrix across eight core fusion specialties (Chapter 3).*

## 3.2 Four Low-Cost Institutional Bridges

Closing Chapter 3 requires four low-cost instituional steps. First, establish formal two-way talent rotation agreements between fusion firms, national labs, and defense primes (DOE, 2023, PRO 11-5). Second, sponsor early security clearances for dual-use subsystem engineers so cleared transitions take weeks rather than eighteen months. Third, enact the portable Part 30 and nuclear technician credential of Chapter 13 recognized jointly by fusion, SMR, and defense employers. Fourth, expand Day-1 dual-use contracting across defense, semiconductor, and space agencies so fusion component suppliers stay cash-flow positive regardless of utility grid queues.

Relying 100% on utility power-plant buyers strands subsystem hardware and cleared engineers across an 8.0-year Track A wait. Qualifying lasers, pulsed switches, radiation-hard crystals, and MIF thrusters directly on existing DoD, NASA, allied defense, and chip-lithography test stands while pre-sponsoring security clearances and booking $10M–$100M/yr in non-dilutive customer contracts from Day 1 accelerates commercial deployment by +4.5 years into 2027–2031 (Equation 15) and keeps optical, diode, and ceramic lines running hot. With the Trust Gaps closed, Chapters 4 through 11 step inside the fusion machine itself, beginning the instant unburned tritium strikes the chamber wall.

# Chapter 4. Fuel Stuck in the Walls: Hydrogen Retention, Permeation, and Tritium Recovery

> *A tokamak circulates fifty to a hundred times more tritium than it burns on every cycle. Whatever sticks in the wall becomes a regulatory shutdown and a fuel famine at the same time.*

## 4.1 The Burn-Up Fraction Arithmetic: Why Fuel Loops Outweigh the Plasma

To a lay reader, a fusion reactor sounds like a gas burner. Feed deuterium and tritium in at one end. Collect helium ash and heat at the other. Inside an actual vacuum vessel, the physics could hardly be more different. Deuterium ($^2H$) is stable and inexpensive. Tritium ($^3H$) is a radioactive heavy isotope of hydrogen ($t_{1/2} = 12.32$ years) that behaves chemically like ordinary hydrogen gas. At reactor temperatures (300–700 °C), small hydrogenic atoms dissociate on metal surfaces, slip between iron and tungsten crystal planes, permeate straight through heat-exchanger walls into steam or molten-salt coolants, and lock into radiation-damaged atomic vacancies.

Equation 3 sets the mass-flow ledger. Producing 1 $GW_{th}$ of continuous D-T fusion power ($3.16 \times 10^{16}$ J/yr at 17.6 MeV per reaction) consumes exactly 55.6 kilograms of tritium per full-power year. How much tritium must circulate through the machine's vacuum pumps, isotope-separation columns, and injectors to burn those 55.6 kilograms? Everything hinges on the fractional burn-up $f_b$ per pass:

- **Magnetic Confinement ($f_b \approx 0.3\%$ – $2.0\%$):** In tokamaks and stellarators, edge recycling and helium-ash exhaust limit single-pass burn-up to 0.3%–1.0% in ITER's baseline and 1.5%–3.0% in advanced DEMO designs unless metal-foil Direct Internal Recycling (DIR) bypasses the main tritium plant (Abdou et al., 2021; DOE, 2023, PRO 6-3). At $f_b = 1.0\%$, burning 55.6 kg/yr forces the exhaust plant to pump, purify, and reinject 5,560 kilograms of tritium per year, circulating roughly 15 kg of radioactive tritium every single day.
- **Inertial Confinement ($f_b \approx 25\%$ – $35\%$):** In a compressed inertial capsule ($\rho R \approx 3$ $g/cm^2$, Equation 1), inertia holds the fuel together long enough to burn nearly a third of the tritons in ~100 picoseconds. That high burn-up slashes annual tritium circulation twenty-five-fold to 160–220 kg/yr (Obenschain et al., 2020), while shifting the engineering challenge to recovering unburned tritium vapor from chamber thermal systems, liquid walls, or exhaust gas at 10 Hz.

The tokamak fuel loop behaves like a random walk with absorbing boundaries. If a triton must traverse the vessel 50 to 100 times before fusing, even a 0.5% per-pass wall-trapping probability drains kilograms of scarce fuel into solid armor within weeks.

## 4.2 Tungsten Defect Traps, Permeation Barriers, Simulation, and the Yucca Mountain Lesson

Materials choice and 14.1 MeV neutron damage (Chapter 6) jointly control wall retention. Early tokamaks lined with carbon tiles suffered runaway fuel retention as eroded carbon co-deposited tritium-rich flakes across cold surfaces. Replacing carbon with a beryllium main wall and tungsten divertor on the JET ITER-Like Wall (2011–2023) slashed long-term hydrogenic retention by 10× to 20× (Brezinsek et al., 2013; Mayer et al., 2015). France's CEA WEST tokamak at Cadarache (which sustained a >22-minute plasma in an actively cooled ITER-grade tungsten divertor in 2025) and Germany's Max Planck IPP Wendelstein 7-X stellarator in Greifswald now extend that finding to long-pulse steady-state regimes. Yet unirradiated tungsten never faced commercial 14.1 MeV neutron fluences. Under power-plant bombardment ($\geq 1$ dpa), fast neutrons knock tungsten atoms out of lattice sites to form vacancy clusters and micro-voids with deep hydrogen binding energies (1.4 to 2.1 eV), increasing trapped tritium concentrations inside bulk tungsten by two orders of magnitude ($\sim 10^{-4}$ to $\sim 10^{-2}$ atomic fraction; Hatano et al., 2013). Simultaneously, hot ferritic steel pipes require defect-free ceramic alumina ($Al_2O_3$), erbium-oxide ($Er_2O_3$), or silicon-carbide permeation barriers achieving Permeation Reduction Factors (PRF) > 1,000 so tritium cannot leak into cooling towers.

Three cross-cutting tools converge on this wall problem:

1. **Regulatory Inventory Ceilings (<500 g Rule):** ITER's nuclear safety case caps mobilizable in-vessel tritium at 700 g (1,000 g including measurement error). Under the NRC's 10 CFR Part 30 and UK Energy Act 2023 s.156 frameworks (Chapter 12), keeping total mobilizable site tritium below ~500 g keeps worst-case off-site dose below 1 rem (10 mSv) without active containment, preserving streamlined industrial licensng instead of multi-year reactor hearings.
2. **Multiscale Simulation (Chapter 9) & Allied Test-Beds:** Density-functional and kinetic Monte Carlo surrogates trained via Science-Based AI model hydrogen diffusion across grain boundaries and dpa traps, validated experimentally on UKAEA Culham's Hydrogen-3 Advanced Technology (H3AT) loop, Germany's Karlsruhe Institute of Technology (KIT) Tritium Laboratory Karlsruhe (TLK, which pioneered Metal Foil Pump Direct Internal Recycling), France's CEA Cadarache tungsten plasma-wall test stands, and Japan's Kyoto Fusioneering UNITY-2 and QST fuel-cycle loops.
3. **Settling the Back End Before Plant One:** Activated, tritiated wall cassettes (Chapter 6) represent fusion's back-end waste stream: far shorter-lived than fission spent fuel (<100 years to low-level Class C limits using reduced-activation steels), yet requiring industrial detritiation ovens, vacuum baking, and 14 MeV transmutation (targeted commercially by SHINE and Kronos; FIA, 2026a). Nuclear fission left its back end unresolved until Yucca Mountain paralyzed licensng for forty years; fusion must close its detritiation loop before Plant One.

Unchecked wall trapping and coolant permeation push mobilizable tritium above 1–3 kg, imposing an 11.5-year Track B redesign and nuclear-hearing path (2035–2039). Combining atomistic DFT/SBAI defect-trap twins with $>10^3\times$ $Al_2O_3/Er_2O_3$ permeation barriers, superpermeable V/Nb membranes, and KIT/UKAEA metal-foil direct internal recycling halves physical exhaust-loop campaigns. Meanwhile, immediate integrated testing on UKAEA H3AT, KIT TLK, and Kyoto Fusioneering UNITY-2 via Class Beta allied access avoids waiting on unbuilt domestic tritium loops and preserves <500 g Part 30 industrial licensing. Together, those measures accelerate pilot fuel-loop readiness by +5.5 years into 2029–2033 ($10M–$40M/yr supplier revenue; Equation 15). Even so, recovering 99.9% of unburned tritium from the walls leaves a stark physical deficit. The 55.6 kilograms per gigawatt-year that actually fuse into helium are gone forever, and twice the entire usable civilian supply on Earth vanishes inside a single plant's first year unless the reactor manufactures its own fuel.

# Chapter 5. Making Its Own Fuel: Breeding Tritium Faster Than It Decays

> *A one-gigawatt fusion plant burns roughly twice the world's usable civilian tritium stock every single year. Either the blanket breeds fresh tritium faster than the plasma burns it, or the D-T industry stops at a single demonstration unit.*

## 5.1 Global Tritium Scarcity and the Decay Clock

Unlike deuterium, tritium barely exists in nature. Half of any sample decays into helium-3 every 12.32 years (5.47% loss per year, Equation 4). Almost the entire Western civilian tritium supply (25 to 30 kilograms globally) comes as an incidental heavy-water moderator byproduct from nineteen aging Canadian CANDU fission reactors processed at Ontario Power Generation's Darlington Tritium Removal Facility, supplemented modestly by Korean PHWR units (Kovari, Coleman, Cristescu, & Smith, 2018). Once ITER's operationl fuel reservations are deducted and 5.5%/yr decay is compounded across the late 2020s and 2030s, fewer than 20 kilograms of civilian tritium remain available to seed every commercial D-T fusion developer on Earth (Figure 13).

Retired Princeton physicist Daniel Jassby turned that ledger into fusion's sharpest public critique (Jassby, 2017, 2018). Because a single 1 $GW_{th}$ (~400 MWe) D-T core burns 55.6 kg of tritium per full-power year (Equation 3), no commercial D-T fleet can ever buy its fuel on an open market (Category I: Impossible in Chapter 1). Every D-T plant must surround its chamber with a lithium breeding blanket that captures escaping fusion neutrons to manufacture its own tritium fuel in real time. Tritium cannot be mined. It must be bred on site.

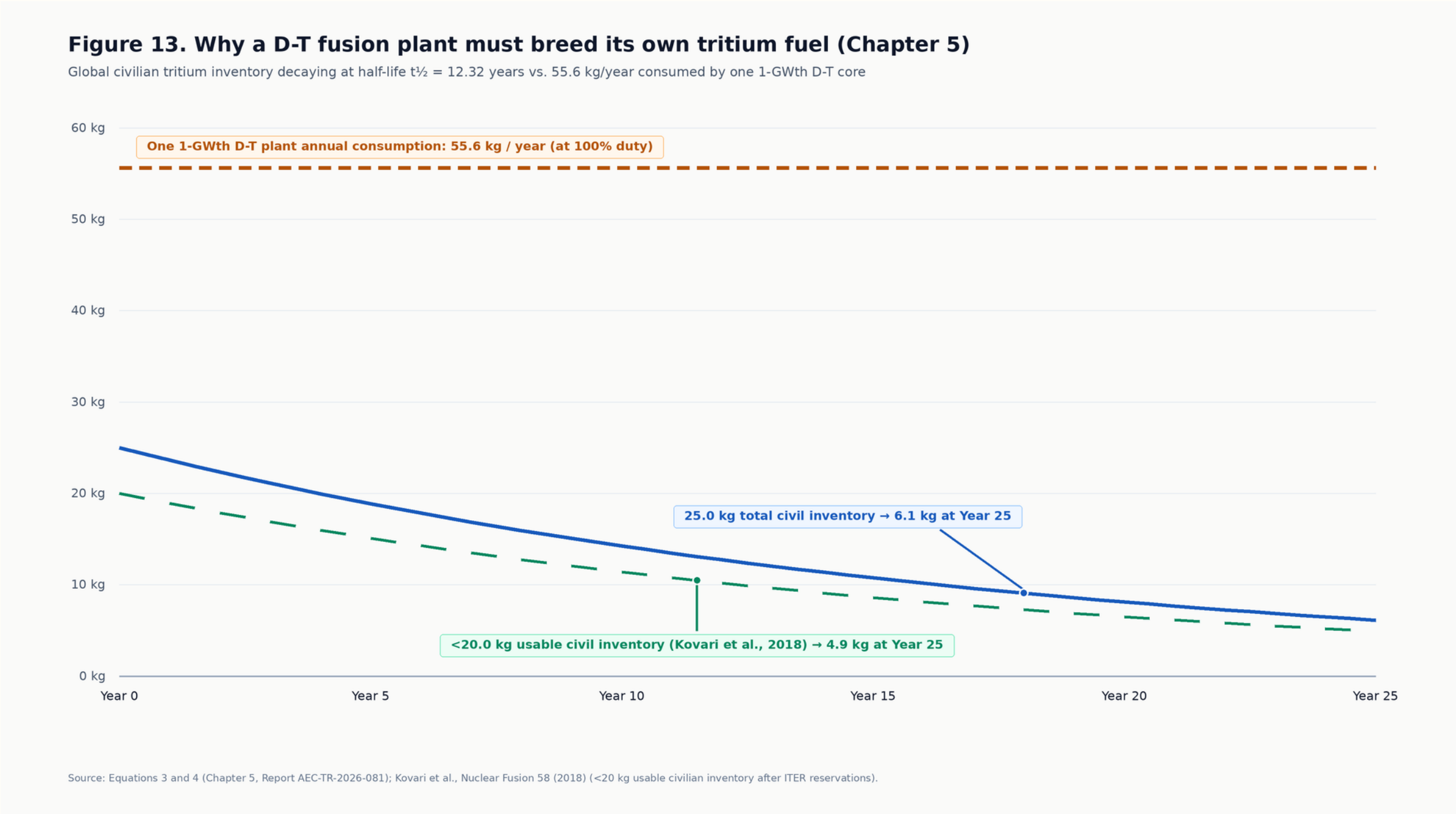

*Figure 13 – Global civilian tritium inventory decay ($t_{1/2}$ = 12.32 years, <20 kg usable post-ITER) vs. 55.6 kg/year consumed by a single 1-$GW_{th}$ D-T core (Chapter 5).*

## 5.2 Neutronics Margins, Doubling Time, Blankets, and Volumetric Test-Beds

Inside a breeding blanket, two lithium isotopes work in tandem. Fast neutrons (>2.47 MeV) strike abundant lithium-7 (92.5% natural abundance) via endothermic $^{7}Li(n,n'\alpha)T$, producing a triton *without* consuming the neutron, which slows down and is captured by enriched lithium-6 (7.5% natural, enriched to 30%–90%; see Chapter 7) via exothermic $^{6}Li(n,\alpha)T + 4.78$ MeV (multiplying thermal blanket energy by $M \approx 1.10–1.18$). Because structural steel walls, diagnostic ports, RF antennas, divertor slots, and laser beamtubes absorb or leak 15%–30% of neutrons, solid and liquid blankets add neutron multipliers: beryllium ($^{9}Be(n,2n)$, 1.85 MeV threshold) or molten lead ($^{208}Pb(n,2n)$, 7.4 MeV threshold).

By Equation 5, the Tritium Breeding Ratio (TBR = tritons bred / tritons burned) must clear unity with three margins (Abdou et al., 2021): $TBR_{req} = 1 + (\text{decay} + \text{processing losses})/\text{burn} + I_{startup} / (\text{burn} \times t_d)$. This equation couples Chapter 4 and Chapter 5 into a single industrial clock. If slow vacuum batch processing requires a 5 kg start-up inventory ($I_{startup}$) per new power plant, achieving a 3-year fleet doubling time ($t_d = 3$ yr) demands TBR $\geq 1.15$, near the upper limit of 3D tokamak neutronics once realistic port penetrations are modeled. Conversely, if continuous sub-hour fuel extraction (Chapter 4) and high-burnup inertial capsules ($f_b \approx 30\%$, Obenschain et al., 2020) cut $I_{startup}$ below 0.8–1.2 kg, a conservative TBR = 1.06 to 1.08 doubles global fusion capacity every 3 to 4 years.

Three blanket and thermal-system families compete today across American, British, French, German, and Japanese test-beds and multiphysics simulation (Chapter 9):

- **Flowing Liquid Eutectic Lead-Lithium (Pb-17Li):** combines Pb neutron multiplication and Li breeding in a recirculating fluid (advanced across CEA Cadarache in France, KIT in Germany, and U.S. tokamak/stellarator designs); requires silicon-carbide flow-channel inserts to suppress magnetohydrodynamic (MHD) pressure drops across high magnetic fields and vacuum permeators to strip low-solubility tritium before it permeates heat exchangers.
- **Molten Fluoride Salt (FLiBe, $Li_2BeF_4$):** low electrical conductivity eliminates MHD drag inside 20 T high-field tokamaks (CFS ARC), trading MHD simplicity for beryllium toxicity and supply (Ch. 7) and corrosive tritium-fluoride (TF) chemistry control.
- **Ceramic Breeder Pebble Beds, Innovative Neutron-Thermal Systems & Liquid-Metal Curtains:** solid helium-purged ceramic modules ($Li_4SiO_4$ / $Li_2TiO_3$ + $Be_{12}Ti$) developed by QST in Japan, KIT in Germany, and CEA in France for ITER TBM; Longview Fusion Energy Systems' innovative neutron-thermal system (paired with a design basis rooted in NIF's demonstrated ignition physics and laser architecture, developed by the team that designed, built, commissioned, and operated NIF); and thick free-surface liquid-lithium or swirling liquid-metal blankets (Xcimer Energy, LaserFusionX, France's Renaissance Fusion, and publicly listed General Fusion) that minimize structural steel neutron absorption.

No integrated blanket on Earth has yet measured TBR > 1 on a fusion spectrum. Rather than waiting for ITER's Test Blanket Modules (2039+), Britain's UKAEA committed £200 million to the Lithium Breeding Tritium Innovation (LIBRTI) 14 MeV neutron-blanket test-bed alongside H3AT at Culham (Chapters 12 & 14). Simultaneously, Japan's Kyoto Fusioneering commissioned its UNITY-1 thermal test loop in Kyoto and partnered with Canadian Nuclear Laboratories on the UNITY-2 integrated deuterium-tritium fuel loop. Germany's KIT and BMBF *Fusion 2040* consortia advance breeder modules. Meanwhile, U.S. DOE FIRE blanket consortia and private suppliers (Marathon Fusion) validate modular extraction skids using accelerator

D-T neutron generators (Chapter 2) coupled to Monte Carlo (MCNP/OpenMC) and CFD digital twins (Chapter 9).

Deferring experimental blanket proof to ITER Test Blanket Modules (2039+) strands every private and public D-T developer at a single pilot unit along a 12.5-year Track B baseline. Coupling 3D MCNP/OpenMC and MHD/CFD digital twins with continuous sub-hour extraction cuts $I_{startup}$ from 5 kg to ~1 kg so TBR = 1.06–1.08 achieves $t_d \leq 4$ yr. Qualifying modular breeder skids on UKAEA's £200M LIBRTI, Japan's UNITY-1/2, and private Part 30 D-T neutron stands in 2028–2030 alongside sovereign equipment credit accelerates multi-plant fuel self-sufficiency by +6.0 years into 2030–2034 (Equation 15), building $25M–$100M/yr blanket suppliers. Yet for any neutron to reach that lithium blanket, it must first pass through the chamber's inner skin, where materials face an environment harsher than the surface of the Sun.

# Chapter 6. Building a First Wall That Survives Star-Core Neutrons

> *Sixty-four percent of fusion companies name neutron-resilient wall materials as an acute challenge. In the United States, the volumetric 14 MeV neutron facility recommended for twenty years to test them still has not been built.*

## 6.1 Knocking Every Atom Out of Place Sixteen Times a Year (dpa + Helium Embrittlement)

Imagine a steel pressure wall five millimeters thick standing two meters from a 100-million-degree burning plasma. On the plasma side, it absorbs continuous or 10 Hz pulsed surface heat fluxes of 1 to 10 $MW/m^2$ (comparable to an Apollo atmospheric re-entry heat shield), X-ray flashes, and energetic ion sputtering. Simultaneously, 80% of D-T fusion energy blasts straight *through* the bulk metal as 14.1 MeV neutrons.

Fission reactor engineers have seventy years of experience with 1–2 MeV neutrons. Yet fusion's 14.1 MeV spectrum crosses nuclear transmutation thresholds that fission barely touches. By Equation 6, each 1 $\text{MW-yr}/m^2$ of 14.1 MeV neutron wall loading in reduced-activation ferritic-martensitic (RAFM) structural steel (European Eurofer97 developed at KIT Germany and CEA France, Japanese QST/NIFS F82H, and U.S. ORNL CNA) produces 10 to 11 displacements per atom (dpa) *and* 100 to 130 atomic parts per million (appm) of insoluble helium gas via $(n,\alpha)$ reactions on iron and chromium. That ~10–12 appm He/dpa ratio is roughly ten times worse than fast fission spectra (Zinkle & Snead, 2014; Gilbert et al., 2017). At a modest commercial power-plant wall load of 2 $MW/m^2$ and 80% availability, every single iron and tungsten atom in the first wall is knocked out of its crystal lattice 16 to 18 times every year. That bombardment accumulates ~180 appm of helium bubbles along grain boundaries, causing volumetric swelling, loss of fracture toughness, high-temperature helium embrittlement, and the deep 1.4–2.1 eV tritium traps analyzed in Chapter 4.

First-wall fluence lifetime ($\text{MW-yr}/m^2$ before swelling failure) and cassette replacement downtime are first-order variables in lifetime economic gain ($Q_{econ}$, Equation 16). If replacing an activated first wall shuts a $2.5B power plant down for nine months every three years, plant capacity factor plunges below 60% and project debt defaults regardless of how well the plasma performs. Sixty-four percent of fusion companies in the 2026 FIA survey named neutron-resilient materials as a top obstacle. Forty percent cited extreme-condition first-wall supply chains (FIA, 2026a, 2026b).

## 6.2 Innovative Neutron-Thermal Systems, Liquid Walls, Modular Cassettes, and the FPNS Test-Bed Gap

The neutron-multiplier sub-plot illustrates how materials, neutronics, and test-beds interlock. Most solid blankets rely on toxic, supply-constrained beryllium ($^{9}Be(n,2n)$, 1.85 MeV threshold; Chapter 7). Direct-drive inertial designs replace beryllium with flowing liquid lead or lead-lithium ($^{208}Pb(n,2n)$), avoiding beryllium toxicity. Because $^{208}Pb(n,2n)$ carries a 7.4 MeV threshold, capsule areal density and first-wall thickness must be co-designed so 14.1 MeV neutrons are not down-scattered below 7.4 MeV before entering the blanket (Obenschain et al., 2020). Settling such trade-offs requires volumetric 14.1 MeV irradiation test-beds. Europe and Japan partnered to advance the IFMIF-DONES accelerator-driven D-Li source in Granada, Spain (~€700M, backed by Spain, Croatia, Germany, Italy, Japan, and EUROfusion, targeting early-2030s irradiation) alongside ENEA and Eni's Divertor Tokamak Test (DTT) facility at Frascati, Italy. By contrast, the U.S. Fusion

Prototypic Neutron Source (FPNS) urged by FESAC (2020), NASEM (2021), and DOE's IFE BRN (PRO 6-4, 2023) remains unbuilt beyond early subsystem awards (Chapter 14).

Commercial pioneers are not waiting passively until 2036 for IFMIF-DONES 100-dpa coupons. They are closing Chapter 6 up to +6.5 years faster through three parallel engineering tracks:

1. **Innovative Neutron-Thermal Systems & Self-Healing Flowing Liquid Walls:** in laser inertial fusion, Longview Fusion Energy Systems pairs its core design basis — NIF's demonstrated ignition physics and laser architecture, developed by the team that designed, built, commissioned, and operated NIF — with an innovative neutron-thermal system engineered to absorb 14.1 MeV neutron energy and protect the chamber structure across the plant lifetime. In parallel, thick free-surface curtains or swirling vortices of liquid lithium, PbLi, or FLiBe (Xcimer Energy, LaserFusionX, France's Renaissance Fusion, and publicly listed General Fusion) absorb 14.1 MeV neutrons and X-ray impulses inside a continuously circulated liquid that has *zero crystal lattice to embrittle*, extending steel vacuum-vessel lifetimes to the full 30-year plant life.
2. **Remote-Replaceable 5-Year Modular Cassettes & Additive UHTCs:** designing solid-wall tokamaks, stellarators, and dry-wall IFE chambers around quick-disconnect modular blanket sectors (80–120 dpa design life, swapped in <30 days during scheduled turbine outages via rad-hard robotics, building on CEA WEST tungsten divertor and Max Planck W7-X island-divertor experience) using oxide-dispersion-strengthened (ODS) nano-structured steels (whose $10^{24}$ $m^{-3}$ nano-oxide precipitates pin tiny helium bubbles harmlessly away from grain boundaries), SiC/SiC composites, and 3D-printed ultra-high-temperature ceramics ($ZrB_2$/$HfB_2$-SiC) and tungsten lattices.
3. **Ultrafast LCLS-II Metrology + Science-Based AI Defect Twins:** as detailed in Session 2 of the 2024 Stanford–SLAC workshop report (Levy et al., 2025), SLAC's 1 MHz LCLS-II X-ray laser (<200 fs pulses) and MEC-Upgrade facility probe radiation-damage cascades and >1 Mbar (100–150 GPa) shock states in tungsten and refractory alloys in situ, feeding multi-scale atomistic SBAI models (Chapter 9) paired with private 14.1 MeV D-T irradiation stands (Chapter 2).

Sequential solid-wall qualificaton pins the industry's longest critical path $\max_p$ at $\tau_{6,0}$ = 13.5 years (three 2.5-year build-irradiate-autopsy loops totaling 7.5 years, plus 4.0 years waiting on unbuilt domestic FPNS neutron facilities, plus 2.0 years of equity stalls). Deploying innovative neutron-thermal systems, flowing liquid walls, and 5-year modular ODS/UHTC cassettes guided by SLAC LCLS-II femtosecond X-ray data and atomistic SBAI defect twins cuts physical campaigns from 7.5 to 4.5 years. Coupled with immediate irradiation on private Part 30 D-T stands (Ch. 2) and allied Class Beta coupons at IFMIF-DONES, LIBRTI, and QST/KIT loops plus $15M–$80M/yr hypersonic UHTC cash flow, this approach accelerates Track B from 13.5 down to 7.0 years (+6.5 years net acceleration into 2030–2034, Equation 15) and lifts plant availability above 85% ($Q_{econ} > 1$). Designing survival-grade walls, blankets, magnets, and lasers immediately forces a sobering supply-chain audit: where on Earth will Western builders buy the enriched lithium-6, beryllium, tungsten, superconducting rare earths, and meter-scale optical laser glass to construct them?

# Chapter 7. The Rare Stuff Inside the Machine: Critical Materials and Shuttered Supply Lines

> *Sixty-nine percent of fusion suppliers say they lack the order visibility to build factory lines — because industrial suppliers still remember what happened to the companies that built NIF.*

## 7.1 The Unwritten Bill of Materials Across Pathways

Every fusion power plant is a concentrated bill of strategic elements and ultra-pure industrial materials. High-field magnetic machines wind 5,000–15,000 km of REBCO superconducting tape per plant whose superconducting layer requires high-purity yttrium, gadolinium, or europium on Hastelloy substrates (manufactured across suppliers in the U.S., Japan's Fujikura and Faraday Factory, Germany's THEVA, and South Korea's SuNAM), cooled by liquid helium recovered from natural-gas fields. Solid-state laser plants require hundreds of tonnes of platinum-free neodymium-doped phosphate glass (Nd:glass), 40 cm deuterated KD*P nonlinear crystals, and GaAs/InP wafers (Chapter 11); indirect-drive hohlraums use high-Z metals; and D-T blankets require enriched lithium-6 ($^6Li$), beryllium or bismuth/lead, and refined tungsten, vanadium, and tantalum. Critics routinely assert that critical-mineral bottlenecks prevent terawatt fusion scale, while developers rarely publish tonnes-per-GWe bills of materials to answer them. Meanwhile, 69% of fusion suppliers in the June 2026 FIA supply-chain survey reported lacking enough multi-year visibility to invest in production tooling (FIA, 2026b).

## 7.2 The Cautionary Tale of NIF's Continuous-Pour Laser Glass — and Western $^6Li$ & Beryllium

Supplier caution is grounded in hard industrial memory. To construct the National Ignition Facility at Lawrence Livermore and France's Laser Mégajoule (LMJ) near Bordeaux in the late 1990s and 2000s, DOE and France's CEA spent a decade and over $100M partnering with Japan's Hoya Corporation (Fremont, CA, LHG-8 glass) and Germany's SCHOTT (Duryea, PA and Mainz, LG-770 glass) to invent a continuous-melt, continuous-pour platinum-free optical glass furnace. That U.S.–Japanese–German–French enginnering triumph cast 3,072 forty-two-kilogram (42 kg) meter-scale amplifier slabs (~330 metric tons across 192 beamlines at NIF plus LMJ's beamlines) 20× faster, 5× cheaper, and with 2–3× higher optical homogeneity than legacy batch pot-melting. Companion lines scaled rapid-growth 40 cm KDP/KD*P crystal production (Cleveland Crystals / Gooch & Housego, and Saint-Gobain in France) and meter-class deterministic polishing (Zygo / Tinsley, and REOSC / Safran in France).

Then the one-off government construction contract ended. The continuous-pour laser-glass lines were decommissioned. With zero recurring commercial or dual-use orders between 2005 and 2022, keeping continuous-melt optical glass furnaces hot at >1,200 °C was financially impossible. When NIF achieved scientific ignition in December 2022 and commercial laser-fusion firms across the U.S., Germany, and Japan (Longview Fusion Energy Systems, Focused Energy, Marvel Fusion, Inertia Enterprises, EX-Fusion) stepped forward needing thousands of slabs per power plant, the active production lines that built NIF and LMJ no longer existed.

The exact same feast-and-famine liquidation gutted Western nuclear-materials capacity across the board:

- **Enriched Lithium-6 ($^6Li$):** the United States shut down its domestic COLEX lithium-6 enrichment plant at Oak Ridge (Y-12) in 1963 over mercury environmental hazards, leaving Western fusion ~80% reliant on foreign non-allied $^6Li$ processing unless clean crown-ether, laser, or electromigration enrichment scales domestically and across allied European and Japanese chemical plants.
- **Beryllium & Tungsten:** multiple U.S. specialty vacuum-metallurgy lines closed after the Cold War, leaving civilian nuclear beryllium dependent on a single primary U.S. processor (Materion, Elmore, Ohio) and refined tungsten >80% concentrated in non-allied supply chains despite rich tungsten metallurgy expertise in Austria (Plansee), Germany, and Japan.
- **Pathway Arbitrage & Defect-Free Detector Crystals:** excimer gas lasers (248 nm KrF at Xcimer Energy; 193 nm ArF at LaserFusionX) use abundant argon, krypton, and fluorine with zero rare-earth Nd:glass gain slabs (Obenschain et al., 2020), while advanced zone-refining and microgravity crystal-growth furnaces eliminate buoyancy-driven convection defects in high-value semiconductor detector and nonlinear optical crystals required by harsh-environment fusion diagnostics (DOE, 2023, Group 9).

Closing Chapter 7 unites two practical solutions from the 2025 Stanford–SLAC report (Levy et al., 2025, Session 4) and 2025 Royal Society *Three Lions* discussions. First, keep reconstituted optical-glass, crystal, $^6Li$, and REBCO lines continuously profitable on present-day dual-use defense, lithography, medical, and grid-conductor orders across the U.S., Europe, and Japan (Chapters 2, 3, 11). Second, adapt enhanced-geothermal directional drilling, subsurface geophysical sensing, and AI spectroscopic inversion to unlock domestic North American and allied rare-earth, lithium, and tungsten deposits.

Waiting until pilot-plant final investment decisions to cold-restart shuttered continuous-pour Nd:glass furnaces, mercury-free $^6Li$ enrichment, and specialty refractory mills imposes a 10.0-year supply path on Track B. Reconstituting continuous-melt optical glass, crown-ether $^6Li$, and REBCO tooling ahead of FID pools multi-developer forward off-take backed by DoD OSC equipment loans (Chapter 14), European/Japanese industrial co-investment, and defense photonics orders. That commitment cuts 36-to-48-month cold-restart lead times down to 6–12 months, locks allied supply chains by 2028–2032 (+5.0 years acceleration, Equation 15), and generates $10M–$75M/yr in immediate specialty-materials revenue. With chamber walls qualified and raw materials secured, pulsed fusion plants face a demanding high-speed manufacturing challenge: fabricating cryogenic fuel pellets by the hundreds of millions and shooting them into a sub-millimeter focal spot ten times every second.

# Chapter 8. Ten Shots a Second: Mass-Producing and Firing Fuel Targets for Pennies

> *NIF fires once a day at a hand-crafted target on a stationary stalk. A commercial power plant fires ten times a second at a flying cryogenic capsule that must cost less than a postage stamp.*

## 8.1 The 250-Million-Shot-per-Year Manufacturing Cliff

Inertial fusion's toughest manufactuing cliff can be stated in two numbers. At NIF, each ignition target is a precision work of artisanal micro-engineering: a diamond, beryllium, or polymer ablator shell polished to nanometer smoothness, filled via a micron fill-tube with frozen 18 K deuterium-tritium ice, suspended inside a gold or depleted-uranium hohlraum on tent membranes, aligned on a fixed stalk over hours, and fired roughly once a day at an estimated unit cost of $10,000 to $100,000+.

Now run Equation 7 for a 500 MWe commercial inertial fusion power plant (DOE, 2023, Group 5). Firing at $E_d$ = 2 MJ laser energy, gain G = 100, blanket multiplication M = 1.1, thermal efficiency $\eta_{th}$ = 0.40, and 10% wall-plug laser efficiency ($\eta_d$ = 0.10), each shot yields 88 MJ gross electric minus 20 MJ recirculated laser energy = 68 MJ (18.9 kWh) of net electricity. At $60/MWh ($0.06/kWh) wholesale grid pricing, one fusion shot generates $1.13 in gross electricity revenue. If consumable targets can absorb at most 25% of gross revenue (~$15/MWh fuel O&M), every cryogenic target must be manufactured, layered, metrologized, and injected for ≤ $0.28 (<$0.35–$0.50 across plant designs). At 10 Hz and 80% availability, the target factory next door must produce 252 million flawless targets per year, or 864,000 every day.

## 8.2 Spherical vs. Non-Spherical Injection, ASML 50 kHz Heritage, and TINEX

Three coupled physics-and-manufacturing tasks govern that target factory:

1. **Continuous Microfluidic Fabrication & Fast Layering:** replacing batch mandrel machining and 12-hour beta-layering with continuous coaxial microfluidic droplet encapsulation, UV-cured wetted-foam shells (which wick liquid and solid D-T rapidly without fragile micron fill-tubes, simultaneously slashing site tritium residence inventory for Chapters 4–5), and automated inline interferometric and X-ray quality rejection.
2. **In-Flight Cryogenic Survival & Aerodynamic Geometry:** targets accelerated pneumatically or electromagnetically to 100–400 m/s traverse several meters of 500–800 °C post-shot chamber vapor and thermal radiation in 5–20 milliseconds without melting ~19 K D-T ice by more than a fraction of a kelvin (using sacrificial sabot shields or outer frost layers). Here target symmetry matters: rotationally symmetric spherical direct-drive capsules (Xcimer Energy, LaserFusionX, Japan's EX-Fusion) require only 3-axis (x, y, z) laser beam steering, whereas cylindrical indirect-drive hohlraums (Longview Fusion Energy Systems, Inertia Enterprises) or cone-in-shell fast-ignition targets (Germany's Focused Energy and Marvel Fusion, and Osaka University's ILE) must also stabilize two angular axes (pitch, yaw) to tens of microradians in flight (DOE, 2023, Group 5).
3. **Optical Tracking & Sub-Millisecond Beam Engagement (ASML Proof):** hitting a 3 mm sphere moving at 300 m/s within ±5 to 20 μm sounds daunting until compared with existing semiconductor hardware. Session 1 of the 2024 Stanford–SLAC workshop report put the industrial proof on record: General Atomics'

HAPL injector in San Diego tracked surrogate capsules at 400 m/s twenty years ago (Petzoldt et al., 2007), Japan's EX-Fusion and Osaka University demonstarted continuous 10 Hz target tracking and engagement prototypes, and today every commercial ASML / Cymer EUV semiconductor scanner (powered by German TRUMPF $CO_2$ drive lasers and ZEISS optics) fires dual laser pulses at 30 μm molten tin droplets falling through vacuum at 50,000 droplets per second (50 kHz), five thousand times faster than a 10 Hz fusion chamber, hitting micron tolerances 24/7 in commercial chip fabs (Levy et al., 2025, Session 1).

DOE's February 2025 $105M FIRE awards recognized target delivery as inertial fusion's hinge. Those awards stood up the Target Injector Nexus (TINEX) consortium uniting national laboratories with General Atomics and industrial laser-fusion developers across direct-drive, indirect-drive, and fast-ignition pathways, complemented by German BMBF *Fusion 2040* target manufacturing grants (Focused Energy, General Atomics Europe in Dresden) and Japanese laser-target test stands, to retire 10 Hz injection and engagement hardware jointly.

Artisanal stalk-mounted target fabrication ($10k–$100k/shot at ~1 shot/day) strands inertial fusion along an 11.0-year Track C path. Continuous coaxial microfluidic wetted-foam encapsulation (<$0.35/shot) and inline X-ray metrology replace batch mandrel machining and 12-hour beta-layering loops. Adapting proven ASML/TRUMPF 50 kHz EUV droplet-tracking optics alongside the shared DOE TINEX injector test-bed and recurring consumable-target supply contracts ($10M–$50M/yr) accelerates 10 Hz target delivery by +5.5 years into 2028–2032 (Equation 15) and unlocks Stage 2 EMM valuation step-ups. Connecting 14 MeV walls (Ch. 6), critical materials (Ch. 7), and 10 Hz targets (Ch. 8) exposes the central meta-bottleneck of heavy energy engineering: how fusion avoids the twenty-year, ten-billion-dollar cost overruns of stick-built nuclear construction through physics-grounded AI simulation and factory learning curves.

# Chapter 9. Simulating the Machine Before Pouring Concrete: Science-Based AI and Learning Curves

> *If you type “build a fusion reactor that works” into a text-trained large language model, it fails – because burning plasmas, neutron cascades, and magnetohydrodynamic instabilities obey partial differential equations, not internet prose. Embedding those conservation laws into Science-Based AI and factory modularity is what bends fusion's cost curve.*

## 9.1 The Nature Energy Learning-Rate Warning (2%–8% vs. 15%–20%)

Fusion's hardest historical critique is not its physics. It is its calendar and its capital cost. Across the industry, Commonwealth Fusion Systems targets ~400 MWe grid delivery in Virginia in the early 2030s, Helion Energy signed a 50 MWe PPA with Microsoft for 2028, and Germany's Proxima Fusion and Gauss Fusion target European demonstration plants in the 2030s. Yet the FIA commercialization survey (Figure 2) still centers around 2032–2033 even as five developers slipped into the 2040s between 2025 and 2026 (FIA, 2026a). In April 2026, Tang, Noll, Panda, Bowen, and colleagues published an econometric audit in *Nature Energy* measuring empirical cost-reduction learning rates (LR) across historical nuclear, turbine, chemical, and energy megaprojects. Their conclusion confronts every fusion financial model. Bespoke, stick-built energy plants achieve learning rates of only 2% to 8% per doubling of cumulative capacity, not the 15%–20% assumed in optimistic fusion LCOE projections (Tang et al., 2026; Figure 14).

Equation 8 ($C(k) = C_0 (1 - LR)^k$) shows why that gap is decisive for lifetime economic gain ($Q_{econ} > 1$, Equation 16). After five doublings (32 commercial plants built):

- **At LR = 2% (civil nuclear megaprojects such as Vogtle, Flamanville 3, Hinkley Point C, or ITER):** Plant 32 still costs 90% of FOAK ($0.90\ C_0$);
- **At LR = 5%–8% (Nature Energy megaproject baseline):** Plant 32 costs 66%–77% of FOAK;
- **At LR = 15%–20% (factory-built solar, batteries, gas aeroderivatives):** Plant 32 falls to 33%–44% of FOAK, crossing ≤ $60/MWh wholesale parity and driving $Q_{econ} \gg 1$.

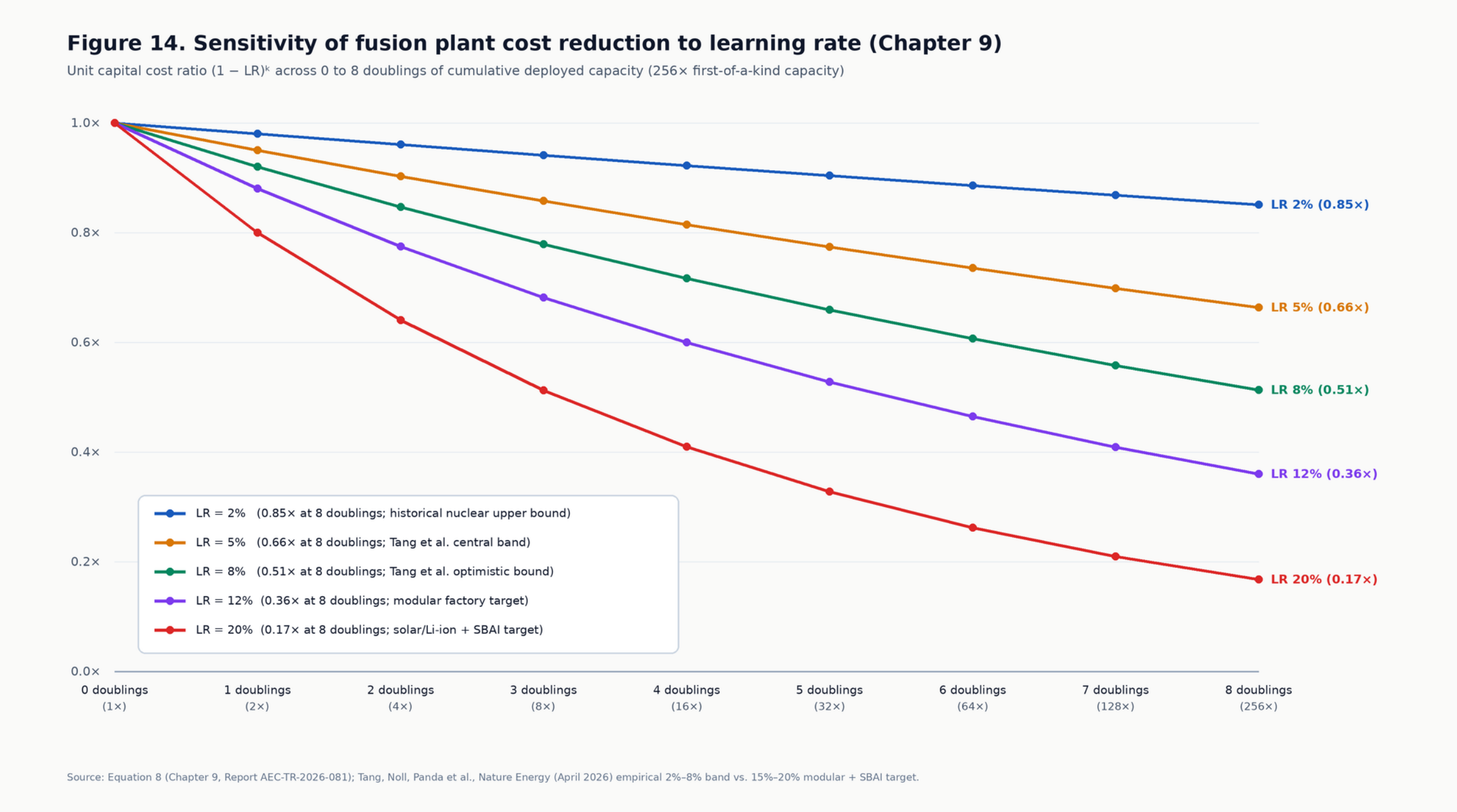

*Figure 14 – Fusion plant unit capital cost $C(k)/C_0 = (1 - LR)^k$ across zero to eight capacity doublings: bespoke civil megaprojects (LR = 2%–8%, Tang et al., 2026) vs. Science-Based AI + modular factory production (LR = 15%–20%, Chapter 9).*

## 9.2 Why Text AI Fails and Science-Based AI + Modular Factories Succeed

Why do civil megaprojects learn at 2% while semiconductor and modular hardware lines learn at 20%? Stick-built plants discover multi-physics coupling errors *after pouring concrete*, triggering multi-year field rework, whereas semiconductor fabs iterate millions of designs *in silico* before taping out a single wafer.

Ask any frontier conversational LLM to design a working commerical fusion core and the limit of pure text modeling becomes obvious. Tokenized internet text contains zero experimental phase-space trajectories of 10 Hz laser-plasma instabilities, 20 T tokamak tearing-mode disruptions, or 14.1 MeV tungsten cascade trapping. Science-Based AI (SBAI), grounded in early enterprise Science-Based AI systems (NobleAI, founded 2017) and foundational U.S. patents embedding differential-equation constraints and physical invariants directly into machine-learning architectures (Levy et al., 2021, 2022), was a central technical pillar of the 2024 Stanford–SLAC workshop report (Levy et al., 2025, Session 3; DOE, 2023, Groups 7–8). It closes that gap by hard-coding conservation of mass, momentum, energy, Maxwell's equations, kinetic Particle-in-Cell (PIC) Vlasov-Fokker-Planck dynamics, and quantum molecular dynamics into neural operators and real-time data-assimilation controllers:

1. **50%–66% Hardware Iteration Acceleration (Equation 15):** trained on FAIR-formatted experimental shots from NIF, OMEGA, DIII-D, JET, Germany's Wendelstein 7-X, France's CEA WEST, Japan's JT-60SA and LHD, and 1 MHz ultrafast X-ray scattering at SLAC's LCLS-II (Levy et al., 2025, Sessions 2–3), SBAI surrogates run 3D radiation-hydrodynamic, stellarator-coil, and divertor-exhaust optimizations 1,000×–10,000× faster than brute-force exascale codes, cutting physical design-build-test cycles by 50% to 66% (2×–3× faster iteration) and catching disruption or optical-damage modes before steel is ordered.
2. **Factory-Built Subsystems + Brownfield Coal/Gas Steam Repowering:** shifting >70% of plant capex into assembly-line modules (GaAs diode bars, REBCO magnet cassettes, microfluidic targets, skid-mounted tritium loops) and dropping the fusion heat island into retiring coal and combined-cycle gas plants across North America, Germany, Britain, and Japan (reusing exisitng steam turbines, cooling towers, and grid switchyards to save 30%–40% of balance-of-plant civil capex; *Star Cities*) lifts fusion out of the 2%–8% construction trap onto a 15%–20% factory learning curve.

Trial-and-error steel prototyping at 2%–8% civil learning rates pins Track C at $\tau_{9,0} = 13.0$ years. Deploying physics-constrained SBAI PDE/PIC surrogates running $10^3$–$10^4\times$ faster than brute-force exascale codes cuts physical design-build-test cycles by 50%–66% while shifting >70% of capex onto 15%–20% modular factory lines. Combined with brownfield coal and gas steam repowering (saving 30%–40% of BOP capex and bypassing greenfield transmission queues) and $10M–$60M/yr in immediate SBAI software revenues, this shifts Track C down to 6.5 years (+6.5 years net acceleration into 2029–2033, Equation 15). Simulation and modularity compress how fast a machine is designed and manufactured. Chapter 10 turns to the core engine inside that machine and how lasers, pulsers, magnets, and fuels achieve true wall-plug electrical gain ($\eta_d G \geq 10$) and lifetime economic viability ($Q_{econ} > 1$).

# Chapter 10. Plugging Into the Grid: Drivers, Fuels, and True Wall-Plug Gain

> *Plasma gain without wall-plug efficiency is a physics headline, not a power plant. Multiply the two together – and only when the product clears ten does a city stay lit.*

## 10.1 From Scientific Ignition ($Q_{sci} = 4.13$) to $\eta_d G \geq 10$ and Lifetime Economic Gain

No metric in fusion is misunderstood more widely than gain. On 5 December 2022, Lawrence Livermore's National Ignition Facility (NIF) crossed scientific breakeven (3.15 MJ fusion output from 2.05 MJ UV laser light delivered to the hohlraum, $Q_{sci} = G = 1.54$; Abu-Shawareb et al., 2024). Across eleven igniting shots through 2026, reviewed in Session 1 of the 2024 Stanford–SLAC workshop (Levy et al., 2025), yield climbed to 3.88 MJ (July 2023), 5.2 MJ (February 2024), and 8.6 MJ ($G = 4.13$ on 2.08 MJ UV light, 7 April 2025; LLNL, 2025). That sequence retired the question of whether controlled laboratory ignition works.

Why, then, cannot NIF put power onto the California grid? NIF's flashlamp-pumped glass amplifiers convert only ~0.5% of wall-plug electrical energy (~400 MJ stored in capacitor banks) into 351 nm UV light on target, yielding a wall-plug product $\eta_d G \approx 0.02$. Equation 2 states the universal power-plant rule derived in DOE's Basic Research Needs report (DOE, 2023): with driver wall-plug efficiency $\eta_d$, target or plasma gain $G$, blanket energy multiplication $M \approx 1.1$, and thermal-to-electric efficiency $\eta_{th} \approx 0.40$, the fraction of gross plant electricity recirculated just to keep the driver running is $f_{rec} = 1 / (\eta_d G \eta_{th} M)$. Keeping recirculating power at or below 25% ($Q_{eng} \geq 4$) requires $\eta_d G \geq 10$. A 10%-efficient diode-pumped or excimer laser requires $G \approx 100$. A 30%-efficient pulsed-power driver requires $G \approx 35$.

Generalizing this physical power balance across the plant's thirty-year operating ledger defines lifetime economic gain ($Q_{econ} > 1$, Equation 16; Whyte, Lo et al., 2026). Clearing $Q_{sci} > 1$ is not enough. Even $Q_{eng} > 1$ fails if high recirculating power ($f_{rec} > 0.30$), frequent first-wall outages (Chapter 6), expensive semicondutor drivers (Chapter 11), or purely dilutive venture cost of capital (Chapter 14) consume the plant's net revenue margin.

## 10.2 The Three Architectural Forks Across Drivers, Confinement, and Advanced Fuels

Commercial programs across the United States, Europe, and Japan divide today across three technical fronts (Figure 15):

1. **Inertial Coupling, Wavelengths & Final-Optic Survival:** indirect drive is led by Longview Fusion Energy Systems – whose design basis is NIF’s demonstrated ignition physics and laser architecture, developed by the team that designed, built, commissioned, and operated NIF – alongside Inertia Enterprises, replacing 0.5% flashlamps with 10%–12% diode-pumped solid-state lasers (DPSSLs) at 5–15 Hz ($G \approx 80–120$ design, $\eta_d G \approx 9–14$) while drawing on French CEA Laser Mégajoule and U.S. HAPLS optical heritage. Direct drive illuminates spherical capsules directly without a hohlraum to couple 4–5× more laser energy into compressed fuel; Obenschain et al. (2020) published radiation-hydrodynamic designs using deep-UV 193 nm argon-fluoride (ArF) broad-bandwidth (5–10 THz) excimer lasers (LaserFusionX, building on NRL Electra's 90,000-shot 5 Hz run) suppressing cross-beam energy transfer (CBET) and two-plasmon decay (TPD) instabilities to reach simulated $G > 120$ below 1 MJ at 7%–10% wall-plug efficiency, alongside 248 nm KrF excimer amplifiers (Xcimer Energy, 8–10 MJ UV) and proton or laser fast ignition advanced in Germany and the U.S. by Focused Energy (building on GSI Darmstadt PHELIX and LLNL/OMEGA campaigns; Reagan, Bayramian, & Ditmire, 2024) and in Japan by Osaka University's Institute of Laser Engineering (*Gekko XII / LFEX*) and EX-Fusion. To prevent 14.1 MeV neutrons and debris from destroying final glass mirrors, recent high-energy-density optics experiments reviewed at the 2024 Stanford–SLAC workshop demonstrated damage-immune transient gas and plasma diffractive gratings (~40% diffraction efficiency, 70 ns period; Levy et al., 2025, Session 1).

2. **Magnetic & Magneto-Inertial Confinement:** high-field 20 T REBCO tokamaks (Commonwealth Fusion Systems SPARC/ARC in Massachusetts, Tokamak Energy in the U.K., and ENEA/Eni's DTT at Frascati, Italy, complemented by superconducting operations on Japan's QST JT-60SA in Naka, France's CEA WEST at Cadarache, and South Korea's KSTAR), beam-driven field-reversed configurations (publicly merging TAE Technologies), and advanced stellarators and heliotrons (Type One Energy in the U.S., Proxima Fusion and Gauss Fusion in Germany building directly on Max Planck IPP's Wendelstein 7-X in Greifswald, Renaissance Fusion in Grenoble, France combining HTS coils with flowing liquid-metal walls, and Helical Fusion in Japan building on NIFS's Large Helical Device) apply 40%–50% RF, neutral-beam, and gyrotron wall-plug heating toward $Q_{\text{plasma}} > 10$ (Equation 1; Wurzel & Hsu, 2022), trading steady-state magnets or neutral beams against disruption mitigation and divertor exhaust (~10 $MW/m^2$). Pulsed magnetic direct-drive liners (Pacific Fusion, 50–60 MA Marx/LTD bricks at 20%–35% efficiency building on Sandia Z MagLIF scaling), sheared-flow Z-pinches (Zap Energy), liquid-metal magnetized target compression (publicly listed General Fusion, NASDAQ: GFUZ), and inductive field-reversed configurations (Helion Energy, >40% direct inductive energy recovery on *Trenta* and *Polaris*) trade steady-state superconducting vessels for repetitive pulsed compression.

3. **Aneutronic (p-$^{11}B$) & Muon-Catalyzed (μCF) Fuels:** proton-boron ($p + {}^{11}B \rightarrow 3\alpha + 8.7$ MeV, pursued via petawatt laser avalanche by Australia's HB11 Energy and Germany's Marvel Fusion and via beam-driven plasmas by TAE) eliminates 14.1 MeV neutron damage and tritium breeding (Chapters 4–6), paying for it with ~600 keV peak cross-section temperaures where high-Z bremsstrahlung losses forbid thermal equilibrium net gain (Equation 9; Rider, 1997; Putvinski, Ryutov, & Yushmanov, 2019; Lackner et al., 2023) and require non-thermal petawatt laser or ultra-short-pulse alpha-avalanche physics. Muon-catalyzed fusion (Acceleron Fusion) operates without high-temperature plasma, racing cumulative fusions per negative muon before alpha-sticking ($\omega_s \approx 0.5\%$, $X_c < 200$, Equation 10) against the GeV beam energy required to generate each muon.

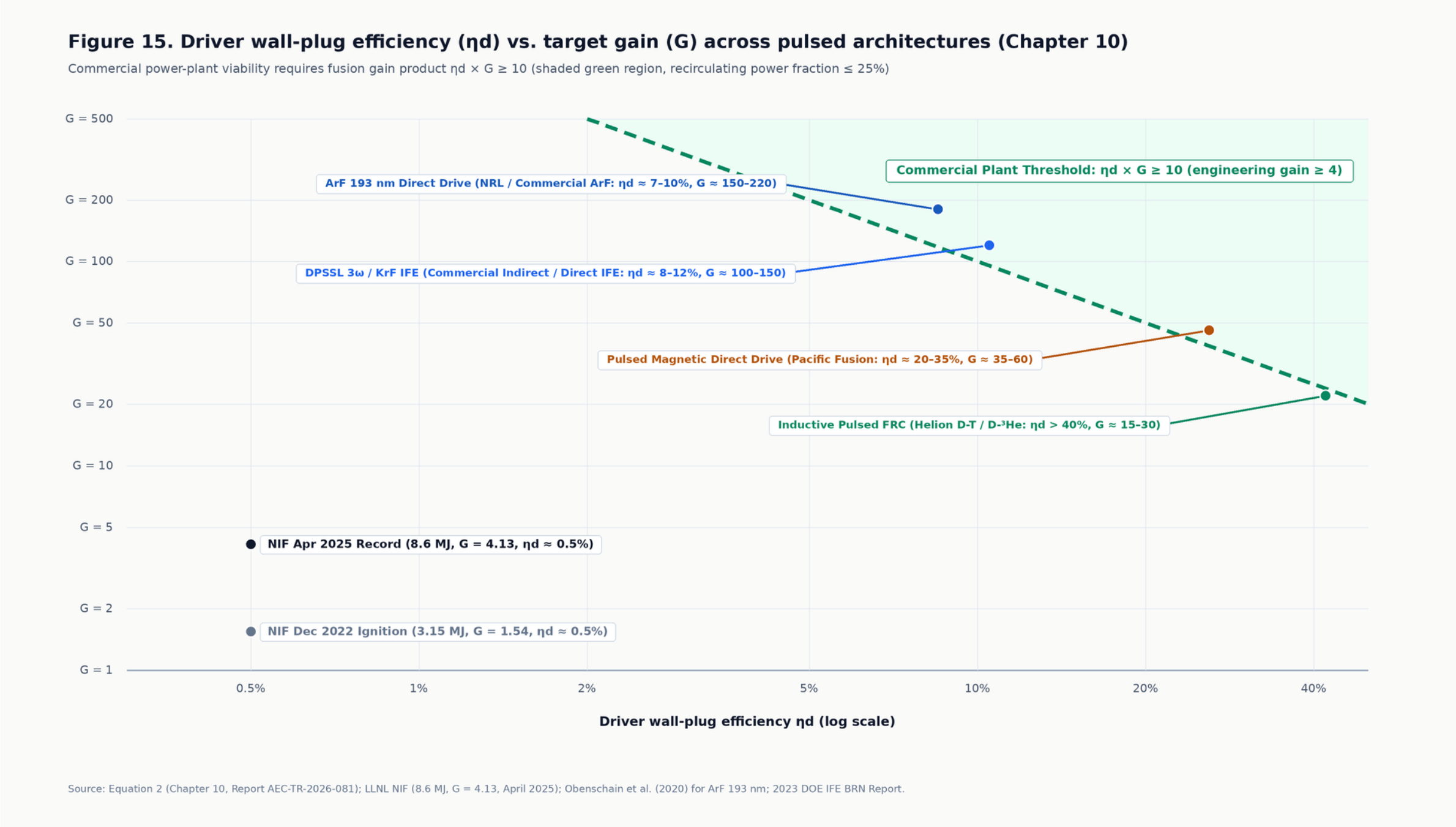

*Figure 15 – Driver wall-plug efficiency ($\eta_d$) vs. target gain (G) across pulsed fusion architectures relative to the $\eta_d \, G = 10$ commercial plant threshold (Chapter 10).*

Scaling standalone plasma experiments sequentially into monolithic power cores takes 11.5 years on Track C. Commercial developers can build directly on NIF's 8.6 MJ ignition physics, 20 T REBCO magnet proof, and W7-X / JT-60SA / WEST confinement records with SBAI LPI/MHD instability control and damage-immune plasma final optics. Assembling modular LTD pulser bricks, DPSSL beamlines, and ArF amplifiers on parallel factory lines and demonstrating auditable $\eta_d \, G \geq 10$ ($Q_{eng} \geq 3–4$, $Q_{econ} > 1$) then unlocks binding hyperscaler and utility PPAs without equity freezes. That integrated path accelerates driver proof by +5.5 years into 2028–2033 (Equation 15) and catalyzes 40×–142× EMM step-ups (30.1% → 58.6%/yr IRR). For solid-state laser fusion, replacing 0.5% flashlamps with 10%–20% semiconductor laser diodes immediately exposes a decisive hardware cost line: the wafer-fab price of the diodes themselves.

# Chapter 11. From Forty Cents to a Penny a Watt: The Semiconductor Diodes Behind Fusion Lasers

> *At forty cents per peak watt, the semiconductor diodes that pump a single two-megajoule fusion laser cost four billion dollars — more than the entire power plant around it. Until the diode is a wafer-fab commodity, the laser is the plant.*

## 11.1 The 10-Gigawatt Peak-Power Cost Cliff (Equation 13)

Solid-state laser-fusion systems rely on gallium-arsenide (GaAs) diode arrays to pump amplifier slabs. DOE's 2023 IFE Basic Research Needs report (Driver Panel, citing 2020–2022 LLNL, German TRUMPF / Fraunhofer ILT / Laserline, French Thales, and Japanese Hamamatsu Photonics gigawatt foundry studies) stated the bottleneck plainly. Pump diodes represent ~60% of an IFE driver's capital cost even at scale, and a single demonstrator plant requires more peak diode wattage than total annual worldwide laser-diode output today. DOE's own Technology Readiness Level (TRL) audit scored ELI Beamlines' petawatt DPSSL (built by LLNL and Thales) TRL 5 on technical perfomance yet TRL 4 solely on diode cost (DOE, 2023).

Equation 13 shows why. Delivering $E_L = 2$ MJ of UV laser light on target at $\eta_{oo} = 20\%$ optical-to-optical efficiency requires $E_p = E_L / \eta_{oo} = 10$ MJ of diode pump light per pulse. Because that pump energy must be delivered inside the $\tau_s \approx 1$ millisecond upper-state fluorescence lifetime of Nd:glass or Yb:YAG before excited ions decay spontaneously, peak diode power is $P_d = E_p / \tau_s = 10$ gigawatts ($10^{10}$ W):

- **At $0.40 / W peak (2025–2026 defense/industrial batch pricing of $0.30–$0.50/W):** diodes alone cost $4.0 billion, driving lifetime $Q_{econ}$ well below unity (Equation 16);
- **At $0.10 / W peak (near-term dedicated 150 mm GaAs wafer milestone):** diodes cost $1.0 billion;
- **At $0.01 / W peak ($0.007–$0.02/W commercial IFE target):** diodes cost $100 million, turning the fusion driver into a bankable industrial subsystem (Figure 16).

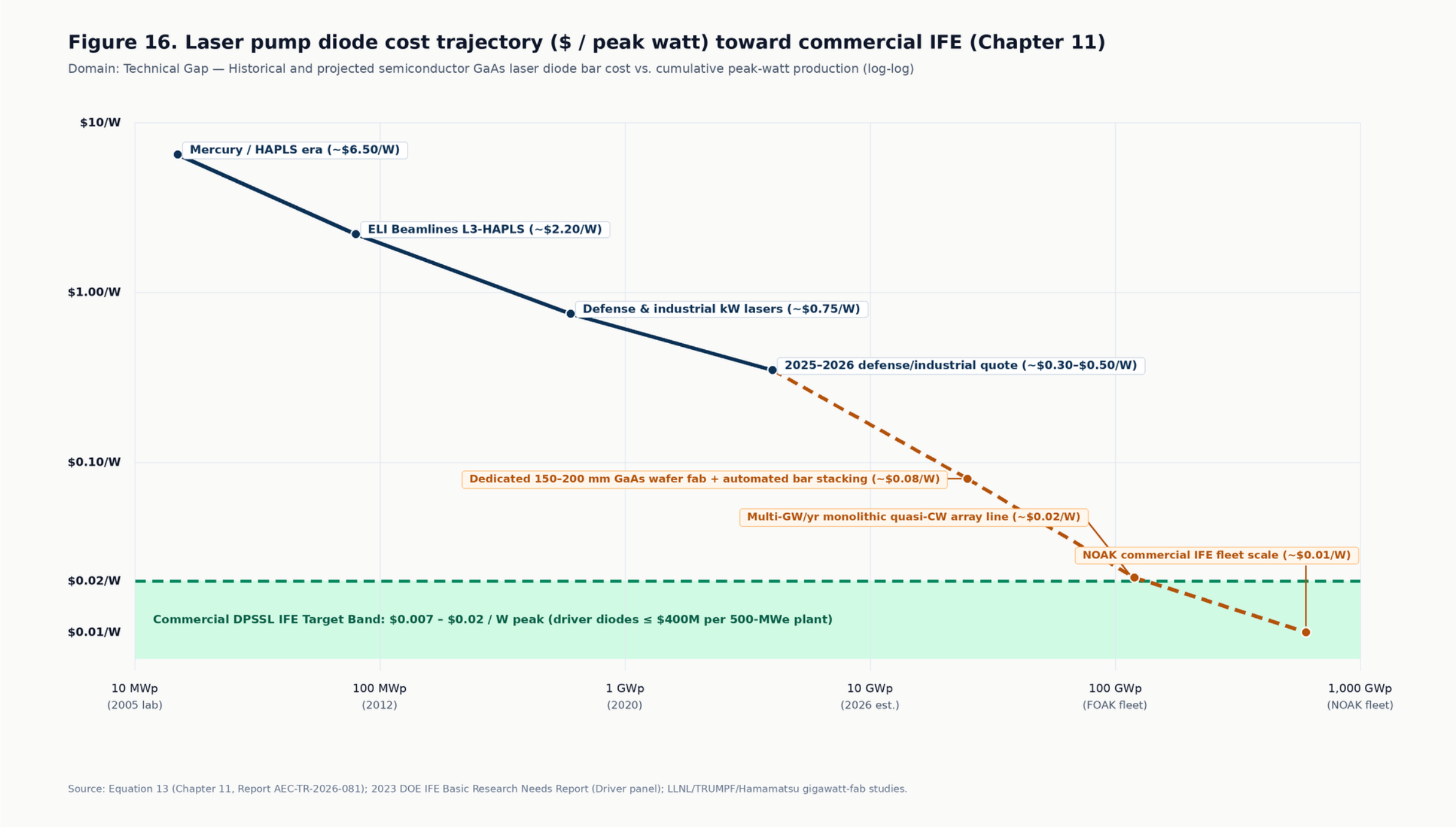

*Figure 16 – Semiconductor laser pump diode cost ($/W peak) vs. cumulative $GW_{peak}$ production volume from defense batches (~$0.35–$0.40/W) to dedicated 150–200 mm GaAs wafer foundries (≤ $0.01/W, Chapter 11).*

## 11.2 Three Parallel Industrial Escapes: 200 mm GaAs Foundries, Long-Storage Tm:YLF, and Excimers

Technology neutrality funds three independent routes across this cliff simultaneously:

1. **Automated 150–200 mm (6–8 inch) GaAs Wafer Foundries:** transitioning from hand-indexed 100 mm defense bar packaging to high-throughput 150–200 mm metal-organic chemical vapor deposition (MOCVD) epitaxy, monolithic multi-junction bars, facet passivation raising per-bar peak power 2–3×, and wafer-scale micro-channel cooling across U.S. (Coherent, Lumentum, nLIGHT), German (TRUMPF, Jenoptik, Laserline, Fraunhofer ILT under BMBF *Fusion 2040*), French (Thales, Lumibird), and Japanese (Hamamatsu Photonics) photonics lines, co-financed by immediate defense counter-drone directed-energy and industrial laser orders (Chapter 3) alongside pooled IFE commitments (Longview Fusion Energy Systems, Focused Energy, Marvel Fusion, Inertia Enterprises, EX-Fusion).
2. **Long-Storage Gain Media (10× Fewer Diodes):** by Equation 13, doubling gain-medium storage time $\tau_s$ cuts peak diode power and cost in half. Switching to thulium-doped Big Aperture Thulium (BAT Tm:YLF, $\tau_s$ ≈ 10–15 ms at 2 μm wavelength), a high-energy laser research thrust at LLNL and Stanford reviewed in the 2025 workshop report (Levy et al., 2025, Session 1), reduces required peak diode power tenfold (10 GW → 1 GW), making IFE commercially viable even at $0.05–$0.10/W diode pricing in exchange for an added harmonic conversion stage.
3. **Diode-Free Gas & Pulsed-Power Drivers:** electron-beam-pumped excimer lasers (248 nm KrF at Xcimer Energy; 193 nm ArF at LaserFusionX) and linear-transformer-driver pulsers (Pacific Fusion) buy zero semiconductor pump diodes, shifting enginnering onto foil hibernation and pulsed switches.

Waiting for incremental industrial photonics growth to push pump diodes from $0.40/W ($4.0B/laser) to $0.01/W ($100M/laser) imposes a 12.0-year Track C capex bottleneck. Deploying automated 150–200 mm

GaAs MOCVD wafer packaging, monolithic multi-junction bars, and 10–15 ms Tm:YLF long-storage optics while standing up dedicated gigawatt wafer lines co-financed by DoD OSC equipment debt (Chapter 14), German BMBF *Fusion 2040* photonics grants, and $25M–$150M/yr directed-energy orders cuts solid-state IFE driver capex below $500M by 2029–2033 (+6.0 years acceleration, Equation 15). All eight Technical Gaps (Chapters 4–11) now have bounded engineering solutions. Chapters 12 and 13 turn to the Regulatory Gaps governing how domestic licensing statutes, three-class allied sharing and science diplomacy, and accredited plant operators bring commercial machines legally onto the grid.

# Chapter 12. Rules, Borders, and Open Workbenches: Domestic Licensing, Allied Sharing, and Science Diplomacy

> *Fusion was the most international science of the last century. Its commercial buildout is national by capital and regulated by statute – while the test-beds and talent that retire its hardest bottlenecks sit distributed across treaty allies.*

## 12.1 Domestic Statutory Certainty: 10 CFR Part 30 (US), Energy Act 2023 s.156 (UK), and Allied Frameworks

Regulation for >500 K extreme energy must operate as part of the Fusion Platform. As the 2025 Stanford–SLAC whitepaper argued, rules must be technology-neutral, risk-informed, and proportionate to fusion's physical hazard profile rather than inherited from uranium fission (Levy et al., 2025, Session 5). Washington and London have enacted the right statutory foundation. Berlin, Tokyo, and Paris are moving along parallel non-fission tracks. On 13 April 2023, the U.S. Nuclear Regulatory Commission voted unanimously to license commerical fusion machines under 10 CFR Part 30 (byproduct material), the framework governing hospital particle accelerators and cyclotrons, rather than 10 CFR Part 50/52 fission-reactor rules (SRM-SECY-23-0001; NRC, 2023). Congress codified that boundary in Section 205 of the bipartisan ADVANCE Act of 2024 (Pub. L. 118-67), and on 26 February 2026 the NRC published its proposed rule *Regulatory Framework for Fusion Machines* (91 FR 9473; NRC, 2026). Britain enacted parallel clarity via Section 156 of the UK Energy Act 2023, excluding fusion from nuclear-site licensing under Environment Agency and HSE oversight. In parallel, Japan's Cabinet Office *Fusion Energy Innovation Strategy* and Nuclear Regulation Authority (NRA) opted to regulate fusion under radiation-hazard and accelerator-class safety standards rather than fission reactor law. Meanwhile, Germany's Federal Ministry for the Environment (BMUV) and BMBF *Fusion 2040* framework advance non-fission radiation-protection licensing outside the closed *Atomgesetz* fission phase-out statute. As highlighted in Session 5 of the 2024 Stanford–SLAC report (Levy et al., 2025), harmonizing Agreement-State implementation and clear Probabilistic Risk Assessment (PRA) tritium thresholds (<500 g, Chapter 4) locks in a five-year licensing advantage over fission reactors.

## 12.2 The Three-Class Export, Remote-Talent, and Science-Diplomacy Architecture (Class Gamma, Class Beta, Class Alpha)

Domestic Part 30 clarity still collides with Cold War cross-border controls whenever hardware or engineers cross national lines. Half of the world's 56 private fusion companies (28 of 56) are American, yet commercial hardware intersects three U.S. export regimes: ITAR (22 CFR Part 121 Categories IV, XII, XV covering space propulsion and directed-energy optics), EAR (15 CFR Part 774 Categories 0, 2, 3, 6 covering high-average-power lasers, pulsed-power switches, and tritium plants), and DOE 10 CFR Part 810 foreign nuclear assistance. Meanwhile, the physical test-beds solving Chapters 4, 5, 6, 10, and 11 sit distributed across allied borders:

- **United Kingdom:** UKAEA Culham's Hydrogen-3 Advanced Technology (H3AT) loop, £200M LIBRTI blanket test-bed, OAS operator academy, and STEP prototype at West Burton;
- **France:** CEA Cadarache's WEST long-pulse tungsten-divertor tokamak alongside ITER host infrastructure, CEA's Laser Mégajoule (LMJ) near Bordeaux, Thales petawatt/DPSSL laser lines, and Renaissance Fusion in Grenoble;

- **Germany:** BMBF's €1 billion *Fusion 2040* national program, Max Planck IPP's Wendelstein 7-X stellarator in Greifswald, KIT's Tritium Laboratory Karlsruhe, GSI Darmstadt's PHELIX laser, Fraunhofer ILT / TRUMPF / Laserline / SCHOTT photonics lines, and private leaders Focused Energy, Proxima Fusion, Marvel Fusion, and Gauss Fusion;
- **Japan:** QST's JT-60SA superconducting tokamak in Naka (built jointly with Europe), Osaka University ILE's *Gekko XII / LFEX* fast-ignition lasers, NIFS's Large Helical Device in Toki, the April 2024 U.S.–Japan MORE (Fusion Energy) Partnership, and industrial leaders Kyoto Fusioneering (UNITY-1/2), Helical Fusion, EX-Fusion, Hamamatsu, and Hoya;
- **Spain, Italy, South Korea, Canada & Australia:** Spain's ~€700M IFMIF-DONES 14 MeV neutron source in Granada; Italy's ENEA/Eni Divertor Tokamak Test (DTT) facility at Frascati; South Korea's KSTAR superconducting tokamak and HTS tape lines; Canada's General Fusion, CNL Chalk River tritium loops, and Ontario CANDU fleet; and Australia's HB11 Energy and university petawatt laser hubs under AUKUS, even as global strategic competitors accelerate state-backed and private fusion construction programs (FIA, 2026a).

Replacing slow, case-by-case export filings with a Three-Class Export, Remote-Talent, and Science-Diplomacy Architecture (Figure 17), enforced by a 90-day statutory jurisdictional clock, protects genuine weapons secrets while unlocking allied speed:

- **Class Gamma ($\gamma$) — Controlled Dual-Use & Weapons-Adjacent Perimeter (Small Yard, High Fence):** classified radiation-hydrodynamics implosion codes, weapons-grade radiative-opacity tables, stockpile target geometries, weaponizable pulsed-power switches, and military space-propulsion articles stay strictly fenced, shared among allies solely via pre-cleared defense channels such as the August 2024 AUKUS ITAR § 126.7 (22 CFR § 126.7) exemption.
- **Class Beta ($\beta$) — Pre-Cleared Allied Test-Beds & the Cleared Global Workbench:** commercial lithium blankets, tritium loops, 20 T superconducting magnets, industrial GaAs diodes, UHTCs, and chamber diagnostics breed zero plutonium and use zero fissile uranium. Paired with the NRC's February 2026 proposed 10 CFR Part 110 rule (licensing fusion exports alongside particle accelerators rather than fission utilization reactors, avoiding multi-year 123-Agreement delays) and a 90-day statutory clock, Class Beta lets U.S., British, French, German, Japanese, Canadian, and Australian firms qualify blankets and optics at Culham, Cadarache, Greifswald, Karlsruhe, Naka, or Granada without multi-year licensing limbo. Just as important for human capital (Chapter 13), modernizing deemed-export rules via person-based multi-year vetting and 22 CFR § 120.54 end-to-end encrypted technical-data principles creates a Cleared Global Workbench: vetted scientists, engineers, and founders across allied research universities and engineering hubs continue working on fusion companies from where they live without being forced to uproot their families across borders.
- **Class Alpha ($\alpha$) — Open Fundamental Plasma & Particle-Physics Science Diplomacy:** reaffirming President Reagan's 1985 NSDD-189 on fundamental research alongside open safety benchmarks, public tritium-accountancy standards, and international basic plasma and particle-physics collaborations sustains technical legibility and non-proliferation verification without transferring Class Gamma codes or drivers. That framework honors the diplomatic precedent of the 1958 Geneva Atoms for Peace declassification, the 1985 Reagan–Gorbachev Geneva Summit launching ITER, and joint detector and accelerator research at CERN and SLAC. Because international science diplomacy and strategic geopolitical competition across extreme energy constitute a major domain in their own right, this Class Alpha architecture will be detailed in forthcoming AE Blue Capital reports on the topic in 2027.

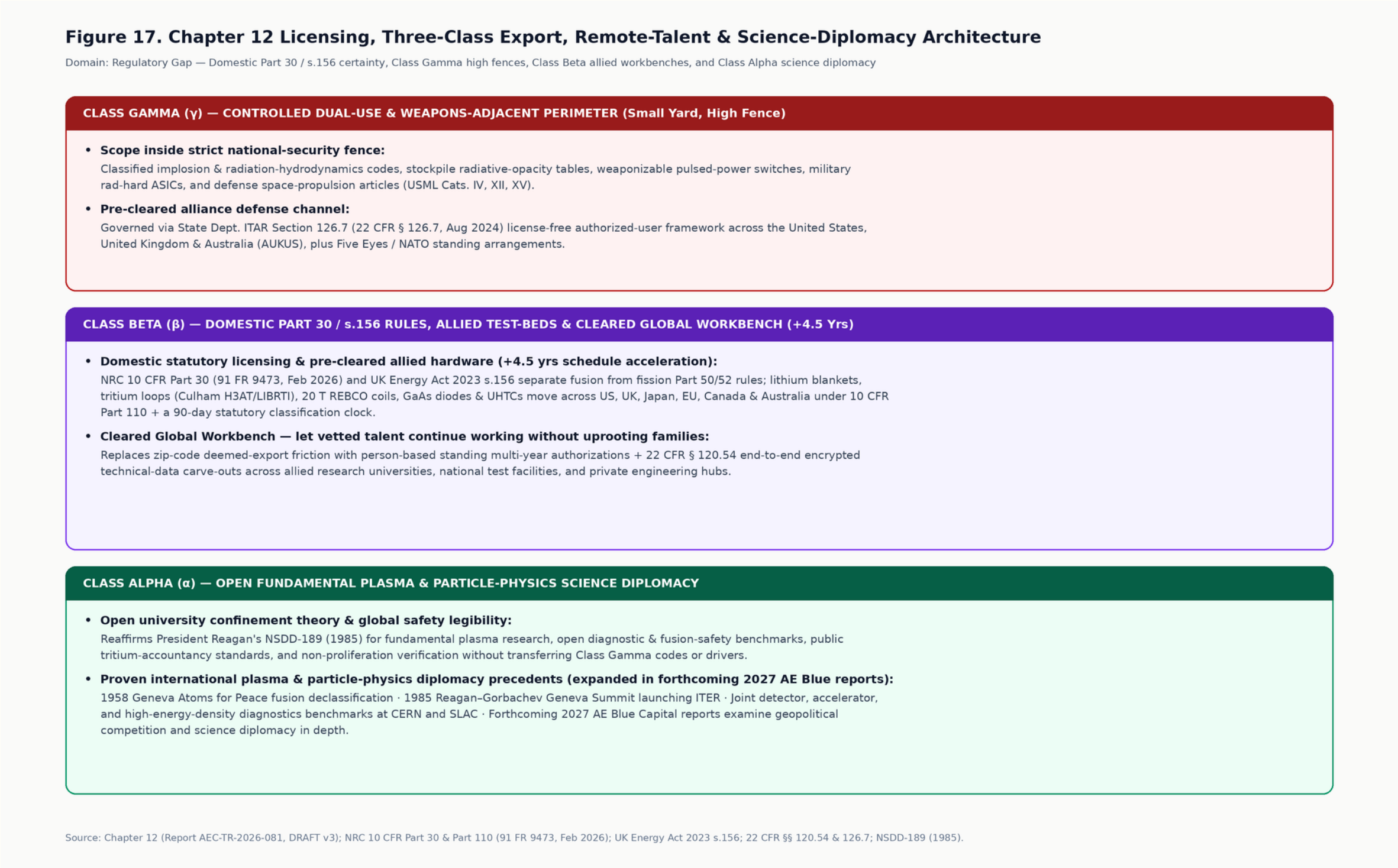

*Figure 17 – Domestic Part 30/s.156 licensing certainty, Class Gamma high fences on weapons-adjacent articles, Class Beta pre-cleared allied test-beds and Cleared Global Workbench, and Class Alpha open plasma and particle-physics science diplomacy (detailed in forthcoming 2027 reports; Chapter 12).*

Treating non-fissile fusion hardware under fission-era reactor dockets and case-by-case export filings imposes a 9.5-year Track D regulatory path. Enacting clear <500 g Part 30 PRA safety thresholds, statutory 10 CFR Part 30/110 and UK s.156 rules, a 90-day Class Beta allied test-bed clock across U.K., French, German, Spanish, and Japanese facilities, and the Cleared Global Workbench eliminates multi-year Part 50/52 hearings, 123-Agreement delays, and forced talent relocations while expanding supplier order books 2×–3× across allied markets. Together, those reforms accelerate licensing and allied hardware qualification by +4.5 years into 2028–2032 (Equation 15). Licensing the machine and connecting allied design teams leaves the second half of the regulatory equation right behind it: accrediting the tens of thousands of Part 30 plant operators and tritium technicians required to commission and run two hundred and fifty power stations.

# Chapter 13. Who Will License and Run Two Hundred Fifty Power Plants? Accredited Crews and Part 30 Readiness

> *Today's sixteen-thousand-person fusion workforce was built to discover. The workforce that licenses and runs a fleet is built to operate — creating accredited skilled jobs in every community that hosts a plant.*

## 13.1 From 16,000 Researchers to 190,000 Accredited Operators and Tradespeople (Equation 11)

Private fusion and its supply chain employ over 16,000 people as of July 2026 (up from ~3,000 in 2023). That workforce is split across 23% scientists, 40% engineers, and 37% technician, business, and administrative roles, with 35% of companies already reporting skilled-labor bottlenecks (FIA, 2026a). Two-thirds scientists and engineers is the natural staffing profile of laboratory prototypes. A regulated electric power industry looks the opposite.

Commercial power generation inverts the human-capital scaling law of laboratory plasma physics. As Princeton Professor of Physics Emeritus William Happer (former Director of the DOE Office of Energy Research) emphasized in Princeton discussions informing this chapter (Happer, 2026), proving ignition or burning-plasma physics requires a concentrated cadre of PhD plasma physicists. By contrast, deploying a commercial fleet of hundreds of modular power stations scales licensed control-room operators, radiation-protection and tritium technicians, high-vacuum and cryogenic mechanics, and instrumentation-and-control (I&C) trades linearly with unit count. Private-sector operator accreditation and plant-floor reliability therefore govern fleet economics. Commercial nuclear benchmarks quantify that multiplier directly: conventional U.S. 1 GWe light-water reactors employ 500–800 permanent site staff (NEI, 2024), and NuScale's NRC-approved small modular reactor plan projects 250–350 permanent staff per multi-module plant. Meanwhile, peak on-site construction trades reached ~9,000 workers at Georgia's Vogtle Units 3 & 4, >8,500 at France's Flamanville 3, and >10,000 at Britain's Hinkley Point C. By Equation 11, deploying a modest 100 GWe commercial fusion fleet (250 modular plants at 400 MWe each) requires 62,500 to 125,000 permanent site operations and maintenance (O&M) personnel. Under DOE's 2024 *Pathways to Commercial Liftoff: Advanced Nuclear* coefficient of 1,875 workers/GWe, that scales to ~190,000 total permanent industry staff plus 190,000 to 310,000 concurrent construction trades across ~60 active sites (Figure 18). Simultaneously, the UK Nuclear Skills Taskforce (May 2024) concluded that Britain's civil and defense nuclear sector must recruit 40,000 additional personnel by 2030, alongside parallel technical-trade initiatives across France's *Université des Métiers du Nucléaire*, Germany's dual *Fachkräfte* apprenticeship system, and Japan's QST/J-Fusion engineering tracks.

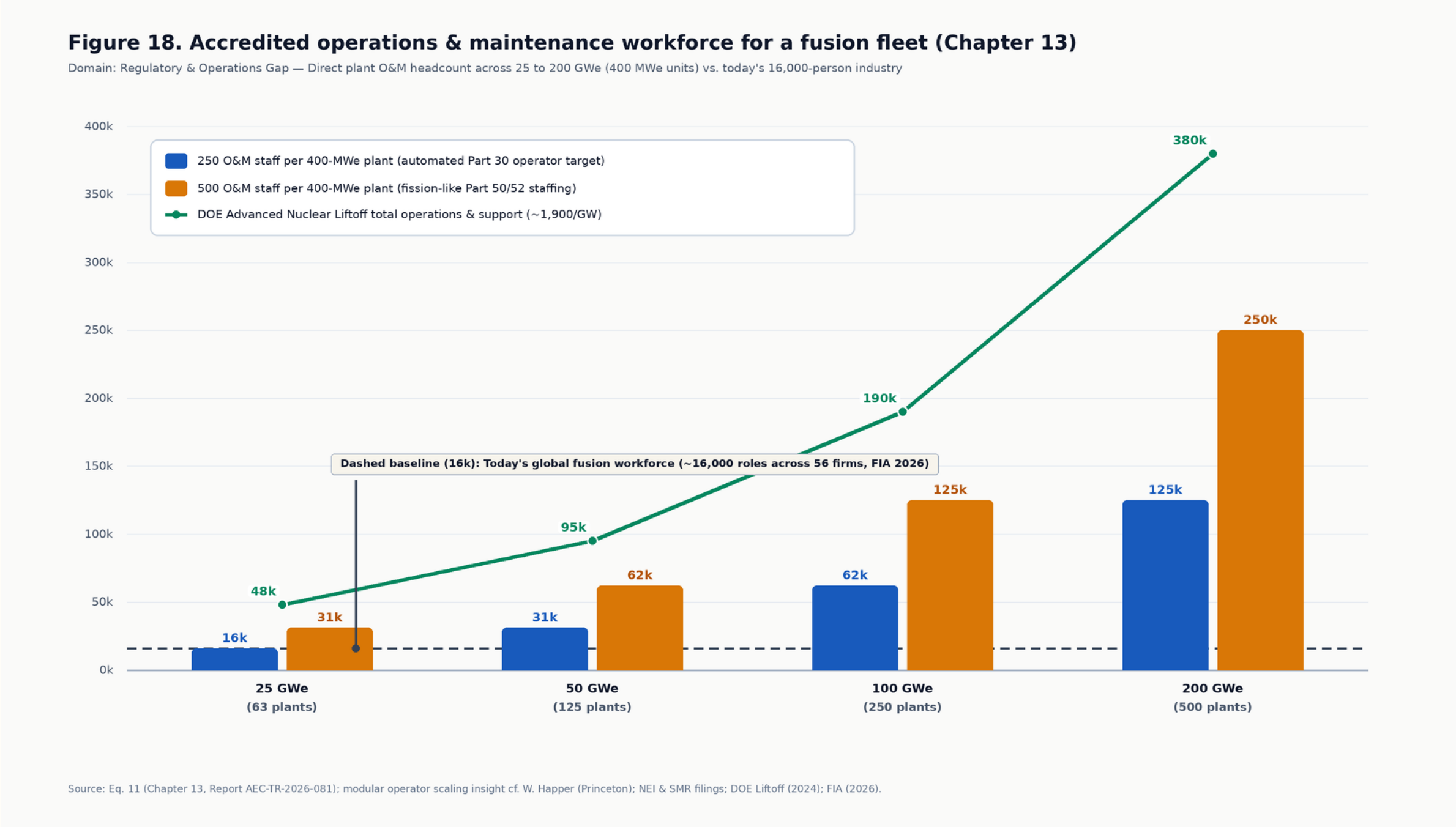

*Figure 18 – Accredited permanent operations and maintenance (O&M) workforce required across 25 to 200 GWe of commercial fusion capacity vs. today's 16,000-person industry (Chapter 13).*

## 13.2 Closing the Part 30 Credential Vacuum via Community Colleges and Adaptive AI Simulators

Modular volume (250 plants rather than 25 monoliths) multiplies operating crews directly with plant count. Most of those 62,500–190,000 roles are high-wage community-college and apprenticeship careers (tritium-loop technicians, cryogenic and high-vacuum mechanics, pulsed-power and laser-bay specialists, radiation-protection officers, and control-room operators) in industrial host towns rather than PhDs. Two regulatory-readiness mechanisms close this gap ahead of Plant One:

1. **Accredited Part 30 / Section 156 Operator Credentials:** because 10 CFR Part 30 (US) and Energy Act 2023 s.156 (UK) exempt fusion from 10 CFR Part 55 fission reactor-operator licensing, regulators, insurers, and industry standards bodies must codify a portable Fusion Plant Operator and Tritium Technician Standard now. Project-finance debt trustees (Chapter 14) and nuclear casualty insurers will not sign commercial-operation certificates without accredited crews.
2. **Community Apprenticeships + Adaptive AI Simulation:** scaling Oxfordshire Advanced Skills (OAS) at UKAEA Culham, German *Meister/Techniker* vocational tracks, French INSTN/CEA operator schools, and Japanese technical colleges alongside U.S. community-college tracks near announced plant sites (Virginia, Washington, Wisconsin, California, Tennessee), paired with AI-driven adaptive group simulation coupled to plant digital twins (Chapter 9), qualifies operators on off-normal quench, tritium, and 10 Hz beam scenarios *before physical plant construction finishes*.

Waiting until steel construction finishes to train control-room and tritium operators adds a 10.0-year Track D commissioning path. Coupling adaptive AI group simulators directly to Chapter 9 plant digital twins qualifies crews on quench, tritium, and 10 Hz beam transients in parallel with construction. Meanwhile, codifying portable Part 30 and s.156 credentials alongside UKAEA OAS, allied vocational academies, and U.S.

community-college pipelines ahead of Plant One secures casualty-insurer and project-debt trustee sign-off for >85% plant availability. That parallel readiness accelerates commissioning of the first 10 commercial plants ($50B+ backlog) by +5.0 years into 2029–2033 (Equation 15). With statutory Part 30 licensing, Class Beta allied test-beds (Ch. 12), and accredited plant crews (Ch. 13) clearing the regulatory runway, Chapter 14 turns to the final gap domain: Tranches and Treasury.

# Chapter 14. Lists Versus Ledgers: Public Test-Bed Appropriations and Structured Fusion Credit

> *Expert roadmaps rank targets, 14 MeV walls, and tritium loops first, while public appropriations chase headline drivers and pure venture equity starves multi-billion-dollar hardware. Lists fund hope; ledgers – uniting public test-bed appropriations with structured credit – build power plants.*

## 14.1 The Public Funding Gap Between Expert Lists and Obligated Ledgers (Figure 19 & Table 8 in Appendix D)

Statutory licensing succeeded (Chapter 12). Public R&D appropriations left a stark ledger gap (Figure 19, Table 8). DOE's 2023 IFE Basic Research Needs report, FESAC's 2020 Long-Range Plan, NASEM (2021), and GAO (GAO-23-105813, March 2023) all ranked 10 Hz target factories (Ch. 8), a volumetric 14.1 MeV Fusion Prototypic Neutron Source (FPNS, Ch. 6), and closed tritium breeding loops (Ch. 4–5) at the top of the critical path. Between 2023 and 2026, U.S. obligations totaled $46M in initial DOE Milestone awards across eight firms (May 2023), $42M across three IFE-STAR hubs (CSU, Rochester, and LLNL/SLAC/Stanford), ~$100M across ARPA-E cohorts, and $105M in February 2025 FIRE/TINEX awards. Yet those appropriations left 94% of target manufactuing unfunded, built zero U.S. volumetric 14 MeV source, and left secure private access to national-lab radiation-hydrodynamics codes (BRN Cross-Cutting Priority 6) unresolved. Meanwhile, allied governments mobilized targeted public-private ledgers: Britain concentrated >£616M into STEP at West Burton alongside Culham's H3AT and £200M LIBRTI tritium test-beds. Germany launched its €1 billion BMBF *Fusion 2040* federal program and SPRIND deep-tech challenges backing laser-IFE and stellarator consortia. Spain and EUROfusion committed ~€700M to IFMIF-DONES in Granada. France backed CEA Cadarache/WEST and *France 2030* fusion ventures. Italy's ENEA and Eni financed the Divertor Tokamak Test (DTT) facility at Frascati. In parallel, Japan expanded MEXT/QST appropriations under its national *Fusion Energy Innovation Strategy* alongside the U.S.–Japan MORE Partnership (Table 8 in Appendix D). Lists do not build test-beds. Appropriated ledgers do.

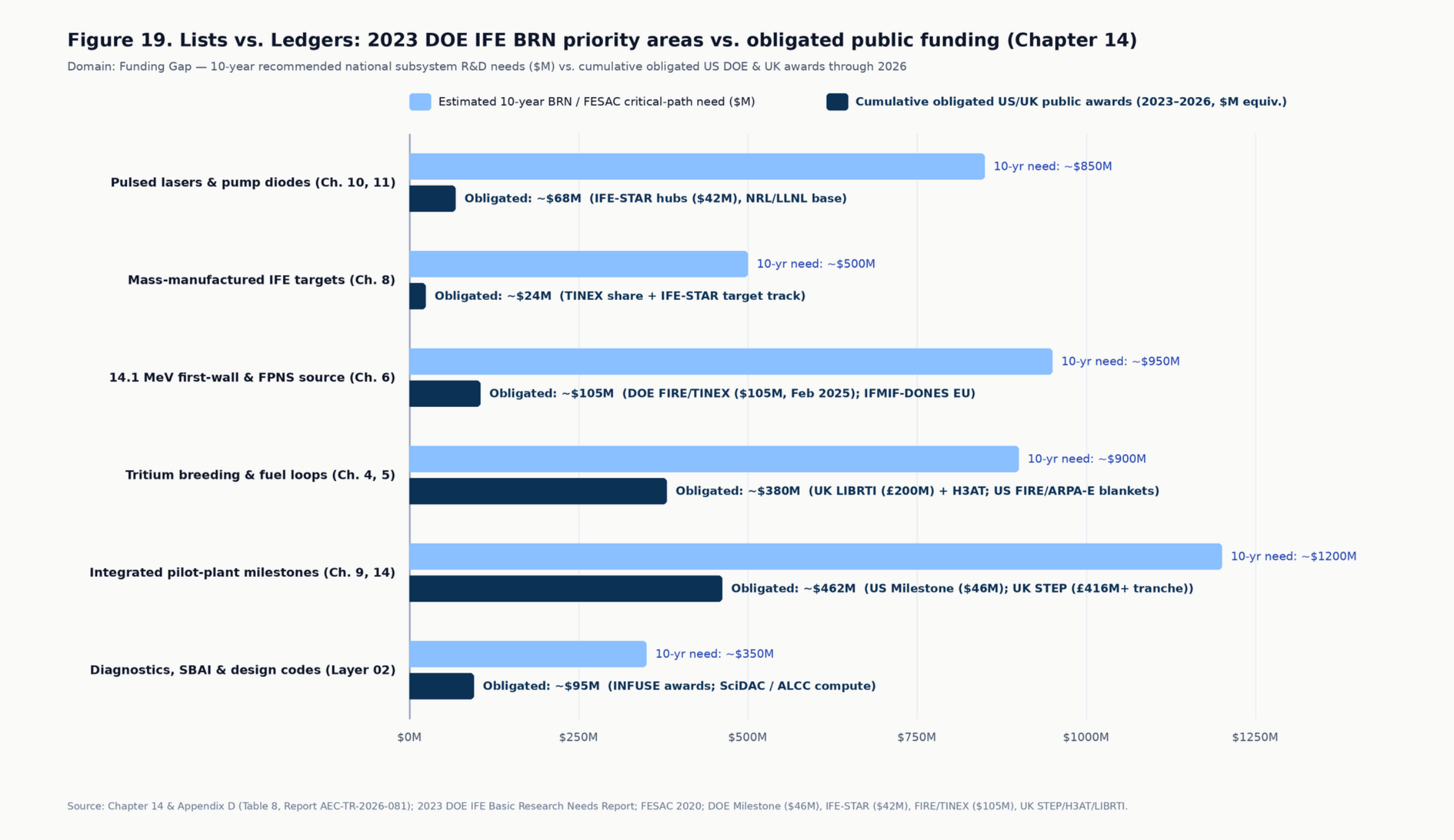

*Figure 19 – Lists vs. Ledgers: 2023 DOE IFE BRN & FESAC 10-year critical-path infrastructure needs vs. actual obligated US and UK/European/Japanese public funding through 2026 (Chapter 14; see Table 8 in Appendix D).*

## 14.2 Structured Credit, Research-Backed Debt, and Lowering Cost of Capital

Pure venture equity cannot efficiently finance a $2.7B first-of-a-kind power plant. When equity investors demand 20%–30% annual hurdle rates and realized cash DPI across both private startups and public fusion SPACs stands at ~0.0x today (Figure 3), financing multi-billion-dollar energy and foundry hardware exclusively with dilutive venture equity creates a structural capital stall. Every 18 to 24 months, procurement halts while management raises the next equity bridge.

Two complementary credit mechanisms replace that equity bottleneck across both private developers and publicly listed fusion enterprises:

1. **Sovereign Equipment Loans, Clean-Electricity Tax Equity, and Off-Take Credit:** existing federal and allied statutory facilities – DOE Loan Programs Office Title 17 Clean Energy Financing (Sections 1703 and 1706 Energy Infrastructure Reinvestment for brownfield coal-plant repowering), DoD Office of Strategic Capital (OSC) supply-chain and equipment loans, SBA/DoD SBIC Critical Technologies (SBICCT) debentures, 30%–50% Section 45Y/48E clean-electricity tax credits, and allied European Investment Bank (EIB), UK National Wealth Fund, German KfW, French Bpifrance, and Japanese JBIC/GX (Green Transformation) industrial credit lines – finance up to 50%–80% of qualifying diode foundries, medical-isotope facilities, critical-materials lines, and first commercial plants once early customer off-take (Chapters 2–3) and conservation-law enginnering gates (Chapter 1) are met.
2. **Diversified Debt-Tranched Portfolios & WACC Compression:** complementing sovereign credit, MIT researchers Dennis Whyte and Andrew Lo analyzed portfolio securitization and research-backed debt obligations for fusion, showing that pooling statistically independent fusion pathways and cash-generating enabling suppliers inside a diversified vehicle allows senior and mezzanine debt tranches to be serviced by near-term supplier revenues and milestone contracts. Lowering weighted-average cost of capital (WACC) from 18%–25% pure venture equity into 5%–8% structured debt nearly doubles lifetime plant economic gain ($Q_{econ} > 1$, Equation 16; Alhamdan et al., 2023; Lo & Whyte, 2024; Whyte, Lo et al., 2026).

Financing $2.7B hardware programs via fragmented venture equity bridges traps Track D in a 10.0-year valley. Pairing conservation-gated Milestone covenants and shared FPNS, TINEX, LIBRTI, and IFMIF-DONES public test-bed ledgers with DOE Title 17 loans, DoD OSC and allied KfW/Bpifrance/JBIC equipment credit, 30%–50% Section 45Y/48E tax equity, and diversified research-backed debt tranches at 5%–8% WACC eliminates recurring 9-to-15-month equity fundraising halts. That capital structure multiplies every $1 of equity by $1.50–$3.00+ in credit, doubles lifetime $Q_{econ}$, and accelerates first-plant financial close by +5.0 years into 2027–2031 across private and public developers alike (Equation 15). With all fourteen trust, technical, regulatory, and funding gaps mapped and priced, Chapter 15 brings the integrated ledger together.

# Chapter 15. Conclusion: Closing the Gaps and Pulling the Future Forward

> *A single ignition shot is a photograph. A commercial power plant is a motion picture run at ten frames per second for thirty years. The physics proof is in hand; the fourteen gaps between laboratory ignition and global scale have been priced; the advantage belongs to those who close the ledger first.*

## 15.1 Closing the Four Ts: Where Fusion Breaks, How Fast It Accelerates, and Who Benefits

Commercial fusion stands in December 2026 at a rare historical hinge. On one side sits an irreversible physical and institutional existence proof. Eleven igniting shots at Lawrence Livermore climbed to 8.6 MJ ($Q_{sci} = 4.13$), joined by 20-Tesla high-temperature superconducting magnets and long-pulse tokamak/stellarator operations across the U.S., U.K., France (CEA WEST), Germany (Wendelstein 7-X), Japan (JT-60SA), and South Korea (KSTAR). Private capital reached $14.24 billion across 56 companies alongside public-market fusion listings (General Fusion, NASDAQ: GFUZ; TAE Technologies' announced merger with NASDAQ: DJT). Meanwhile, Washington (10 CFR Part 30), Westminster (Energy Act 2023 s.156), Tokyo, and Berlin enacted risk-informed non-fission licensing. The physics proof is in hand. On the other side sits the sobering market baseline documented in Figures 1 through 3. Commercial fusion holds 0.0% of the $10 trillion annual global energy market, 0 MWh of grid electricity, ~0.0x realized cash distributions (DPI) to investors to date, and ~$25 billion in private enterprise value (0.25% of annual global energy spend). Meanwhile, the FIA commercialization survey distribution centered around 2032–2033 began slipping rightward between 2025 and 2026 wherever developers collided with unclosed materials, supply-chain, workforce, and capital bottlenecks.

Where fusion still breaks is neither mysterious nor unbounded. Following from the 2024 workshop co-organized by AE Blue Capital at Stanford University and SLAC National Accelerator Laboratory, the resulting 2025 whitepaper (Levy et al., 2025), and the 2025 *Three Lions* conference co-organized at The Royal Society in London, the fourteen gaps across the Four Ts form a closed, actionable industrial ledger:

1. **Trust (Chapters 1–3):** Enforcing the Four-Category conservation-law and economic-gain filter (Categories I–IV: $\eta_d G \geq 10$, $TBR \geq 1.05$, $Q_{econ} > 1$) eliminates Category I write-offs in an afternoon (Ch. 1). Sub-breakeven 14.1 MeV medical-isotope production ($^{99}Mo$, $^{177}Lu$, $^{67}Cu$, $^{225}Ac$, Ch. 2) and dual-use aerospace, defense, and semiconductor contracts (Ch. 3) deliver audited commercial revenue starting in 2027.
2. **Technical (Chapters 4–11):** Inside the chamber and factory supply chain, $>10^3\times$ permeation barriers and metal-foil recycling hold mobilizable wall tritium below 500 g (Ch. 4). Liquid PbLi, FLiBe, and lithium blankets breed fuel faster than 5.5%/yr radioactive decay ($TBR \geq 1.06–1.08$, Ch. 5). Innovative neutron-thermal systems, flowing liquid walls, additive UHTCs, and 5-year modular cassettes survive ~16 dpa/yr and ~180 appm He/yr at >85% plant availability (Ch. 6). Reconstituted continuous-pour Nd:glass, domestic and allied $^6Li$/Be/W, and microgravity detector crystals secure the bill of materials (Ch. 7). Continuous microfluidic factories and 50 kHz-heritage optical tracking fire <$0.35 cryogenic targets at 10 Hz (Ch. 8). Physics-constrained Science-Based AI cuts hardware iteration cycles 50%–66% onto a 15%–20% modular factory learning curve while brownfield steam repowering saves 30%–40% of civil capex (Ch. 9). DPSSL, 193 nm ArF, pulsed MIF, and 20 T HTS drivers clear $\eta_d G \geq 10$ (Ch. 10), while automated 200 mm GaAs foundries and long-storage optics drive semicondutor pump diodes from $0.40/W to $0.01/W (Ch. 11).

3. **Terms and Treaties – Regulatory Gaps (Chapters 12–13):** Harmonized domestic 10 CFR Part 30/110 and UK s.156 statutes pair with a Three-Class (Class Gamma, Class Beta, Class Alpha) rulebook: fencing weapons-adjacent secrets in Class Gamma, opening a 90-day pre-cleared allied test-bed lane and Cleared Global Workbench across North America, Britain, France, Germany, Spain, and Japan in Class Beta, and sustaining Class Alpha basic plasma and collider science diplomacy (Ch. 12). In parallel, 62,500 to 190,000 accredited plant operators and tritium technicians are trained via UKAEA OAS, allied vocational academies, community colleges, and adaptive AI simulators (Ch. 13; cf. Happer, 2026).
4. **Tranches and Treasury – Funding Gaps (Chapter 14):** Appropriated public test-bed ledgers (FPNS, TINEX, LIBRTI, IFMIF-DONES, BMBF *Fusion 2040*, UNITY-2) unite with DOE Title 17, DoD OSC, SBICCT, allied sovereign credit, clean-electricity tax equity, and diversified research-backed debt tranches compressing WACC from >20% venture equity to 5%–8% structured credit.

Closing these fourteen gaps in parallel compresses the longest binding path from 13.5 to 7.0 years. Chapters 1–14 deliver +77.0 cumulative subsystem-years of acceleration (+30.0 years of hardware loop compression, +26.5 years of test-bed, supply, and licensing queue elimination, and +20.5 years of equity-bridge de-serialization; Table 6 in Appendix D). Under $T_{COD} = t_0 + \max_p \sum_{i \in p} \tau_i$ (Equation 15), that parallel closure accelerates commercial power-plant delivery by up to +6.5 years (2034–2040 → 2028–2033) and commercial supplier revenue into 2027. The advantage belongs to those who close the ledger first. For private and public-market investors (including shareholders of publicly listed fusion vehicles NASDAQ: GFUZ and TAE/DJT alongside venture and credit allocators), accelerating cash flows by +6.0 to +6.5 years multiplies present value by $(1 + r)^6 = 2.31\times–2.99\times$, lifts Stage 1 pre-grid annualized IRR from 17.9% to 33.4%/yr, and pulls 1.0x cash payback from ~2037 into 2030–2031. It also lifts the probability of capturing an $84B–$100B/yr ($450B–$600B EV) 1% energy beachhead to 70%–80% on the road toward $3.5T–$4.5T at 10% share. For proponents of climate stabilization and industrial renewal, accelerating clean 24/7 baseload electricity, coal-plant steam repowering, and >500 K industrial process heat by up to a decade removes cumulative gigatons of carbon emissions while anchoring high-wage manufacturing and operating jobs in industrial communities.

## 15.2 Strategic Portfolio Construction and Cross-Sector Energy Hedging (Figure 20 & Table 9 in Appendix D)

Chapters 1 through 14 carry a direct structural implication for institutional capital allocators. Return to the first-principles premise established in the Introduction and *The Prize – and the Competitors for It*: every incumbent energy technology (coal, oil, natural gas, wind, solar, hydro, conventional geothermal, and uranium fission) encounters a hard physical, thermodynamic, geographical, or environmental ceiling well below 100% of global energy demand. By contrast, in terms of first-principles physics, nothing prevents fusion from capturing up to 100% of the $10 trillion annual global energy market. No incumbent fuel can match that ceiling. Any institutional portfolio concentrated in legacy hydrocarbons, intermittent renewables, or conventional power infrastructure therefore carries an unhedged long-term substitution exposure once commercial fusion crosses the 1% ($84B–$100B/yr) and 10% ($840B–$1.0T/yr) adoption thresholds.

Informed allocators can therefore construct portfolios that maximize profit while hedging legacy energy exposure. Investment funds and strategic institutions that understand these fourteen gaps and mitigations across the Four Ts can simultaneously maximize asymmetric profit, hedge pathway and schedule risk within fusion, and protect legacy energy investments across other sectors (Figure 20 and Table 9 in Appendix D):

1. **Conservation-Law Triage at Entry (Trust Hedge – Chapter 1):** Applying the Four-Category filter (Equations 1–16) eliminates Category I thermodynamic and fuel-ledger write-offs before capital is committed, concentrating exposure strictly in physically valid Category II, III, and IV assets.
2. **Multi-Pathway Core Diversification (Physics Hedge – Chapter 10):** Rather than wagering a fund on a single plasma geometry, pairing orthogonal confinment and driver pathways (laser indirect and direct drive, pulsed magnetic/inductive MIF, high-field HTS tokamaks and stellarators, and staged advanced fuels) ensures the portfolio captures the 10x–142x Enhanced Milestone Model step-ups whichever architecture reaches net plant power first.
3. **Horizontal Enabling-Layer Ownership (Picks-and-Shovels Hedge – Chapters 4–11 & 13):** Owning the shared industrial bottlenecks (14.1 MeV neutron-thermal, liquid, and modular walls, tritium breeding and extraction skids, <$0.35 10 Hz target factories, $0.01/W GaAs diode foundries, microgravity detector crystals, and Science-Based AI simulation and operator-training platforms) sells critical hardware and software across *every* fusion developer and public SPAC vehicle simultaneously.
4. **2027+ Non-Grid Commercial Revenue Bridges (Schedule & Duration Hedge – Chapters 2–3):** Backing sub-breakeven Part 30 medical-isotope sources ($^{99}Mo$, $^{177}Lu$, $^{67}Cu$, $^{225}Ac$) and dual-use aerospace, defense, and semiconductor subsystems generates $5M–$100M/yr in audited cash flow starting in 2027, insulating the portfolio from utility grid interconnection delays.
5. **Cross-Sector Energy Protection & Structured Credit Leverage (Macro Energy Hedge – Chapters 9 & 14):** Pairing fusion heat islands with brownfield coal and gas steam-turbine repowering converts legacy fossil and utility generation sites from stranded-asset liabilities into 30%–40% lower-capex fusion power stations, while blending equity with 5%–8% WACC sovereign and research-backed credit (Chapter 14) doubles lifetime plant $Q_{econ}$. *(Specific portfolio holdings and fund-level implementation analyses for AE Blue Capital are sequestered in a separate AE Blue whitepaper and addendum prepared for Limited Partners and prospective Limited Partners.)*

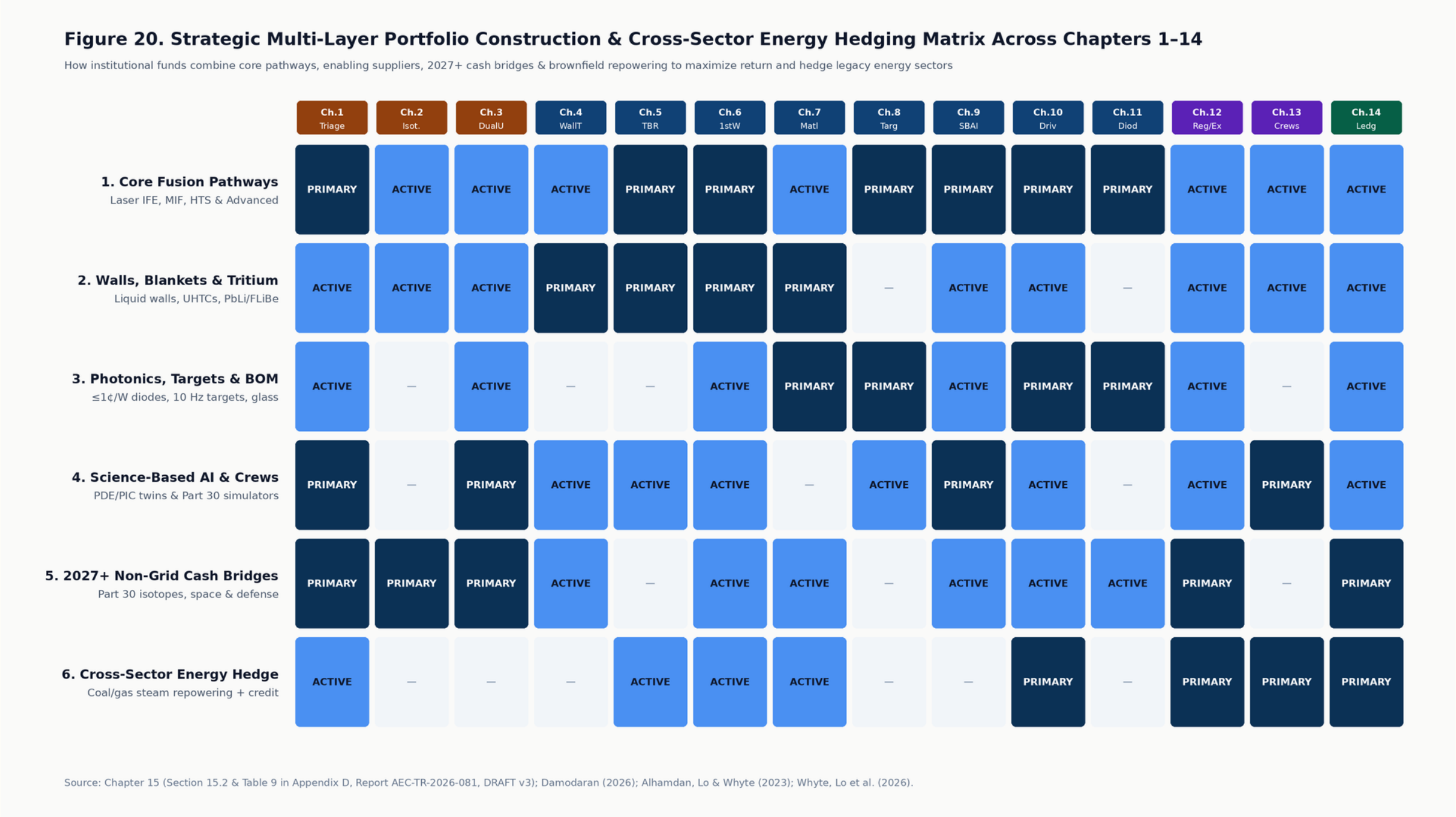

**Figure 20. Strategic Multi-Layer Portfolio Construction & Cross-Sector Energy Hedging Matrix Across Chapters 1–14**

How institutional funds combine core pathways, enabling suppliers, 2027+ cash bridges & brownfield repowering to maximize return and hedge legacy energy sectors

| | Ch.1<br>Triage | Ch.2<br>Isot. | Ch.3<br>DualU | Ch.4<br>WallT | Ch.5<br>TBR | Ch.6<br>1stW | Ch.7<br>Matl | Ch.8<br>Targ | Ch.9<br>SBAI | Ch.10<br>Driv | Ch.11<br>Diod | Ch.12<br>Reg/Ex | Ch.13<br>Crews | Ch.14<br>Ledg |
|---|---|---|---|---|---|---|---|---|---|---|---|---|---|---|
| **1. Core Fusion Pathways**<br>Laser IFE, MIF, HTS & Advanced | PRIMARY | ACTIVE | ACTIVE | ACTIVE | PRIMARY | PRIMARY | ACTIVE | PRIMARY | PRIMARY | PRIMARY | PRIMARY | ACTIVE | ACTIVE | ACTIVE |
| **2. Walls, Blankets & Tritium**<br>Liquid walls, UHTCs, PbLi/FLiBe | ACTIVE | ACTIVE | ACTIVE | PRIMARY | PRIMARY | PRIMARY | PRIMARY | — | ACTIVE | ACTIVE | — | ACTIVE | ACTIVE | ACTIVE |
| **3. Photonics, Targets & BOM**<br>≤1¢/W diodes, 10 Hz targets, glass | ACTIVE | — | ACTIVE | — | — | ACTIVE | PRIMARY | PRIMARY | ACTIVE | PRIMARY | PRIMARY | ACTIVE | — | ACTIVE |
| **4. Science-Based AI & Crews**<br>PDE/PIC twins & Part 30 simulators | PRIMARY | — | PRIMARY | ACTIVE | ACTIVE | ACTIVE | — | ACTIVE | PRIMARY | ACTIVE | — | ACTIVE | PRIMARY | ACTIVE |
| **5. 2027+ Non-Grid Cash Bridges**<br>Part 30 isotopes, space & defense | PRIMARY | PRIMARY | PRIMARY | ACTIVE | — | ACTIVE | ACTIVE | — | ACTIVE | ACTIVE | ACTIVE | PRIMARY | — | PRIMARY |
| **6. Cross-Sector Energy Hedge**<br>Coal/gas steam repowering + credit | ACTIVE | — | — | — | ACTIVE | ACTIVE | ACTIVE | — | — | PRIMARY | — | PRIMARY | PRIMARY | PRIMARY |

Source: Chapter 15 (Section 15.2 & Table 9 in Appendix D, Report AEC-TR-2026-081, DRAFT v3); Damodaran (2026); Alhamdan, Lo & Whyte (2023); Whyte, Lo et al. (2026).

*Figure 20 – Strategic portfolio construction across the Four-Layer Fusion Platform and Chapters 1–14: combining core pathway diversification, horizontal enabling suppliers, 2027+ non-grid revenue bridges, and brownfield repowering to maximize return, hedge technical/schedule risk, and protect energy investments across legacy sectors (see Table 9 in Appendix D).*

## 15.3 Immediate Action Ledger Across All Four Reader Cohorts (Table 2)

**Table 2. Conclusion Execution Matrix Across All Four Reader Cohorts.**

| Reader Cohort | Strategic Prize | Priority Gap Domains & Tools | Immediate High-Leverage Action (2027–2029) |
|---|---|---|---|
| **1. Private Allocators, Public-Market Investors & Sovereign Funds** | Accelerate cash payback +6.5 yrs; capture 10x–142x EMM step-ups & hedge legacy energy portfolios with zero Cat. I losses | Trust & Tranches/Treasury (Figs. 1–5, 20, Ch. 1, 14, 15.2, Appendices B & D) | Gate every allocation with **Category I–IV + $Q_{econ}$ triage**; build multi-layer **core + supplier + structured debt portfolios** across private & public (GFUZ, TAE/DJT) cohorts |
| **2. Hyperscalers, Electric Utilities & Industrial Off-Takers** | Lock 24/7 AI data-center power (1,000+ TWh), >500 K process heat & 30%–40% coal/gas steam repowering savings | Technical (Ch. 4–11, Table 6 in Appendix D, Fig. 9) | Sign multi-year forward off-take to unlock supplier tooling in **diodes (Ch. 11), tritium loops (Ch. 4–5), and 14 MeV walls (Ch. 6)**; reserve brownfield steam sites |
| **3. Policymakers, Regulators & Defense Principals** | Reverse energy productivity drag; secure domestic & allied $^6Li$/W/glass supply; lead global fusion licensing & safety standards | Terms & Treaties + Tranches & Treasury (Ch. 7, 12, 13, 14, Table 8 in Appendix D) | Finalize 10 CFR Part 30 & Part 110; fund FPNS + conservation-gated Milestone ledgers; enact **Class Alpha / Beta / Gamma** Cleared Global Workbench & science diplomacy |
| **4. Scientists, Engineers, Founders & Collegiate Leaders** | Build enduring suppliers in the enabling fusion platform; cut R&D iteration time 50%–66% via SBAI | Trust & Technical (Ch. 2–11, 13, Appendix A) | Target **2027 Phase 1 non-grid revenue** (isotopes, ceramics, crystals, diodes, SBAI, space); stand up community-college & adaptive-simulator Part 30 crew tracks |

## 15.4 Beyond Commercialization

Resolving these fourteen gaps pulls commercial fusion power plants into the late 2020s and early 2030s. First commercial supplier revenues arrive in 2027. Yet crossing the threshold of commercial viability is the beginning of fusion's civilizational arc, not its end. Around 1980, computing pioneers framed an audacious mission: *“a computer on every desk and in every home.”* At the time, computers were room-sized institutional machines. Over the ensuing decades, ubiquitous computing transformed science, industry, and daily life in ways that required entirely new frameworks of institutional governance and strategic foresight. Commercial fusion's long-term trajectory carries an analogous physical horizon: *a star in every community, every factory, and eventually every home*.

Several major questions lie beyond initial grid commercialization. These include the municipal transformation of industrial regions and retiring coal towns into fusion-powered communities, the evolution of international science diplomacy and strategic competition across Class Alpha, Class Beta, and Class Gamma regimes, and the long-horizon governance and security stewardship of ubiquitous high-energy-density systems. Because each constitutes a major body of future work in its own right, these topics will be detailed in forthcoming AE Blue Capital reports in 2027, the companion report *Star Cities: Fusion-Powered Communities* (Report AEC-TR-2026-082), and the forthcoming book *The Power of Fusion* (Kept Light Press). Physics no longer holds fusion back from the world's $10 trillion energy ledger. The trust filters, walls, simulations, materials, test-beds, regulatory frameworks, accredited crews, and structured credit facilities set out in these fifteen chapters are specific enough to assign, finance, and build today.

# Appendix A. Governing Equations and Conserved Quantities

All symbols are defined where introduced; physical constants follow CODATA and ENDF/B-VIII.0 nuclear evaluations.

(1) **Lawson & Inertial Ignition Condition.** For D-T magnetic plasmas at $T_i \approx 10–20$ keV, ignition requires triple product $n T \tau_E \geq 3 \times 10^{21}$ keV s $m^{-3}$ (Wurzel & Hsu, 2022). In inertial fusion, hot-spot ignition requires areal density $\rho R \geq 0.3$ g $cm^{-2}$, with compressed capsule fractional burn-up $f_b \approx \rho R / (\rho R + H_B)$ where $H_B \approx 6–7$ g $cm^{-2}$ ($f_b \approx 0.25–0.35$ at $\rho R \approx 3$ g $cm^{-2}$).

(2) **Net Electricity & Wall-Plug Gain.** With driver wall-plug efficiency $\eta_d$, target/plasma gain G, blanket energy multiplication $M \approx 1.1$, and thermal conversion efficiency $\eta_{th} \approx 0.40$, gross recirculating electric fraction is $f_{rec} = 1 / (\eta_d G \eta_{th} M)$ and engineering gain is $Q_{eng} = \eta_d G \eta_{th} M = 1 / f_{rec}$. Holding $f_{rec} \leq 0.25$ ($Q_{eng} \geq 4$) requires $\eta_d G \geq 9–10$ (DOE, 2023).

(3) **Tritium Consumption & Circulation Mass Balance.** Each $D + T \rightarrow {}^4He$ (3.5 MeV) + n (14.1 MeV) reaction releases $E_{DT} = 17.6$ MeV $= 2.82 \times 10^{-12}$ J and consumes one triton ($5.01 \times 10^{-27}$ kg). One $GW_{th}$-year ($3.156 \times 10^{16}$ J) requires $1.12 \times 10^{28}$ fusions = 55.6 kg of tritium burned, circulating $55.6 / f_b$ kg/yr through exhaust and fueling loops (~5,560 kg/yr at $f_b = 0.01$; ~185 kg/yr at $f_b = 0.30$).

(4) **Radioactive Tritium Decay.** $N(t) = N_0 \times 2^{-t / 12.32\ yr}$ ($\lambda = 5.47\%$/yr decay to ${}^3He$; Kovari et al., 2018). Global usable civilian stock (<20 kg post-ITER) halves every 12.32 years.

(5) **Required Tritium Breeding Ratio (TBR).** Self-sufficient fleet expansion with doubling time $t_d$ requires $TBR_{req} = 1 + (decay + losses)/burn + I_{startup} / (burn \times t_d) \approx 1.05–1.15$ (Abdou et al., 2021).

(6) **14.1 MeV Neutron Wall Damage & Helium Embrittlement.** In RAFM steels (Eurofer97, F82H), 1 MW-yr $m^{-2}$ of 14.1 MeV fluence produces ~10–11 dpa and ~100–130 appm He (10× fission He/dpa; Zinkle & Snead, 2014; Gilbert et al., 2017): 2 MW $m^{-2}$ at 80% availability inflicts ~16–18 dpa/yr.

(7) **Inertial Target Unit-Cost Ceiling.** Net electric energy per shot is $E_e = \eta_{th} M G E_d - E_d / \eta_d$. At $E_d = 2$ MJ, $G = 100$, $\eta_d = 0.10$, $\eta_{th} = 0.40$, $M = 1.1$, $E_e = 68$ MJ = 18.9 kWh (~$1.13/shot at $60/MWh). Capping consumable fuel targets at 25%–30% of revenue bounds target cost to ≤ $0.25–$0.35/shot across $2.5 \times 10^8$ shots/yr at 10 Hz, 80% availability.

(8) **Manufacturing Learning Curve.** Unit capex after $N = 2^k$ cumulative units is $C(k) = C_0 (1 - LR)^k$. Across $k = 5$ doublings, $LR = 5\%$ (Tang et al., 2026 megaproject baseline) leaves $C = 0.77\ C_0$, whereas $LR = 20\%$ (modular factory learning) yields $C = 0.33\ C_0$.

(9) **Proton-Boron (p-$^{11}B$) Radiation Balance.** $p + {}^{11}B \rightarrow 3\alpha + 8.7$ MeV peaks near ~600 keV; high-Z bremsstrahlung loss $P_{brem} \propto Z_{eff}^2 n_e^2 T_e^{1/2}$ exceeds fusion reactivity in thermal Maxwellian equilibrium (Rider, 1997; Putvinski et al., 2019), requiring non-equilibrium $T_i > T_e$ or non-thermal avalanche drive.

(10) **Muon-Catalyzed Fusion (μCF) Cycling Bound.** Cumulative fusions per $\mu^-$ are bounded by alpha-sticking probability $\omega_s \approx 0.5\%$: $X_c < 1 / \omega_s \approx 150–200$ (~2.6–3.5 GeV thermal energy), requiring $X_c E_{DT} \eta_{th} > E_\mu$ via lower $E_\mu$ (<1.5 GeV/$\mu^-$) or high-density reactivation lowering $\omega_s$.

(11) **Fleet Workforce Scaling.** Operating headcount $W_{ops} = s_{ops} \times (P_{fleet} / P_{plant})$ yields 62,500–125,000 site O&M workers (~190,000 total industry workers at 1,875/GWe; DOE, 2024; cf. Happer, 2026) for $P_{fleet}$ = 100 GWe (250 × 400 MWe plants, $s_{ops}$ = 250–500), plus 190,000–310,000 peak construction workers.

(12) **Medical Radioisotope Saturation Activity.** $A(t) = N_t\, \sigma\, \varphi\, (1 - 2^{-t / T_{1/2}})$ approaching $A_{sat} = N_t\, \sigma\, \varphi$ ($^{100}Mo(n,2n)^{99}Mo$ $\sigma \approx 1.4$ b at 14.1 MeV; $^{176}Yb(n,\gamma)^{177}Lu$ $\sigma_{th} \approx 2.85$ b), yielding commercial curie batches at $10^{13}$–$10^{15}$ n $cm^{-2}$ $s^{-1}$ ($Q_{sci} < 1$).

(13) **Semiconductor Laser Pump Diode Capital Cost.** $C_d = c_d\, P_d = c_d\, E_L / (\eta_{oo}\, \tau_s)$. For $E_L$ = 2 MJ, $\eta_{oo}$ = 0.20, $\tau_s$ = 1 ms ($P_d$ = 10 GW), $C_d$ = $4.0B at $0.40/W, $1.0B at $0.10/W, and $100M at $0.01/W (DOE, 2023).

(14) **Enhanced Milestone Model (EMM) Equity Compounding.** $V(t_J) = V_0 \prod_{k=1}^{J} M_k$, $MOIC(t_J) = \prod_{k=1}^{J} M_k (1 - d_k)$, and $IRR(t_J) = [MOIC(t_J)]^{1/t_J} - 1$ across verified bottleneck-retirement milestones (10x → 40x → 142x pre-grid staircase).

(15) **Three-Term Subsystem & Parallel Critical-Path Schedule Acceleration.** Each chapter's status-quo readiness duration decomposes as $\tau_{i,0} = N_{i,0}\, \delta t_{i,0} + \Delta t_{i,queue} + \Delta t_{i,cap}$ and accelerates by $\Delta t_i = \tau_{i,0} - \tau_{i,accel} = +(\Delta t_{loop,i} + \Delta t_{queue,i} + \Delta t_{cap,i})$, where $\Delta t_{loop,i} = N_{i,0}\, \delta t_{i,0} - N_{i,AI}\, \delta t_{i,plat}$ captures 50%–66% SBAI cycle reduction plus 15%–20% modular learning (+30.0 subsystem-yrs across Ch. 1–14), $\Delta t_{queue,i}$ captures Part 30/s.156, Class Beta allied test-bed, and warm-foundry queue elimination (+26.5 subsystem-yrs), and $\Delta t_{cap,i}$ captures 2027+ non-grid cash flow and structured-credit de-serialization (+20.5 subsystem-yrs). Across the parallel network, $T_{COD} = t_0 + \max_p \sum_{i \in p} \tau_i$ maps $\sum \Delta t_i = +77.0$ subsystem-years into $\Delta T_{COD} = 13.5 - 7.0 = +6.5$ years net acceleration on commercial power plants (+6.0 years acceleration to 2027 supplier revenue), multiplying present value by $PV_{accel} / PV_{base} = (1 + r)^{\Delta T}$ = 2.31×–2.99× at $r$ = 15%–20%, $\Delta T$ = +6.0 years (Table 6 in Appendix D, Figures 2, 3 & 9).

(16) **Lifetime Economic Gain ($Q_{econ}$).** $Q_{econ} = [\sum_{t=1}^{L} CF_{in}(t) / (1 + r)^t] / [C_{overnight} + \sum_{t=1}^{L} C_{O\&M,wall,fuel}(t) / (1 + r)^t] > 1$ (Whyte, Lo et al., 2026), where discount rate $r$ (WACC) is lowered via structured project credit and diversified research-backed debt tranches (Alhamdan et al., 2023) and $CF_{in}$ includes early non-grid isotope and dual-use supplier revenues plus net electrical output $(1 - f_{rec})\, P_{gross}$ gated by replaceable wall uptime (Eq. 6) and consumable target and diode economics (Eqs. 7, 13).

# Appendix B. One-Page Executive Briefing: Telling Risky From Impossible

> ***For Investment Committees, Public-Market Analysts, Utility Off-Takers, and Legislative Staff:***
>
> *Every frontier energy project carries engineering risk. Technical diligence exists to separate bounded engineering problems (which capital, simulation, and management retire) from violations of conservation laws or nuclear supply ledgers (which capital can never retire).*

## 1. Four Equations That Decide 95% of Commercial Fusion Proposals

**(1)** **Wall-Plug Gain Identity (Eq. 2, Ch. 10):** $Q_{eng} = \eta_d\, G\, \eta_{th}\, M$. With $\eta_{th} \approx 0.40$ and $M \approx 1.1$, holding recirculating power below 25% requires $\eta_d\, G \geq 9$–$10$. *Rule:* Never accept plasma Q or target G without driver wall-plug efficiency $\eta_d$ beside it (0.5% flashlamps require $G \approx 2,000$; 10% DPSSL/ArF lasers require $G \approx 100$; 30% pulsed liners require $G \approx 35$).

**(2)** **Tritium Self-Sufficiency Ledger (Eqs. 3–5, Ch. 4–5):** One 1 $GW_{th}$ D-T core burns 55.6 kg/yr of tritium against <20 kg of usable civilian stock decaying at 5.5%/yr. *Rule:* No D-T fleet can buy external fuel; every D-T plant pitch must specify a closed blanket ($TBR \geq 1.05$–$1.15$) and <500 g wall inventory (10 CFR Part 30).

**(3)** **Target, Wall & Diode Unit Economics (Eqs. 6, 7 & 13, Ch. 6, 8, 11):** A 10 Hz IFE plant fires $2.5 \times 10^8$ shots/yr (~$1.13 wholesale power/shot), inflicts ~16 dpa/yr at 2 $MW/m^2$, and requires 10 $GW_{peak}$ of pump diodes per 2 MJ UV laser (1 ms storage). *Rule:* Targets must cost <$0.35, wall systems must maintain >85% availability schedules, and diodes must reach ~$0.01/W (or use long-$\tau_s$ media / diode-free drivers).

**(4)** **Parallel Critical Path, Lifetime $Q_{econ}$ & Structured Debt WACC (Eqs. 15–16, Ch. 14):** Plant COD obeys $T_{COD} = t_0 + \max_p \sum \tau_i$ (so one unclosed gap stalls the whole plant, while parallel closure accelerates critical path from 13.5 → 7.0 yrs [+6.5 yrs], lifting NPV $(1 + r)^6 = 2.31\times$–$2.99\times$ and doubling $Q_{econ} > 1$ at 5%–8% credit WACC). *Rule:* Combine 2027+ revenue suppliers with sovereign and structured project credit rather than funding $2.7B plants on 100% dilutive equity.

## 2. The Four-Category Conservation Triage Filter (Chapter 1 & Table 7 in Appendix D)

- **CATEGORY I – IMPOSSIBLE (Reject as Stated):** equilibrium thermal p-$^{11}B$ net power ($P_{brem} > P_{fus}$); un-reactivated liquid D-T muon catalysis ($\omega_s \approx 0.5\%$) on conventional GeV beams; or multi-plant D-T fleets assuming purchased CANDU tritium.
- **CATEGORY II – UNPROVEN PHYSICS (Stage via Refutable Experimental Tranches):** sub-MJ direct-drive or fast-ignition $G > 100$ prior to $>10^{15}$ $W/cm^2$ LPI proof; >50 MA high-convergence liners; or non-thermal petawatt p-$^{11}B$ avalanche.
- **CATEGORY III – HARD ENGINEERING (Scale via Structured Credit & Supply Off-Take):** 14.1 MeV neutron-thermal and replaceable walls (>100 dpa), $0.01/W GaAs diode fabs, <$0.35 10 Hz cryo-target lines, and $TBR \geq 1.08$ PbLi/FLiBe loops.
- **CATEGORY IV – FUNDABLE NOW (2027+ Commercial Revenue Bridges):** Part 30 14.1 MeV medical-isotope and irradiation sources ($^{99}Mo$, $^{177}Lu$, $^{225}Ac$), REBCO coils, orbital detector crystals, SBAI digital twins and simulators, and dual-use space and defense hardware.

## 3. Four-Domain Capital & Sovereign Underwriting Checklist

- **Trust Gate (Ch. 1–3):** Does the proposition pass Category I–IV conservation triage and secure 2027+ medical or dual-use customers? | Technical Gate (Ch. 4–11): Are wall dpa, <500 g tritium, TBR, 10 Hz targets, SBAI learning, and $\eta_d\, G \geq 10$ closed across ≥2 pathways? | Regulatory Gate (Ch. 12–13): Does it fit 10 CFR Part 30 / UK s.156, Class Alpha/Beta/Gamma export rules, and Part 30 crew accreditation? | Funding Gate (Ch. 14): Does it qualify for Title 17 / OSC / SBICCT credit and structured debt tranches at $Q_{econ} > 1$?

# Appendix C. Works Cited and Primary References

# Appendix D. Reference Data Tables

This appendix compiles the seven reference data tables cross-referenced in the Introduction and Chapters 1, 14, and 15 (Tables 3–9).

**Table 3. Calibrated Scenario Matrix Across 0% (Private + Public SPAC Baseline), 1%, 10%, and 100% (Speculative) Global Energy Capture (Section I.4).** Sources: Damodaran (2026); FIA (2026a); NASDAQ: GFUZ & DJT/TAE public filings (2025–2026); AE Blue Capital EMM valuation ledger (Equations 14–16).

| Scenario Dimension & Valuation Metric | 0% Share Today (2026 Private + SPAC Baseline) | 1% Global Energy Capture (Commercial Beachhead) | 10% Global Energy Capture (Mainstream Pillar) | 100% Global Energy Capture (Speculative Ceiling) |
| --- | --- | --- | --- | --- |
| **Physical Energy & Annual Revenue** ($0.05/kWh wholesale → retail) | 0.0 Quads grid (~$0.2B/yr non-grid isotopes/testing) | **~6 Quads/yr** (~1,700 TWh / ~190 GWe-yr) **$84B – $100B / yr** | **~60 Quads/yr** (~16,800 TWh / ~1,900 GWe-yr) **$840B – $1.0T / yr** | **600+ Quads/yr** (~168,000+ TWh) **$8.4T – $10.0T+ / yr** |
| **Commercial Plant & Fleet Window** (Unaccelerated → Accelerated) | Active Today (56 priv. firms + GFUZ & TAE/DJT SPACs; NIF 8.6 MJ) | Pilot plants accelerated **up to +6.5 yrs (2028–33)**; 1% fleet by **2038–2043** (vs. 2048–55) | **2048 – 2055** via 15%–20% factory learning + steam repowering (vs. 2065–75) | **2075 – 2095+** multi-decade D-T → D-D / aneutronic asymptote (vs. 2100+ / never) |
| **Probability of Reaching Tier** | **85% – 95%** (for 2027+ Phase 1–2 non-grid revenue) | 35%–45% Base → **70% – 80% Accelerated** | 15%–25% Base → **45% – 55% Accelerated** | <2%–5% Base → **10% – 15% Speculative Tail** |
| **Total Fusion Sector Market Cap** (2.5x–5.5x EV/Sales) | **~$25B** priv. EV + GFUZ (~$0.37B) & TAE/DJT (~0.0x cash DPI) | **$450B – $600B** fundamental ($1.0T+ w/ order books) | **$3.5 Trillion – $4.5 Trillion** (matches oil supermajors) | **$25.0 Trillion – $40.0 Trillion** (replaces $15T fossil/utility EV) |
| **Top 3 Winners Equity Value** (~50% share) & **20% Investor Cut** | $4.0B–$6.0B+ each (20% cut: **$0.8B–$1.2B**) | **$75B–$120B each** (20% cut: **$15.0B–$24.0B**) | **$500B–$800B each** (20% cut: **$100B–$160B**) | **$3.5T–$6.5T each** (20% cut: **$700B–$1.30T**) |
| **Average Surviving Firm Equity** (N≈30–45) & **20% Investor Cut** | $0.45B avg across 56 cos; GFUZ ~$0.37B (20% cut: **$90M**) | **$15B–$20B** per survivor (20% cut: **$3.0B–$4.0B**) | **$100B–$130B** per survivor (20% cut: **$20B–$26B**) | **$550B–$850B** per survivor (20% cut: **$110B–$170B**) |

**Table 4. Cross-Walk From the 2024 Stanford–SLAC Workshop Report (Levy et al., 2025) and 2025 Royal Society *Three Lions* Conference to Chapters 1–14 (Section I.5).**

| 2024 Stanford–SLAC Report Section & 2025 Royal Society Three Lions Theme | Representative Institutional & Industrial Benchmarks | Four Ts Domain & Layer | Chapters in This Report | Governing Conservation / Valuation Metric |
|---|---|---|---|---|
| **1. Conservation Diligence, First Markets & Dual-Use Trust** | Levy et al. (2025, Sessions 4–5); SHINE Technologies Part 30 isotopes; defense & orbital primes | Trust | Layers 03 & 04 | **Ch. 1** (Cat. I–IV triage), **Ch. 2** (Isotopes) & **Ch. 3** (Defense/Space) |
| **2. Closed Tritium Fuel Cycle & First Walls Under Extremes** | Levy et al. (2025, Session 2); SLAC LCLS-II (1 MHz, <200 fs); UKAEA H3AT & £200M LIBRTI; CEA WEST; KIT TLK; UNITY-2 | Technical | Layers 01 & 03 | **Ch. 4** (Wall T <500 g), **Ch. 5** (TBR ≥ 1.05) & **Ch. 6** (14.1 MeV walls) |
| **3. Critical Minerals, Shuttered Lines & 10 Hz Targets** | Levy et al. (2025, Sessions 1 & 4); ASML/TRUMPF 50 kHz EUV tracking; Hoya/SCHOTT Nd:glass lines; DOE TINEX | Technical | Layers 01 & 03 | **Ch. 7** (Critical materials BOM) & **Ch. 8** (10 Hz penny targets) |
| **4. Science-Based AI, Sensing & Factory Learning** | Levy et al. (2025, Session 3); SLAC rad-hard ASICs & X-ray diagnostics; physics-constrained SBAI surrogates & patents | Technical | Layer 02 | **Ch. 9** (Simulation & learning) & cross-cutting **Ch. 4, 6, 8, 13** |
| **5. Energy Drivers, Coupling, Fuels & $0.01/W Diodes** | Levy et al. (2025, Session 1); NIF 3.15 → 8.6 MJ ignition; DPSSL & excimer lasers; pulsed MIF; 20 T HTS; W7-X & JT-60SA | Technical | Layers 01 & 03 | **Ch. 10** (Drivers, fuels & gain) & **Ch. 11** ($0.01/W GaAs diodes) |
| **6. Licensing Codes, Allied Sharing & Accredited Crews** | Levy et al. (2025, Session 5); US NRC 10 CFR Part 30/110; UK Energy Act 2023 s.156; Princeton crew scaling (W. Happer) | Terms & Treaties | Layer 04 | **Ch. 12** (Part 30, Class α/β/γ) & **Ch. 13** (250-plant crews) |
| **7. Public Test-Bed Ledgers & Structured Project Credit** | Royal Society Three Lions (2025); DOE Milestone & TINEX; BMBF Fusion 2040; MIT credit studies (Whyte & Lo) | Tranches & Treasury | Layer 04 | **Ch. 14** (Lists vs. ledgers & credit) & **Ch. 15** (Portfolio hedging) |

**Table 5. Five-Class Empirical Evidence Base Integrated Across This Report (Section I.5).**

| Evidence Source Class | Primary Records, Institutions & Discussions Integrated | Role in Verification Ledger |
| --- | --- | --- |
| **1. Core & Platform Engineering Benchmarks** | Subsystem engineering data, unit-cost arithmetic, and Phase 1–2 non-grid revenue benchmarks across laser IFE, pulsed MIF, high-field HTS, aneutronic, muon-catalyzed, crystal detector, and adaptive simulation suppliers (specific AE Blue Capital portfolio analyses are sequestered in a companion LP whitepaper/addendum) | Subsystem engineering, unit-cost arithmetic, and Phase 1–2 non-grid revenue benchmarks |
| **2. Private & Public Industry Peers (N = 56+)** | FIA 2026 Global & Supply-Chain datasets (N = 45 timeline survey); public SPAC filings for General Fusion (NASDAQ: GFUZ) & TAE Technologies / DJT; design records across CFS, Helion, Type One Energy, Longview Fusion Energy Systems, Pacific Fusion, Xcimer, Focused Energy, Proxima Fusion, Marvel Fusion, Renaissance Fusion, Kyoto Fusioneering, Helical Fusion, EX-Fusion, Zap, SHINE, ASML | Pathway-neutral parameter comparison, public/private ROI baselines, and supply-chain bottleneck rates |
| **3. National Laboratories (US, UK, Europe & Japan)** | SLAC (LCLS-II, MEC), LLNL (NIF ignition), NRL (Nike/Electra ArF), INL, PPPL, LLE, Sandia (Z), UKAEA Culham (H3AT, LIBRTI, STEP, OAS), CEA France (WEST Cadarache, LMJ Bordeaux), Max Planck IPP Greifswald (W7-X), KIT Karlsruhe (TLK), Fraunhofer ILT, QST Japan (JT-60SA), NIFS (LHD), Osaka ILE, IFMIF-DONES Spain, ENEA Frascati (DTT), KFE Korea (KSTAR) | Measured plasma gains, neutronics, tritium handling, and facility availability limits |
| **4. Research Universities & Convenings** | Stanford University (May 2024 workshop; Levy et al., 2025), The Royal Society London (Three Lions, 2025), Wolfson College & University of Oxford, Princeton University (W. Happer discussions, 2026), MIT PSFC & Sloan, UC Berkeley, Cambridge, TU Munich, École Polytechnique, Osaka University, University of Tokyo | Conservation-law audits, modular operator scaling, learning-rate econometrics (Tang et al., 2026), and project finance |
| **5. Regulators & Sovereign Capital Offices** | US DOE (IFE BRN, Milestone, TINEX, LPO Title 17), ARPA-E, US NRC (10 CFR Part 30 & Part 110, 91 FR 9473), GAO (GAO-23-105813), DoD OSC/SBICCT, US State Dept (22 CFR § 126.7 & § 120.54), UK DESNZ (Energy Act 2023 s.156), Germany BMBF (Fusion 2040), France France 2030, Japan Cabinet Office / MEXT | Statutory licensing boundaries, obligated vs. recommended budgets (Table 8), and export rules |

**Table 6. Master Chapter-by-Chapter Three-Term Schedule Acceleration (Equation 15: Loop + Queue + Capital) and Parallel Critical-Path Envelope (Up to +6.5 Years Net; Sections I.3 & I.5).**

| Chapter & Gap Title | Four Ts Domain | Baseline $\tau_0$ → Accel $\tau_{accel}$ ($\Delta t$) | 3-Term Math (Loop + Queue + Cap) | Near-Term → Fleet Value & 20% Cut | Core Operational & Physical Mechanism |
| --- | --- | --- | --- | --- | --- |
| **Ch. 1. Telling Risky From Impossible** | TRUST | 10.5 → 5.0y (**+5.5y**, 2027–32) | **+2.0y** | **+1.5y** | **+2.0y** |
| **Ch. 2. Selling Neutrons Before Power** | TRUST | 8.5 → 2.5y (**+6.0y**, 2027–30) | **+2.5y** | **+2.0y** | **+1.5y** |
| **Ch. 3. Second Door: Defense & Space** | TRUST | 8.0 → 3.5y (**+4.5y**, 2027–31) | **+1.5y** | **+1.5y** | **+1.5y** |
| **Ch. 4. Fuel Stuck in the Walls** | TECHNICAL | 11.5 → 6.0y (**+5.5y**, 2029–33) | **+2.5y** | **+1.5y** | **+1.5y** |
| **Ch. 5. Making Its Own Fuel (TBR ≥ 1.05)** | TECHNICAL | 12.5 → 6.5y (**+6.0y**, 2030–34) | **+2.5y** | **+2.5y** | **+1.0y** |
| **Ch. 6. First Wall Survival (14.1 MeV)** | TECHNICAL | 13.5 → 7.0y (**+6.5y**, 2030–34) | **+3.0y** | **+2.5y** | **+1.0y** |
| **Ch. 7. Rare Stuff & Shuttered Lines** | TECHNICAL | 10.0 → 5.0y (**+5.0y**, 2028–32) | **+1.0y** | **+2.5y** | **+1.5y** |
| **Ch. 8. Ten Shots a Second for Pennies** | TECHNICAL | 11.0 → 5.5y (**+5.5y**, 2028–32) | **+2.5y** | **+2.0y** | **+1.0y** |
| **Ch. 9. Simulating Before Concrete** | TECHNICAL | 13.0 → 6.5y (**+6.5y**, 2029–33) | **+3.5y** | **+1.5y** | **+1.5y** |
| **Ch. 10. Plugging Into Grid ($\eta_d G \geq 10$)** | TECHNICAL | 11.5 → 6.0y (**+5.5y**, 2028–33) | **+2.5y** | **+1.5y** | **+1.5y** |
| **Ch. 11. Forty Cents to a Penny a Watt** | TECHNICAL | 12.0 → 6.0y (**+6.0y**, 2029–33) | **+2.0y** | **+2.0y** | **+2.0y** |
| **Ch. 12. Rules, Borders & Workbenches** | TERMS & TREATIES | 9.5 → 5.0y (**+4.5y**, 2028–32) | **+0.5y** | **+3.0y** | **+1.0y** |
| **Ch. 13. Accredited Crews: 250 Plants** | TERMS & TREATIES | 10.0 → 5.0y (**+5.0y**, 2029–33) | **+2.0y** | **+2.0y** | **+1.0y** |
| **Ch. 14. Public Ledgers & Project Credit** | TRANCHES & TREASURY | 10.0 → 5.0y (**+5.0y**, 2027–31) | **+1.0y** | **+1.5y** | **+2.5y** |
| **Parallel Critical-Path Net Envelope** | **ALL FOUR Ts** | **$\max_p$: 13.5 → 7.0y (Up to +6.5y)** | **Σ = +77.0y** (+30.0 | +26.5 | +20.5) |

**Table 7. Four-Category Conservation-Law & Economic-Gain Triage Across Ten Representative Fusion Propositions (Chapter 1).**

| Technical Claim / Proposition | Diligence Category | Governing Equation / Physical Constraint | Empirical Status (Nov 2026) | Mandatory Underwriting Question |
| --- | --- | --- | --- | --- |
| **1. Equilibrium thermal p-$^{11}B$ net grid power** | **Cat. I: Impossible** | Eq. 9: $P_{brem} > P_{fus}$ in thermal Maxwellian equilibrium (Rider, 1997; Putvinski et al., 2019) | Zero thermal p-$^{11}B$ plasmas above $Q_{sci} > 10^{-4}$ | Show measured non-equilibrium $T_i/T_e > 3$ or non-thermal avalanche alpha scaling. |
| **2. Unmodified μCF plant ($\Omega_s \approx 0.5\%$, GeV beam)** | **Cat. I: Impossible** | Eq. 10: $X_c < 200$ (~2.6 GeV thermal) vs. 5–8 GeV electrical cost per $\mu^-$ | Standard liquid D-T μCF loses net energy >3× | Show measured <1.5 GeV/$\mu^-$ beam cost or high-density cell reactivation ($\Omega_s < 0.15\%$). |
| **3. Multi-GWe D-T fleet buying CANDU tritium** | **Cat. I: Impossible** | Eqs. 3–4: <20 kg usable stock decaying 5.5%/yr vs. 55.6 kg/$GW_{th}$-yr burn | External supply exhausted in Plant 1 Year 2 | Show 3D neutronics + experimental blanket loop with net TBR ≥ 1.08 including port losses. |
| **4. Sub-MJ direct-drive / fast-ignition G > 100** | **Cat. II: Unproven** | Eqs. 1–2: CBET/TPD laser-plasma instability control above $10^{15}$ W/$cm^2$ | Simulated in 2D/3D hydro; awaits 193 nm/3Ω test | What is measured hot-electron fraction and backscatter at >$10^{15}$ W/$cm^2$ on OMEGA/NIF? |
| **5. Pulsed magnetic liner implosion G > 30** | **Cat. II: Unproven** | Eq. 1: Magneto-Rayleigh-Taylor (MRT) stability at >50 MA, convergence >20 | Sandia Z proved thermonuclear yield; high-gain untested | Show 3D MHD stability margins and recyclable transmission-line survival at full current. |
| **6. 14.1 MeV wall survival >150 dpa (<10% outage)** | **Cat. III: Hard Eng.** | Eqs. 6 & 16: ~16 dpa/yr + ~180 appm He/yr at 2 MW/$m^2$ sets $Q_{econ}$ | Fission data <80 dpa low He; awaits FPNS/DONES | What is scheduled modular cassette changeout time, and is outage priced into $Q_{econ}$? |
| **7. Semiconductor laser diodes $0.40/W → $0.01/W** | **Cat. III: Hard Eng.** | Eq. 13: $C_d = c_d E_L / (\eta_{oo} \tau_s)$; needs 10–100 $GW_p$/yr automated lines | $0.30–$0.50/W in defense batches today | Show 150–200 mm GaAs foundry contracts or long-storage ($\tau_s > 10$ ms Tm:YLF) optics. |
| **8. Cryo-targets <$0.35/shot injected at 10 Hz** | **Cat. III: Hard Eng.** | Eq. 7: Target budget ≤ 25% of ~$1.13/shot net power ($2.5 \times 10^8$/yr) | ASML tracks Sn droplets at 50 kHz; GA 400 m/s | Show continuous microfluidic encapsulation cost ledger and thermal survival in hot chamber gas. |
| **9. Sub-breakeven 14 MeV medical-isotope sources** | **Cat. IV: Fundable** | Eq. 12: $A_{sat} = N_t \sigma \varphi$ yields curie-scale $^{177}Lu$, $^{99}Mo$, $^{67}Cu$, $^{225}Ac$ | Operating commercially (SHINE Part 30; Phoenix) | Which isotope, under which 10 CFR Part 30 license, with which radiopharmacy offtake? |
| **10. Dual-use REBCO, SBAI, crystals & space MIF** | **Cat. IV: Fundable** | Platform Test 2 + Eq. 14: Multi-pathway compounding + 2027+ revenue | Operating commercially across labs, defense & space | What share of 2027–2029 burn is covered by non-dilutive customer contracts? |

**Table 8. Reconciliation of Expert Technical Roadmaps Against Obligated Public Appropriations Across the US, UK, Europe, and Japan (2023–2026; Chapter 14).**

| Critical-Path Infrastructure / Subsystem Area | Expert Roadmap Priority (BRN 2023 / FESAC 2020) | 10-Yr Critical Need ($M) | Obligated US DOE (2023–26) | Obligated UK / Europe / Japan (2023–26) | Net Ledger Deficit & Private / Credit Opportunity |
|---|---|---|---|---|---|
| **1. 10 Hz Target Factories & Tracking** (Ch. 8) | Top IFE engineering bottleneck (BRN Group 5) | ~$500M | ~$24M (TINEX + IFE-STAR) | ~$25M (BMBF Fusion 2040 + UK/JP grants) | **~90% US unfunded** → Private microfluidic target foundries |
| **2. Volumetric 14.1 MeV Wall Source (FPNS)** (Ch. 6) | #1 cross-cutting facility priority (FESAC 2020) | ~$950M | ~$105M (FIRE R&D no FPNS) | ~€700M IFMIF-DONES (Spain/EU/JP) | **Zero US FPNS build** → Private Part 30 D-T irradiation stands |
| **3. Tritium Blankets & Exhaust Loops** (Ch. 4–5) | Co-equal plant gate (BRN PRO 6-3, 6-4) | ~$900M | ~$65M (FIRE + ARPA-E) | £200M LIBRTI + H3AT + KIT TLK + UNITY-2 | **US trails UK/EU/JP** → Allied Class Beta access + breeder skids |
| **4. High-Rep Drivers & GaAs Diode Fabs** (Ch. 10–11) | Top IFE capex bottleneck (BRN Group 4) | ~$850M | ~$68M (IFE-STAR + NRL/LLNL) | BMBF Fusion 2040 / Fraunhofer / Thales / ILE | **No GW diode fab** → Dual-use defense/IFE GaAs foundry |
| **5. Integrated Pilot Milestones** (Ch. 9 & 14) | Structural Concept 2 (Milestone PPPs) | ~$1,200M | $46M initial tranche (8 firms) | £616M+ UK STEP + €1B DE Fusion 2040 + DTT | **US Milestone oversubscribed** → Structured credit & project debt |
| **6. Science-Based AI & Rad-Hard Sensors** (Ch. 9) | Cross-Cutting PRO 1 & Groups 7–9 | ~$350M | ~$95M (INFUSE + SciDAC) | EUROfusion / UKAEA / Max Planck / QST twins | **High software leverage** → SBAI control & crystal detectors |

**Table 9. Strategic Multi-Layer Portfolio Construction and Cross-Sector Energy Hedging Architecture Across the Four Ts (Chapter 15).**

| Portfolio Allocation Pillar | Fusion Platform Layer & Gap Chapters | Primary Risk Hedged | Near-Term Cash Bridge (2027–2030) | Long-Run Energy & Portfolio Payoff (1% → 10%+ Capture) |
| --- | --- | --- | --- | --- |
| **1. Conservation-Gated Core Pathways** (Laser IFE, MIF, HTS Magnetic, Staged Advanced) | Layers 01 & 03 | **Ch. 1, 10** | Single-geometry plasma or driver failure; zero Cat. I write-offs | DOE/BMBF/UK Milestone tranches, lab CRADAs & early industrial heat/power PPAs |
| **2. Chamber Armor, Tritium Loops & Blankets** (Neutron-thermal & liquid walls, ODS/UHTCs, PbLi/FLiBe) | Layers 01 & 03 | **Ch. 4, 5, 6** | 14.1 MeV wall outage (<85% availability) & CANDU tritium cliff | Hypersonic UHTC armor, fission/SMR tritium loops & LIBRTI/DONES/UNITY skids |
| **3. High-Volume Photonics, Targets & Materials** ($0.01/W GaAs diodes, 10 Hz targets, crystals) | Layers 01 & 03 | **Ch. 7, 8, 11** | $4B driver capex cliff, $10k/shot target cost & shuttered glass/$^{6}Li$ lines | Defense directed-energy diodes, EUV/chip optics & orbital detector crystals |
| **4. Science-Based AI & Accredited Crew Platforms** (PDE/PIC twins, adaptive simulators) | Layer 02 & 04 | **Ch. 9, 13** | 2%–8% stick-built cost overruns & Part 30 operator licensing bottlenecks | Enterprise R&D simulation SaaS ($10M–$60M/yr) & defense/nuclear crew training |
| **5. Non-Grid Neutron & Dual-Use Cash Engines** (Part 30 isotopes, space thrusters, chips) | Layers 03 & 04 | **Ch. 2, 3, 12** | Utility grid queue slippage & dilutive mid-stage venture equity freezes | **$5M–$100M/yr** from $^{99}Mo$/$^{177}Lu$/$^{225}Ac$ radiopharma & orbital propulsion |
| **6. Cross-Sector Energy & Brownfield Repowering Hedge** (Coal/gas steam islands + credit) | Layer 04 | **Ch. 9, 12, 14** | Terminal substitution risk to legacy fossil, utility & renewable portfolios | Title 17 EIR loans, Sec. 45Y/48E tax equity & hyperscaler AI power reservations |

# Acknowledgments

The authors thank the full AE Blue Capital team for their extraordinary work across every stage of this report. Their quantitative modeling, engineering diligence, regulatory and supply-chain audits, and trans-Atlantic convening efforts made this study possible. We are especially grateful to Dr. Edward Moses for his insightful comments and generous technical discussions on the manuscript. We also thank the physicists, engineers, national laboratory leaders, policymakers, and institutional principals who contributed to the May 2024 *Extreme Energy Workshop* at Stanford University and SLAC National Accelerator Laboratory and the 2025 *Three Lions* conference at The Royal Society in London. Any remaining errors of fact or judgment are solely our own.

# Conflicts of Interest and Legal Disclaimers

## Conflicts of Interest

Readers should evaluate this report in light of the following disclosures. In accordance with AE Blue Capital's research-integrity standards and the standing public disclosures maintained at mchaselevy.com and aeblue.com, these financial, intellectual-property, academic, and civic relationships are set out below (detailed AE Blue Capital portfolio construction and holding-level analyses are sequestered in a separate AE Blue whitepaper and addendum prepared for Limited Partners and prospective Limited Partners):

- **Venture Capital Management, Board Roles, and Portfolio Holdings.** Dr. Matthew Chase Levy is General Partner of AE Blue Capital (and a limited-partner investor in its managed vehicles) and may serve or have served in an advisory capacity to companies in the sector, including LaserFusionX. Investment vehicles managed by AE Blue Capital may hold or have held direct equity or equity-linked financial interests in private fusion core and enabling-platform enterprises across the sector (publicly announced holdings are listed at aeblue.com). Beyond his AE Blue Capital LP interest and co-founder equity in Noble Artificial Intelligence, Inc., Dr. Levy may hold passive personal investments in a small number of private companies across clean energy, artificial intelligence, advanced materials, and biotechnology, alongside publicly traded broad-market index funds and exchange-traded funds (mchaselevy.com). AE Blue Capital, its managed vehicles, and its principals stand to benefit financially from technological validation, government contract awards, regulatory streamlining, sovereign credit access, or valuation appreciation across the fusion and enabling-technology sectors, and may evaluate, acquire, increase, hedge, or dispose of positions in private or publicly traded enterprises at any time without notice.
- **Public-Market Fusion Equities and SPAC Disclosures.** Analytical discussions of publicly listed companies and special-purpose acquisition company (SPAC) transactions (including General Fusion Inc., NASDAQ: GFUZ; Trump Media & Technology Group Corp. / TAE Technologies, Inc., NASDAQ: DJT; ASML Holding N.V.; and public energy benchmarks) rely exclusively on public SEC filings and market datasets as of December 2026. Neither AE Blue Capital nor its principals have received compensation from any public issuer or underwriter in connection with this report, and no statement herein is an equity research rating, price target, or trading recommendation.
- **Prior Enterprise Founding, Science-Based AI, and Patent Portfolio.** Prior to establishing AE Blue Capital, Dr. Levy co-founded Noble Artificial Intelligence, Inc. (NobleAI, founded 2017; backed by ~$47M in venture capital from M12 [Microsoft Ventures], Western Technology Investment, Stanford University's DAPER Fund, Streamlined Ventures, Prime Movers Lab, and Robert Nelsen [Arch Venture Partners]), where he retains a passive equity interest without an operational or board role, and co-founded the Mosaic Chapter of the Young Presidents' Organization (YPO). He is a named inventor on granted U.S. and international patents spanning Science-Based AI and physically constrained machine learning (including U.S. Patent Nos. 11,113,627 B2 and 11,348,028 B2), inertial confinement fusion and high-energy-density diagnostics, computational biology, and quantitative systems, including three patents assigned to the University of Oxford (administered through Oxford University Innovation) in 2026, in which he retains no continuing financial interest.
- **Academic, Policy, Laboratory, Speaking, and Civic Disclosures.** Dr. Levy serves as an Honorary Fellow of Wolfson College, University of Oxford (where he previously held a Royal Society Newton International Fellowship), serves on the Board of Trustees of The Washington Institute for Near East Policy, and chairs the Francon Foundation. He co-organized the May 2024 *Extreme Energy Workshop: From Breakthroughs to Commercialization* at Stanford University and SLAC National Accelerator Laboratory (co-sponsored among others by Longview Fusion Energy Systems), co-authored the resulting 2025 whitepaper (Levy et al., 2025), co-organized the 2025 *Three Lions* conference at The Royal Society in London, and previously served as a Lawrence Fellow and inertial fusion physicist at Lawrence Livermore National Laboratory. Over the past six years, Dr. Levy or affiliated entities may have engaged in speaking, advisory, or sponsored-travel activities or may have received speaking fees, honoraria, or expense reimbursements from or involving the University of Oxford, Wolfson College, The Royal Society, Stanford University, SLAC National Accelerator Laboratory, Lawrence Livermore National Laboratory, the U.S. Department of Energy, The Washington Institute for Near East Policy, the Milken Institute, YPO, Microsoft / M12, and Longview Fusion Energy Systems (mchaselevy.com). Earlier in 2026, Dr. Levy was a candidate in the California gubernatorial Democratic primary before stepping down calling for Democratic Party unity and returning to AE Blue Capital to accelerate fusion commercialization.

- **Institutional Non-Endorsement.** All views, conservation-law classifications, schedule-acceleration estimates, and policy proposals in this report are solely those of AE Blue Capital as of the publication date and do not represent official positions, policies, or endorsements of Stanford University, SLAC National Accelerator Laboratory, The Royal Society, Wolfson College or the University of Oxford, Princeton University, the Massachusetts Institute of Technology, The Washington Institute for Near East Policy, the U.S. Department of Energy, Lawrence Livermore National Laboratory, the U.K. Atomic Energy Authority, or any cited institution, company, or co-investor.

## Legal Disclaimers

This report (AEC-TR-2026-081) is published solely for informational and public-policy discussion. Not Investment Guidance, Financial Advice, or Offer to Sell Securities: Nothing contained in this document constitutes investment guidance, investment advice, financial, legal, tax, accounting, or regulatory advice, or a recommendation to buy, sell, hold, short, or allocate capital to any public or private security, SPAC share or warrant, fund, debt instrument, commodity, or company. Nothing herein constitutes an offer to sell, or a solicitation of an offer to buy, any limited-partnership interest, bond, note, or security in any investment vehicle managed or advised by AE Blue Capital or any affiliated entity. Any such offer or solicitation may be made only to qualified institutional or accredited investors pursuant to confidential definitive offering documents, subscription agreements, and applicable securities laws. Prospective investors must conduct their own independent technical, legal, tax, and financial due diligence and consult qualified professional advisers before making any investment decision.

**Forward-Looking Statements, Market Scenarios, and Model Calibration.** Certain statements, charts, timelines, schedule-acceleration estimates ($\Delta t$ up to +6.5 years), market-capture tiers (0%, 1%, 10%, and the explicitly labeled 100% speculative physical ceiling), Enhanced Milestone Model (EMM) valuation trajectories, and private or public-market ROI, MOIC, IRR, and $Q_{econ}$ curves constitute forward-looking analytical scenarios. They rest on historical industry datasets, conservation laws, peer-reviewed literature, and stated assumptions as of December 2026. Commercial fusion energy involves substantial scientific, engineering, manufacturing, supply-chain, regulatory, export-control, and market execution risks. Actual timelines, capital requirements, learning rates, regulatory outcomes, revenues, and investor returns may differ materially, including partial or total loss of invested capital. Past milestone valuation step-ups of private fusion companies or public market capitalizations of listed fusion vehicles are historical or unrealized benchmarks and do not guarantee future liquidity, commercial electricity generation, or investment returns.

**Third-Party Data, Export Controls, and Technical Compliance Notice.** Industry figures, private funding totals ($14.24B), public SPAC market data (NASDAQ: GFUZ, NASDAQ: DJT), timeline survey distributions ($N = 45$), energy-balance flows (604 EJ), and public-market valuation multiples are drawn from cited public sources believed to be reliable as of publication. These sources (FIA, SEC EDGAR, LLNL, IEA, Energy Institute, NYU Stern, OECD-NEA, NRC, DOE, and UKAEA) have not undergone independent audit of survey respondents' internal books. Reference to any institution, national laboratory, university, or public or private company in this report is strictly informational and historical and implies no endorsement or sponsorship. Nothing in this report discloses classified, Restricted Data (42 U.S.C. § 2014), or export-controlled technical data (22 CFR Parts 120–130 / 15 CFR Parts 730–774); all equations and physical parameters rely strictly on open peer-reviewed literature.

# About AE Blue Capital

AE Blue Capital is an independent policy think tank and venture capital firm. Advocating for new thinking and superior ideas to support and accelerate the fusion community, AE Blue Capital is based in San Francisco with convening ties in Oxford and London. Established in 2023, its work pairs quantitative systems research with frontier physical-systems investment.

## Investment Practice

Every candidate investment is tested against five conservation and market gates. AE Blue Capital invests across the four layers of the Fusion Platform: Matter in Extremes, Enabling Intelligence & Science-Based AI, Machine Systems, and Scale Institutions. Across the fourteen gaps of the Four Ts (Trust, Technical, Terms and Treaties, and Tranches and Treasury, Chapters 1–14), our underwriting requires decisive bottleneck retirement, multi-pathway horizontal compounding, closed wall-plug and Economic Q accounting, near-term commercial customer revenue bridges prior to utility grid power, and allied regulatory and export clearance.

## Research and Convening Practice

Our research program convenes leaders across science, policy, and institutional capital. This practice builds on the May 2024 *Extreme Energy Workshop* co-organized at Stanford University and SLAC National Accelerator Laboratory, the 2025 whitepaper *Extreme Energy in Time to Make a Difference* (Levy et al., 2025), and the 2025 *Three Lions* conference co-organized at The Royal Society in London. Through these forums, AE Blue Capital brings together physicists, engineers, financial economists, regulators, and institutional principals across California, London, Oxford, and allied capitals.

## Verification and Conservation-Law Discipline

This report separates measured laboratory facts from engineering requirements and market scenarios. Every quantitative claim is anchored to Equations 1–16 in Appendix A, primary peer-reviewed, national-laboratory, regulatory, and industry sources in Appendix C, and reference data ledgers in Appendix D.

AE Blue Capital

# Where Fusion Still Breaks

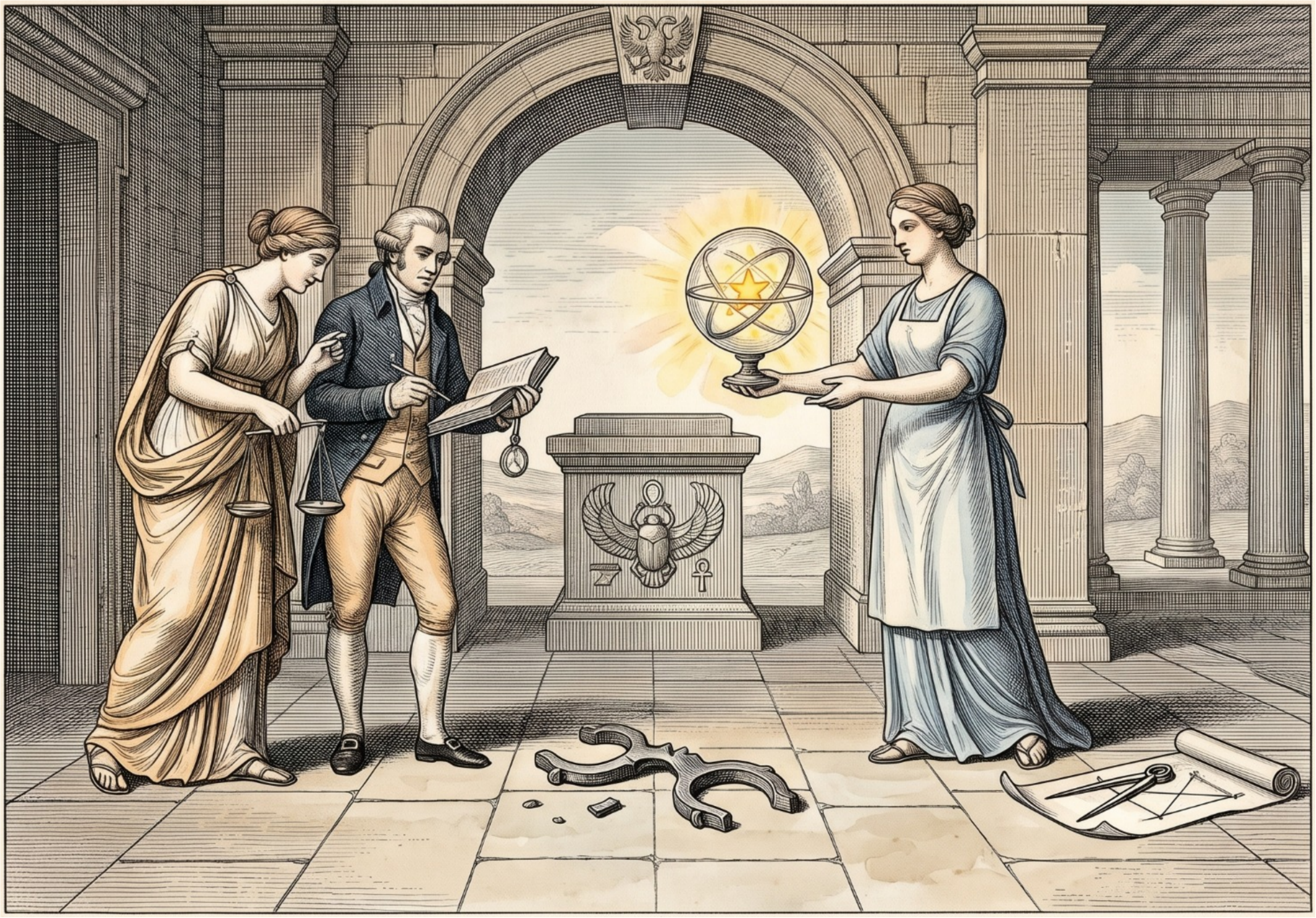